\documentclass[12pt]{article}
\usepackage{amsmath,amssymb,tikz-cd}
\usepackage{xcolor}
\usepackage[normalem]{ulem}
\usepackage{hyperref}
\usepackage{cite}
\usepackage{cancel}
\usepackage{tikz}
\usetikzlibrary{arrows,chains,matrix,positioning,scopes,decorations,fadings}

\makeatletter
\tikzset{join/.code=\tikzset{after node path={%
\ifx\tikzchainprevious\pgfutil@empty\else(\tikzchainprevious)%
edge[every join]#1(\tikzchaincurrent)\fi}}}
\makeatother

\tikzset{>=stealth',every on chain/.append style={join},
         every join/.style={->}}
\tikzset{
    >=stealth',
    punkt/.style={
           rectangle,
           rounded corners,
           draw=black, very thick,
           text width=6.5em,
           minimum height=2em,
           text centered},
    pil/.style={
           ->,
           thick,
           shorten <=2pt,
           shorten >=2pt,}
}

\numberwithin{equation}{section}

\newcommand{\bea}{\begin{eqnarray}}
\newcommand{\eea}{\end{eqnarray}}
\newcommand{\be}{\begin{equation}}
\newcommand{\ee}{\end{equation}}

\newcommand{\Tr}{\textrm{Tr}}

\def\A{{\mathcal{A}}}
\def\gh{{\rm gh}}

\def\E{{\cal E}}

\def\coframe6d{{\vartheta}}
\def\superA{{\mathbf A}}

\DeclareMathAlphabet{\mathpzc}{OT1}{pzc}{m}{it}

\usepackage{amsthm}
\usepackage{amsmath}
\usepackage{amssymb}
\usepackage{amsfonts}

\newtheorem{theorem}{Theorem}[section]
\newtheorem{lemma}[theorem]{Lemma}
\newtheorem{proposition}[theorem]{Proposition}
\newtheorem{corollary}[theorem]{Corollary}

\theoremstyle{definition}
\newtheorem{example}[theorem]{Example}
\newtheorem{remark}[theorem]{Remark}

\usetikzlibrary{arrows}

\begin{document}

\begin{center} \Large
{\bf   3D Gravity and Double Copy from  6D}
 \\[6mm] \normalsize
{\bf Maor Ben-Shahar${}^{a}$, Francesco Bonechi${}^{b}$ and Maxim Zabzine${}^{c,d}$} \\
[2mm]
{\small\it ${}^a$  MIT Center for Theoretical Physics - a Leinweber Institute,\\
Cambridge, MA 02139, USA
\\}
{\small\it ${}^b$ INFN Sezione di Firenze, Via G. Sansone 1,\\
 50019 Sesto Fiorentino, Firenze, Italy \\}
 {\small\it ${}^c$Department of Physics and Astronomy, Uppsala University,\\ Box 516, SE-75120 Uppsala, Sweden\\}
{\small\it ${}^d$Centre for Geometry and Physics, Uppsala University,\\
 Box 480, SE-75106 Uppsala, Sweden\\}
\end{center}
\vspace{2mm}

\begin{abstract}
 The double copy relates gravity to the ``square'' of gauge theory and it is
usually formulated for scattering amplitudes in flat space. We study it on curved
backgrounds in 3D Euclidean gravity and show that it has a natural
6D origin. For every solution of the Einstein equations we construct
an off-shell action of Kodaira-Spencer type that describes the nonlinear
deformations of both the frame and the spin connection for negative
cosmological constant, and at fixed spin connection for vanishing
cosmological constant. In flat space the action reduces to the known double copy
of Chern-Simons theory. These 3D theories are symmetry-reduced
sectors of Kodaira-Spencer theory on 6D complex manifolds fibred
over 3D space. In this picture the gravitational background is
encoded in the complex structure and the gauge fixing required by the double
copy corresponds to an invariant K\"ahler metric. This gives a geometric
criterion for when a background admits a double copy.
\end{abstract}

\eject

\tableofcontents

\section{Introduction}

 The double copy construction \cite{Kawai:1985xq,Bern:2008qj,Bern:2010ue} is a striking connection between gauge theory and gravity. Originally formulated at the level of scattering amplitudes, the double copy has since developed into a much broader framework, with applications to classical solutions, effective field theory, curved backgrounds, and off-shell formulations \cite{Bern:2019prr,Bern:2022wqg,Adamo:2022dcm}.
 
A central open problem is to understand the algebraic and geometric origin of the double copy directly at the level of fields and actions, and in particular to clarify  its relation to gravity. If a double copy theory is genuinely equivalent to a gravitational theory, one should expect that gravity itself admits a reformulation in variables and algebraic structures adapted to the double copy construction. The present work explores this possibility in the context of three dimensional gravity.

This work is a natural continuation of our previous works
\cite{Ben-Shahar:2024dju} and
\cite{Ben-Shahar:2025dci}, where we developed an off-shell perspective on color-kinematics duality and the double copy construction within the BV framework.  Building on our earlier observations in \cite{Ben-Shahar:2026dgh}, we reformulate three dimensional gravity, or an appropriate subsector thereof, as a Maurer-Cartan equation in a suitable differential graded Lie algebra. This, in turn, allows us to rewrite the gravitational action in a formal Chern-Simons form, closely analogous to the Kodaira-Spencer theory in six dimensions. In this framework, three dimensional gravity can also be recovered as a dimensional reduction of Kodaira-Spencer theory on a suitable class of complex manifolds with a holomorphic volume form.
 The present analysis provides a concrete gravitational realization of the general off-shell framework developed in \cite{Ben-Shahar:2025dci}.

The fact that three dimensional gravity can be reformulated as a three dimensional analog of Kodaira-Spencer theory suggests that one can apply the Barannikov-Kontsevich construction \cite{Barannikov:1997dwc}, which associates a Frobenius manifold structure to the deformation theory underlying Kodaira-Spencer theory. Under suitable technical assumptions, this indicates that
 the extended moduli space, which contains the moduli space of 3D gravity, may carry the structure of a formal Frobenius manifold.
 This observation provides a potentially interesting link between three dimensional gravity and two dimensional topological field theory.

\subsection{The double copy on curved backgrounds and summary of results}

Consider a gauge theory amplitude where each Feynman diagram $i$ has color factors $c_i$, propagators $d_i$, and remaining kinematic dependence in numerators $n_i$. The double copy is written by replacing color factors with numerators,
\begin{equation}\label{intro:BCJ}
    \sum_i\frac{c_i\,n_i}{d_i}
    \quad\longrightarrow\quad
    \sum_i\frac{\tilde n_i\,n_i}{d_i}~.
\end{equation}
For the result to be gauge invariant the numerators must obey the color-kinematics duality \cite{Bern:2008qj}, meaning they are chosen such that they satisfy the same Jacobi identities as the color factors. 

For a concrete example, consider the $s$-channel diagram of Chern-Simons theory \cite{Witten:1988hf,Ben-Shahar:2021zww} with four external gauge fields $A_n$, which are one-forms with the color stripped off. In the Lorenz gauge the propagator is $d^\dagger/\Box$, where $\Box=dd^\dagger+d^\dagger d$ is the Laplacian, and the vertex is the wedge product. Up to normalization, the diagram is
\begin{equation}\label{intro:s-channel}
    \begin{tikzpicture}[baseline=-0.6ex,scale=0.55]
      \draw (-1.3,0.8)--(-0.5,0)--(-1.3,-0.8);
      \draw (-0.5,0)--(0.5,0);
      \draw (1.3,0.8)--(0.5,0)--(1.3,-0.8);
      \node[left] at (-1.3,0.8) {\scriptsize $2$};
      \node[left] at (-1.3,-0.8) {\scriptsize $1$};
      \node[right] at (1.3,0.8) {\scriptsize $3$};
      \node[right] at (1.3,-0.8) {\scriptsize $4$};
    \end{tikzpicture}
    =c_s\int\Big(\frac{d^\dagger}{\Box}\big(A_1\wedge A_2\big)\Big)\wedge A_3\wedge A_4~,\quad
    c_s=f^{a_1a_2b}f^{ba_3a_4}~,
\end{equation}
so that the propagator acts on the product of fields $1$ and $2$. For plane waves $A_n=\varepsilon_n\,e^{ik_n\cdot x}$ with constant polarizations $\varepsilon_n$ the operator $1/\Box$ only acts on $e^{i(k_1+k_2)\cdot x}$ and gives the number $1/(k_1+k_2)^2$, and the diagram takes the form $c_s\,n_s/(k_1+k_2)^2$ of (\ref{intro:BCJ}).

In the double copy, the color factor $c_s$ is replaced by a second numerator. The fields then carry a second spacetime index instead of the color index, a second operator $\bar d^\dagger$ acts on this index, and the diagram becomes
\begin{equation}\label{intro:DC-diagram}
    \int\Big(\frac{d^\dagger\,\bar d^\dagger}{\Box}\big(A_1A_2\big)\Big)A_3A_4~.
\end{equation}
For plane waves $A_n=\varepsilon_n\,\tilde\varepsilon_n\,e^{ik_n\cdot x}$ this is $n_s\tilde n_s/(k_1+k_2)^2$ (up to a sign).

When there are general background fields, curved spaces, or even just different choices of coordinates, the Laplacian of a field with indices contains a connection,
$\Box A^\mu = (\partial^2 A + \partial\Gamma A+...)^\mu$,
so that its inverse also acts on the indices of the fields, and some prescription is needed in order to extend it to the double-copy field $A^\mu \otimes A^{\bar\mu}$.
Extensions of the double copy to curved backgrounds have been studied in concrete cases, such as plane wave backgrounds \cite{Adamo:2017nia,Adamo:2018mpq}, classical solutions \cite{Bahjat-Abbas:2017htu,Carrillo-Gonzalez:2017iyj}, boundary correlators in anti-de Sitter space \cite{Farrow:2018yni,Armstrong:2020woi,Albayrak:2020fyp,Alday:2021odx,Zhou:2021gnu,Diwakar:2021juk,Sivaramakrishnan:2021srm,Herderschee:2022ntr,Cheung:2022pdk}, and for self-dual gravity in $AdS_4$ \cite{Lipstein:2023pih}.

In this paper we use a more abstract formulation of the double copy \cite{Ben-Shahar:2021zww,Ben-Shahar:2024dju,Ben-Shahar:2025dci} which agrees with the amplitude prescription in flat space, and it requires color-kinematics duality to hold off shell due to a nilpotent second-order propagator numerator $d^\dagger$ \cite{Reiterer:2019dys}. Such an operator generates a Lie bracket, see (\ref{eq:bracket}), and the Jacobi identity of this kinematic Lie algebra (see \cite{Monteiro:2011pc} for the self-dual sector of Yang-Mills theory) gives rise to the color-kinematics duality. Algebraic structures of this kind and their relation to color-kinematics duality were studied in \cite{Borsten:2021hua,Borsten:2022vtg,Borsten:2023ned,Bonezzi:2022gauge,Bonezzi:2022bse,Bonezzi:2023pox,Borsten:2026rfz}.

To better understand the double copy in curved space we factorize three dimensional gravity into two halves (for related work see refs. \cite{Bern:1999ji,Hohm:2011dz,Cheung:2016say,Cheung:2017kzx}). Each half consists of a differential and a gauge-fixing operator, $(D,D^\dagger)$ for one half and $(\bar D,\bar D^\dagger)$ for the other, modeled on $d$ and $d^\dagger$. The fields carry the indices of both halves and form an algebra ${\cal K}$ with a trace, and the two halves have to satisfy the conditions (\ref{kahler_algebra}): the four operators square to zero, the operators of one half anticommute with those of the other, and the two halves have the same Laplacian,
\begin{equation}\label{intro:box}
    DD^\dagger+D^\dagger D=\bar D\bar D^\dagger+\bar D^\dagger\bar D=\Box~,
\end{equation}
which can be viewed as the analogue of the level-matching constraint of closed string theory \cite{Hull:2009mi,Bonezzi:2022gauge,Bonezzi:2022bse,Bonezzi:2024dlv}.
The full set of conditions needed for a consistent covariant double copy have the form of the K\"ahler identities of complex geometry, and we call such a set of operators a K\"ahler calculus. The factorized gravity action is
\begin{equation}\label{intro:DC-action}
    S=\frac12{\rm Tr}\Big(A\,\frac{\bar DD}{\Box}A\Big)+\frac16{\rm Tr}\big(A^3\big)~,
\end{equation}
see (\ref{eq:CS-kahler}) for the precise statement. Its propagator is $D^\dagger\bar D^\dagger/\Box$, with one numerator for each half and a common denominator, as in (\ref{intro:DC-diagram}). 
%
%
%
%
%
%
%
%
Assigning mass dimension zero to the field $A$ this action is classically conformal in zero dimensions, as expected for the double copy of Chern-Simons theory (the conformal dimension of the double copy is $d_{left}+d_{right} - 6$).
In Cartesian coordinates on flat space this matches the double copy of Chern-Simons theory found in \cite{Ben-Shahar:2021zww}, see also \cite{Bonezzi:2024dlv}.
Beyond flat space the differential operators each come from ordinary Chern-Simons theory with the action $\int{\rm tr}\big(A\,dA+\tfrac23A^3\big)$, gauge fixed with $D^\dagger$, respectively $\bar D^\dagger$, so all background dependence in the double copy comes from the gauge fixing. The background is therefore a gravity background and not a background field of the gauge theory, and the same Chern-Simons theory appears in the double copy of all the gravity theories we construct here, with just different gauge fixing choices.

 In this paper we find the double copy formulation of 3d gravity for flat backgrounds $(e,\omega)$ in arbitrary coordinates in Section~\ref{s:3Dwithout}, and for negative cosmological constant in Section~\ref{s:3DwithLambda}, which exists locally for every solution (the global question is discussed below). In the flat case $A$ is a deformation of the frame, and for $\Lambda<0$ it encodes the deformations of both $e$ and $\omega$. This is exact and not an expansion in the deformation: the action (\ref{intro:DC-action}) is cubic and the BV action \cite{Batalin:1981jr,Batalin:1983ggl} (\ref{eq:BV-kahler}) extends it off shell, including the ghosts.

The algebra ${\cal K}$ is a subalgebra of the polyvector fields on a six dimensional complex manifold $M_6$ fibred over the three dimensional space, the fibre-independent ones for $\Lambda=0$ (Section~\ref{s:Lambda-zero-6D}, see also \cite{Bonezzi:2024dlv,Hohm:2026sff} for flat space) and 
the $SU(2)$-invariant ones for $\Lambda<0$ (Section~\ref{s:6Dwith-Lambda}), and the action (\ref{intro:DC-action}) is, up to normalization, the Kodaira-Spencer action \cite{BCOV} restricted to it. The frame $e$ and the connection $\omega$ of the gravity background together define the complex structure of $M_6$, which is integrable precisely when they solve the Einstein equations \cite{zentner2013integrable,Herfray:2016std}, and $D$ is its Dolbeault operator. That 3D gravity with $\Lambda<0$ lies in the $SU(2)$-invariant sector of Kodaira-Spencer gravity was shown at the level of the equations of motion in \cite{Erdmenger:2025lvv}. For $M_6=SL(2,\mathbb C)$, the reduction of the Kodaira-Spencer action, rewritten as a local holomorphic Chern-Simons action, gives the Chern-Simons action of chiral 3D gravity, and two complex-conjugate copies give the full 3D Einstein action \cite{Erdmenger:2026ufs}.

Not every gauge fixing can be double copied, only those which satisfy the conditions (\ref{kahler_algebra}). For example, for $\Lambda<0$ our gauge fixing depends on a matrix $H_{ab}$ subject to (\ref{s5:Kahler-cond}), and the Lorenz gauge of the hyperbolic metric, $H_{ab}=\delta_{ab}$, does not satisfy them. In six dimensions the gauge fixing is given by an invariant K\"ahler metric on $M_6$. For $\Lambda<0$ such a metric exists locally for every solution, but globally there are obstructions \cite{BertelootOeljeklaus1988}: it exists for Euclidean $AdS_3$, for example the Stenzel metric on the deformed conifold $M_6=SL(2,\mathbb C)$ \cite{Candelas:1989js,Stenzel1993RicciflatMO}, but not for the BTZ black hole \cite{Banados:1992wn,Banados:1992gq} or for a compact hyperbolic manifold;
 by Corollary \ref{Col:6.10}, Euclidean $AdS_3$ is the only complete smooth solution with such a metric.
The gravity action itself only needs $D$, $\bar D^\dagger$ and the trace, and it is defined for every solution.

The paper is organized as follows. In Section \ref{s:double-copy} we review the algebraic structures underlying the double copy and Kodaira-Spencer theory, and briefly recall the BV construction of \cite{Ben-Shahar:2025dci}. Sections \ref{s:3Dwithout} and \ref{s:Lambda-zero-6D} treat vanishing cosmological constant, first in three dimensions and then as Kodaira-Spencer theory on a Calabi-Yau vector bundle. Sections \ref{s:3DwithLambda} and \ref{s:6Dwith-Lambda} do the same for negative cosmological constant, where the six dimensional manifold is an $SU(2)$ bundle. In Section \ref{s:positive-Lambda} we briefly discuss positive cosmological constant and other signatures, and Section \ref{s:summary} contains a summary and open problems. The appendices contain standard material and some technical proofs. In Appendix \ref{a-Kahler} we 
 collect the facts we need and stress that the Calabi-Yau condition is not needed for the K\"ahler calculus or its compatibility with the trace. This is relevant 
 for non-compact K\"ahler manifolds which admit a holomorphic volume form without the Calabi-Yau condition.

\section{Double copy theory}\label{s:double-copy}

In this section we review the algebraic structures relevant to our
construction, the associated classical actions, and their extension to the
full BV formalism. We closely follow our previous work
\cite{Ben-Shahar:2025dci}, while clarifying the different layers of
algebraic structure that enter the construction. At the end we explain how these ideas are connected to the standard formulation of the double copy construction.

\subsection{dGBV algebra and Maurer-Cartan equation}

Let ${\cal M}$ be a bi-graded manifold and let
\begin{equation}
{\cal K}\equiv C^\infty({\cal M})=\bigoplus_{p,q}{\cal K}^{p,q}
\end{equation}
be the corresponding space of functions, which is a bi-graded commutative algebra. We
denote the total degree of a homogeneous element $a\in{\cal K}^{p,q}$ by
$|a|=p+q$, so that $ab=(-1)^{|a||b|}ba$. On ${\cal K}$ we consider a
derivation $D$ and a second-order differential operator $\bar D^\dagger$,
\begin{equation}
D:{\cal K}^{p,q}\longrightarrow {\cal K}^{p+1,q}~,\qquad
\bar D^\dagger:{\cal K}^{p,q}\longrightarrow {\cal K}^{p,q-1}~,
\end{equation}
of bi-degrees $(1,0)$ and $(0,-1)$ respectively, with the additional requirement
$\bar D^\dagger(1)=0$. These operators satisfy
\begin{equation}\label{eq:dBV-relations}
D^2=0~,\qquad (\bar D^\dagger)^2=0~,\qquad
D\bar D^\dagger+\bar D^\dagger D=0~.
\end{equation}
The second-order operator $\bar D^\dagger$ generates the bracket
\begin{equation}\label{eq:bracket}
\{a,b\}=(-1)^{|a|}
\left(\bar D^\dagger(ab)-(\bar D^\dagger a)\,b-(-1)^{|a|}a\,\bar D^\dagger b\right)~.
\end{equation}
For $a\in{\cal K}^{p,q}$ and $b\in{\cal K}^{r,s}$ we have
$\{a,b\}\in{\cal K}^{p+r,q+s-1}$, hence $|\{a,b\}|=|a|+|b|-1$. Since
$\bar D^\dagger$ is of second order and squares to zero, (\ref{eq:bracket})
is a degree $-1$ Lie bracket satisfying the Leibniz rule with respect to
the product, {\it i.e.} a Gerstenhaber bracket. Since $D$ is a derivation of
the product and anticommutes with $\bar D^\dagger$, it is also a derivation
of this bracket
\begin{equation}\label{eq:D-derivation-bracket}
D\{a,b\}=\{Da,b\}+(-1)^{|a|-1}\{a,Db\}~.
\end{equation}
Hence the triple
$({\cal K},D,\bar D^\dagger)$ is a differential BV algebra (a dGBV algebra
in the terminology of Barannikov and Kontsevich \cite{Barannikov:1997dwc}).

It is useful to shift the second degree by one and an element $a\in{\cal K}^{p,q}$ is
assigned the shifted bi-degree $(p,q-1)$, hence passing to the total degree
\begin{equation}
\deg(a)=|a|-1~.
\end{equation}
With respect to the shifted grading the bracket has degree zero and $D$ has
degree one,
\begin{equation}
\deg\{a,b\}=\deg(a)+\deg(b)~,\qquad \deg(D)=1~,
\end{equation}
the bracket is graded antisymmetric
$\{a,b\}=-(-1)^{\deg(a)\deg(b)}\{b,a\}$ and
(\ref{eq:D-derivation-bracket}) implies
$D\{a,b\}=\{Da,b\}+(-1)^{\deg(a)}\{a,Db\}$. Thus after the shift and
forgetting the commutative product, ${\cal K}$ becomes a differential graded
Lie algebra (dgLa). In this setting it is natural to consider the
Maurer-Cartan equation
\begin{equation}\label{eq:gen-MC}
DA+\frac12\{A,A\}=0~,\qquad \deg(A)=1~,
\end{equation}
with infinitesimal gauge transformations 
\begin{equation}\label{eq:gen-gauge}
\delta_\epsilon A=D\epsilon+\{A,\epsilon\}~,\qquad \deg(\epsilon)=0~.
\end{equation}
Observe that $\deg(A)=1$ allows
$A\in{\cal K}^{2,0}\oplus{\cal K}^{1,1}\oplus{\cal K}^{0,2}$ and
$\deg(\epsilon)=0$ allows $\epsilon\in{\cal K}^{1,0}\oplus{\cal K}^{0,1}$. 
The standard Kodaira-Spencer type situation corresponds to
$A\in{\cal K}^{1,1}$ and $\epsilon\in{\cal K}^{0,1}$.

\subsection{Trace, cyclic structure and the BV action}

We assume that ${\cal K}$ carries a trace
\begin{equation}
{\rm Tr}:{\cal K}\longrightarrow\mathbb C
\end{equation}
of bi-degree $(-3,-3)$, meaning that ${\rm Tr}$ vanishes outside
${\cal K}^{3,3}$. We assume that
it is nondegenerate in the sense that
$(a,b)\mapsto{\rm Tr}(ab)$ is a nondegenerate pairing between
${\cal K}^{p,q}$ and ${\cal K}^{p',q'}$ whenever $p+p'=3$ and $q+q'=3$.  The trace ${\rm Tr}$ is compatible with $D$
and $\bar D^\dagger$
\begin{equation}\label{eq:dgLie-int1}
{\rm Tr}\big((Da)\,b\big)=(-1)^{|a|+1}{\rm Tr}(a\,Db)~,\qquad
{\rm Tr}\big((\bar D^\dagger a)\,b\big)=(-1)^{|a|}{\rm Tr}(a\,\bar D^\dagger b)~.
\end{equation}
The first condition is equivalent to ${\rm Tr} ( D(...))=0$ and  the second condition 
together with $\bar D^\dagger(1)=0$ implies
${\rm Tr}(\bar D^\dagger (...))=0$.

The image ${\rm Im}(\bar D^\dagger)\subset{\cal K}$ is a differential
graded Lie subalgebra. Indeed, it is preserved by $D$, since
$D\bar D^\dagger\lambda=-\bar D^\dagger D\lambda$, and it is closed under
the bracket, since for $\bar D^\dagger$-closed arguments
(\ref{eq:bracket}) reduces to
\begin{equation}\label{eq:bracket-exact}
\{\bar D^\dagger\lambda,\bar D^\dagger\mu\}
=(-1)^{|\lambda|+1}\,\bar D^\dagger\big(\bar D^\dagger\lambda\;\bar D^\dagger\mu\big)~.
\end{equation}
For $a,b\in{\rm Im}(\bar D^\dagger)$ we define the bilinear pairing
\begin{equation}\label{eq:def-pairing}
\langle b,a\rangle={\rm Tr}(b\lambda)~,\qquad a=\bar D^\dagger\lambda~.
\end{equation}
This pairing has the following properties.
\begin{itemize}
\item It is well defined since if $\bar D^\dagger\kappa=0$ and
$b=\bar D^\dagger\mu$, then
${\rm Tr}(b\kappa)=(-1)^{|\mu|}{\rm Tr}(\mu\,\bar D^\dagger\kappa)=0$, so
$\langle b,a\rangle$ does not depend on the choice of primitive $\lambda$.
\item It is nondegenerate since if $\langle b,a\rangle=0$ for all
$a\in{\rm Im}(\bar D^\dagger)$, then ${\rm Tr}(b\lambda)=0$ for all
$\lambda\in{\cal K}$, hence $b=0$. Here we use non-degeneracy of ${\rm Tr}$ in the sense mentioned above. 
\item It has degree $-3$ with respect to the shifted grading,
$\langle b,a\rangle\neq0$ only if $\deg(a)+\deg(b)=3$.
\item It is  symmetric
\begin{equation}
\langle b,a\rangle=(-1)^{\deg(a)\deg(b)}\langle a,b\rangle~,
\end{equation}
and since $\deg(a)+\deg(b)=3$ we see that $\deg(a)\deg(b)$ is even. 
\item It is compatible with the differential
\begin{equation}
\langle Db,a\rangle+(-1)^{\deg(b)}\langle b,Da\rangle=0~.
\end{equation}
\item It is an invariant pairing with respect to the Lie bracket 
\begin{equation}
\langle\{a,b\},c\rangle=\langle a,\{b,c\}\rangle~.
\end{equation}
for any $a,b,c\in{\rm Im}(\bar D^\dagger)$.
\end{itemize}
By (\ref{eq:bracket-exact}), the trilinear form built from the bracket and
the pairing has the simple local expression
\begin{equation}\label{eq:cubic-local}
\langle a,\{b,c\}\rangle=(-1)^{|b|}{\rm Tr}(abc)~.
\end{equation}
Thus
\begin{equation}\label{eq:algebra-L1}
\left({\rm Im}(\bar D^\dagger),\,D,\,\{-,-\},\,\langle-,-\rangle\right)
\end{equation}
is a cyclic (or metric) differential graded Lie algebra.

\paragraph{Classical action:}
A cyclic dgLa admits a functional whose critical points are the solutions
of the Maurer--Cartan equation. For
$A\in{\rm Im}(\bar D^\dagger)\cap{\cal K}^{1,1}$ the corresponding
Chern--Simons-type action is
\begin{equation}\label{eq:formal-CS}
S_{cl}[A]=\frac12\langle A,DA\rangle+\frac16\langle A,\{A,A\}\rangle~.
\end{equation}
Varying within ${\rm Im}(\bar D^\dagger)$, $\delta A=\bar D^\dagger\delta\lambda$
with $\delta\lambda\in{\cal K}^{1,2}$, and using the symmetry, compatibility
and invariance of the pairing, we find
\begin{align}
\delta S_{cl}&=\Big\langle\delta A,\,DA+\frac12\{A,A\}\Big\rangle
={\rm Tr}\Big(\big(DA+\tfrac12\{A,A\}\big)\,\delta\lambda\Big) \nonumber 
\\
&=-{\rm Tr}\Big(\delta\lambda\,\big(DA+\tfrac12\{A,A\}\big)\Big)~.
\end{align}
Since $DA+\frac12\{A,A\}\in{\cal K}^{2,1}$ and ${\rm Tr}$ pairs
${\cal K}^{1,2}$ nondegenerately with ${\cal K}^{2,1}$, the equation of
motion is the Maurer-Cartan equation (\ref{eq:gen-MC}). The action is
invariant under the gauge transformations (\ref{eq:gen-gauge}) provided the
gauge parameter is taken in ${\rm Im}(\bar D^\dagger)$, so that
$\delta_\epsilon A$ stays in the space of fields since for
$\epsilon\notin{\rm Im}(\bar D^\dagger)$ the bracket 
 $\{A,\epsilon\}$ is in general not
$\bar D^\dagger$-exact.

\paragraph{BV action:}
The action (\ref{eq:formal-CS}) can be extended to all degrees. We consider the
superfield
\begin{equation}
\superA=\sum_{p,q}A_{p,q}~,\qquad A_{p,q}\in{\rm Im}(\bar D^\dagger)\cap{\cal K}^{p,q}~,
\end{equation}
where $A_{1,1}=A$ and the component $A_{p,q}$ has the
ghost number
\begin{equation}
\gh(A_{p,q})=2-p-q~.
\end{equation}
All signs are computed with respect to the total degree including ghost number, $|A_{p,q}|+\gh(A_{p,q})=2$, so that $\superA$ is homogeneous of shifted
degree one. The formal BV action is defined as 
\begin{equation}\label{eq:BV-basic-action}
S_{BV}[\superA]=\frac12\langle\superA,D\superA\rangle+\frac16\langle\superA,\{\superA,\superA\}\rangle~,
\end{equation}
with the odd symplectic form of degree $-1$
\begin{equation}
\omega_{BV}=\langle\delta\superA,\delta\superA\rangle~.
\end{equation}
Note that $\omega_{BV}$ is nonlocal, since the pairing
(\ref{eq:def-pairing}) involves a primitive. The classical master equation
$\{S_{BV},S_{BV}\}=0$ follows from the cyclic dgLa structure
(\ref{eq:algebra-L1}), as in the AKSZ construction, see
\cite{Ben-Shahar:2025dci} for details.

Since in the BV formalism the classical fields are those of ghost number
zero then it is natural to enlarge the classical deformation to
\begin{equation}\label{classical_components}
A_{2,0}+A_{1,1}+A_{0,2}~,
\end{equation}
which is precisely the general degree one element of
${\rm Im}(\bar D^\dagger)$  and to require
the Maurer-Cartan equation
(\ref{eq:gen-MC}) on all these components. In what follows we refer to
$A_{1,1}$ as the classical deformation and to $A_{2,0}+A_{1,1}+A_{0,2}$ as
the generalized classical deformation.

\subsection{K\"ahler calculus}

Let us now assume that a larger algebra of operators acts on
${\cal K}=\bigoplus_{p,q}{\cal K}^{p,q}$, generated by the operators
$D,\bar D,D^\dagger,\bar D^\dagger$ of the bi-degrees
\begin{equation}
\deg D=(1,0)~,~~~ \deg\bar D=(0,1)~,~~~
\deg D^\dagger=(-1,0)~,~~~ \deg\bar D^\dagger=(0,-1)~,
\end{equation}
where $D$ and $\bar D$ are derivations, and $D^\dagger$ and $\bar D^\dagger$
are second-order differential operators with additional property
$D^\dagger(1)=\bar D^\dagger(1)=0$. These operators satisfy
the K\"ahler type relations
\begin{align}\label{kahler_algebra}
&D^2=\bar D^2=(D^\dagger)^2=(\bar D^\dagger)^2=0~,\notag\\
&D\bar D+\bar D D=0~,\qquad D^\dagger\bar D^\dagger+\bar D^\dagger D^\dagger=0~,\notag\\
&D\bar D^\dagger+\bar D^\dagger D=0~,\qquad \bar D D^\dagger+D^\dagger\bar D=0~,\notag\\
&DD^\dagger+D^\dagger D=\bar D\bar D^\dagger+\bar D^\dagger\bar D=\Box~.
\end{align}
We refer to $\Box$ as the (generalized) Laplace operator and we say that
${\cal K}$ is equipped  with a {\it K\"ahler calculus}. In particular, both
$({\cal K},D,\bar D^\dagger)$ and $({\cal K},\bar D,D^\dagger)$ are
differential BV algebras. As a consequence of (\ref{kahler_algebra}),
\begin{equation}
[\Box,D]=[\Box,\bar D]=[\Box,D^\dagger]=[\Box,\bar D^\dagger]=0~.
\end{equation}
We further assume that $\Box$ maps ${\rm Im}(\bar D^\dagger)$ bijectively onto
itself and the same for  ${\rm Im}(D^\dagger)$. Let us
denote by $G=\Box^{-1}$ its
inverse on these subspaces. Since $\Box$ commutes with
$D,\bar D,D^\dagger,\bar D^\dagger$ then  $G$ (wherever it is defined) commutes with the same operators. In
particular $G$ commutes with $D$ on ${\rm Im}(\bar D^\dagger)$ and with $\bar D$ 
on ${\rm Im}(D^\dagger)$. This assumption holds, for example when
${\cal K}$ admits a Hodge decomposition
\begin{equation}\label{eq:Hodge}
{\cal K}={\cal H}\oplus{\rm Im}(\Box)~,\qquad
{\cal H}=\ker\Box=\ker D\cap\ker D^\dagger\cap\ker\bar D\cap\ker\bar D^\dagger~,
\end{equation}
as in the compact K\"ahler case where it follows from  the positivity of the Hermitian inner product. On a
noncompact space such as ${\mathbb C}^3$, $\Box$ is not invertible on all of
${\rm Im}(\bar D^\dagger)$ since its kernel contains the solutions of the
linearized equations. The assumption must then be imposed on a suitable
function space, for example  we can consider the fields with sufficient fall-off, on which $G$
acts by convolution with the Green function of $\Box$. Alternatively in
perturbation theory $G=1/\Box$ ($1/k^2$ in momentum space) is understood as a formal inverse acting on internal lines, {\it i.e.} as the propagator.

\subsection{K\"ahler calculus with trace}

The trace introduced above is compatible only with $D$ and
$\bar D^\dagger$, see (\ref{eq:dgLie-int1}). For the full K\"ahler calculus
we require compatibility with all four operators.

\paragraph{Definition.}
A {\it K\"ahler calculus with trace} is a K\"ahler calculus on ${\cal K}$
together with a nondegenerate trace ${\rm Tr}:{\cal K}\to\mathbb C$ of
bi-degree $(-3,-3)$ such that for all homogeneous elements $a,b\in{\cal K}$ we have 
\begin{align}
&{\rm Tr}\big((Da)\,b\big)=(-1)^{|a|+1}{\rm Tr}(a\,Db)~,~~~
{\rm Tr}\big((\bar Da)\,b\big)=(-1)^{|a|+1}{\rm Tr}(a\,\bar Db)~,
\label{eq:Tr-derivations}\\
&{\rm Tr}\big((D^\dagger a)\,b\big)=(-1)^{|a|}{\rm Tr}(a\,D^\dagger b)~,~~~
{\rm Tr}\big((\bar D^\dagger a)\,b\big)=(-1)^{|a|}{\rm Tr}(a\,\bar D^\dagger b)~.
\label{eq:Tr-second-order}
\end{align}
In particular we can say that  ${\rm Tr}$ annihilates the images of all four operators.  

Some immediate consequences are the following:
\begin{itemize}
\item The Laplacian $\Box$ is self-adjoint and so is the Green operator $G$ on the
subspaces where it is defined
\begin{equation}
{\rm Tr}\big((\Box a)\,b\big)={\rm Tr}(a\,\Box b)~,\qquad
{\rm Tr}\big((Ga)\,b\big)={\rm Tr}(a\,Gb)~.
\end{equation}
\item When the Hodge decomposition (\ref{eq:Hodge}) holds, it is orthogonal
with respect to ${\rm Tr}$: ${\rm Tr}(h\,\Box x)={\rm Tr}\big((\Box h)\,x\big)=0$
for $h\in{\cal H}$.
\item Each of the two differential BV algebras
$({\cal K},D,\bar D^\dagger)$ and $({\cal K},\bar D,D^\dagger)$ satisfies the
assumptions of the previous subsection with the same trace. Therefore both
${\rm Im}(\bar D^\dagger)$ and ${\rm Im}(D^\dagger)$ carry cyclic dgLa
structures of the form (\ref{eq:algebra-L1}).
\item The relations (\ref{kahler_algebra}) and
(\ref{eq:Tr-derivations})--(\ref{eq:Tr-second-order}) are invariant under the
exchange
\begin{equation}\label{eq:exchange}
\big(D,\;\bar D,\;D^\dagger,\;\bar D^\dagger\big)\;\longmapsto\;
\big(\bar D,\;D,\;-\bar D^\dagger,\;-D^\dagger\big)~,
\end{equation}
under which $\Box\to-\Box$ and $G\to-G$. The signs in
(\ref{eq:exchange}) are needed for the two theories constructed below to
have literally the same gauge-fixed action.
\end{itemize}

\subsection{Canonical form of the action and the double copy}

Since we assume that  $\Box$ is invertible on ${\rm Im}(\bar D^\dagger)$ then every
$a\in{\rm Im}(\bar D^\dagger)$ has a canonical primitive
\begin{equation}\label{eq:canonical-primitive}
a=\bar D^\dagger\lambda~,\qquad
\lambda=\bar D Ga=\frac{\bar D}{\Box}\,a~,
\end{equation}
as follows from
$\bar D^\dagger\bar D Ga=(\Box-\bar D\bar D^\dagger)Ga=a$, where we used that
$Ga\in{\rm Im}(\bar D^\dagger)$ is $\bar D^\dagger$-closed.
Applying (\ref{eq:canonical-primitive}) to $Da\in{\rm Im}(\bar D^\dagger)$,
the primitive of $Da$ is $\bar D GDa=\frac{\bar D D}{\Box}a$ and therefore we have 
\begin{equation}
\langle b,Da\rangle={\rm Tr}\Big(b\,\frac{\bar D D}{\Box}\,a\Big)~.
\end{equation}
Using (\ref{eq:cubic-local})  the Chern-Simons type action
(\ref{eq:formal-CS}) takes the form
\begin{equation}\label{eq:CS-kahler}
S_{cl}[A]=\frac12{\rm Tr}\Big(A\,\frac{\bar D D}{\Box}\,A\Big)
+\frac16{\rm Tr}(A^3)~,\qquad
A\in{\rm Im}(\bar D^\dagger)\cap{\cal K}^{1,1}~,
\end{equation}
and analogously the BV action (\ref{eq:BV-basic-action}) becomes
\begin{equation}\label{eq:BV-kahler}
S_{BV}[\superA]=\frac12{\rm Tr}\Big(\superA\,\frac{\bar D D}{\Box}\,\superA\Big)
+\frac16{\rm Tr}(\superA^3)~,\qquad
\superA\in{\rm Im}(\bar D^\dagger)~,
\end{equation}
where in the cubic term we used that all components of $\superA$ have total
degree two, including ghost number. These expressions use only the K\"ahler
calculus and the compatibility (\ref{eq:dgLie-int1}).

If ${\cal K}$ is endowed with a K\"ahler calculus with trace
 then the exchange
(\ref{eq:exchange}) produces a second BV theory based on the differential BV
algebra $({\cal K},\bar D,-D^\dagger)$ but whose space of fields is
${\rm Im}(D^\dagger)$.
Its pairing uses the canonical primitive
$\lambda'=-DG\,a$ for $a=-D^\dagger\lambda'$ such  that the primitive of
$\bar Da$ is $-DG\bar Da=\frac{\bar D D}{\Box}a$, while the cubic term is
again ${\rm Tr}(\superA^3)$. Hence the second BV action is given by the same
expression (\ref{eq:BV-kahler}) but now with $\superA\in{\rm Im}(D^\dagger)$. Upon
imposing the gauge condition
\begin{equation}\label{eq:double-gauge}
\superA\in{\rm Im}(\bar D^\dagger)\cap{\rm Im}(D^\dagger)~,
\end{equation}
the two BV theories reduce to the same gauge-fixed action. As explained in
Appendix~C of \cite{Ben-Shahar:2025dci}, there is a whole
family of
solutions of the classical master equation parametrized by
$SL(2,\mathbb C)$ and all sharing the same gauge-fixed action.
We refer the
readers to \cite{Ben-Shahar:2025dci} for further details.

To summarize, a double copy theory in this paper consists of an algebra ${\cal K}$ with a trace and two halves, $(D,D^\dagger)$ and $(\bar D,\bar D^\dagger)$, which form a K\"ahler calculus with trace, with $\Box$ invertible on ${\rm Im}(\bar D^\dagger)$ and ${\rm Im}(D^\dagger)$. Its action is (\ref{eq:BV-kahler}), and in the gauge (\ref{eq:double-gauge}) the propagator is $D^\dagger\bar D^\dagger/\Box$, which agrees with the standard double copy in flat space.

\section{3D gravity with $\Lambda=0$}\label{s:3Dwithout}

In this section we consider 3D gravity with vanishing
cosmological constant. For each gravitational background $(e,\omega)$ solving
the Einstein equations we define a bi-graded commutative algebra ${\cal K}$
and construct operators $(D,\bar D,D^\dagger,\bar D^\dagger)$ satisfying the
K\"ahler calculus relations (\ref{kahler_algebra}), together with a
compatible trace. We then show that the Maurer-Cartan equation in bi-degree
$(1,1)$ describes deformations of the solution with the spin connection held
fixed. In three dimensions this equation admits a Chern--Simons-type action (if we further fix $\det e$ for the deformations of $e$),
which extends to the full BV formalism as in Section~\ref{s:double-copy}.
Several elements of the construction, namely the K\"ahler calculus and the
Maurer--Cartan equation, generalize directly to flat metric backgrounds in $d$
dimensions with the trace of bi-degree $(-d,-d)$. However, only for $d=3$ do we have 
 the cubic Chern-Simons action. Some aspects of this construction were anticipated
in \cite{Ben-Shahar:2025dci,Ben-Shahar:2026dgh}.

\subsection{Gravity background}

Let $B_3$ be a three-dimensional manifold. We work in Euclidean signature and
denote by
\begin{equation}
    e^a=e^a{}_\mu dx^\mu~,
    \qquad
    \omega^a{}_b=\omega^a{}_{\mu b}dx^\mu
\end{equation}
a coframe and an $\mathfrak{so}(3)$-valued spin connection respectively. The
coframe defines the metric $g_{\mu\nu}=\delta_{ab}e^a{}_\mu e^b{}_\nu$. In
first order variables the vacuum Einstein equations with vanishing
cosmological constant (for conventions see Appendix~\ref{a1-3Dgravity}) have the following form
\begin{align}
    de^a+\omega^a{}_b\wedge e^b&=0~,\label{s2-eq1}\\
    d\omega^a{}_b+\omega^a{}_c\wedge\omega^c{}_b&=0~.\label{s2-eq2}
\end{align}
We restrict to nondegenerate coframes $\det(e^a{}_\mu)\neq0$ and denote the
dual vector frame by $E_a=E_a{}^\mu\partial_\mu$ such that 
\begin{equation}\label{s2:frames-rel}
    E_a{}^\mu e^b{}_\mu=\delta_a{}^b~,
    \qquad
    E_a{}^\mu e^a{}_\nu=\delta^\mu{}_\nu~.
\end{equation}
 The equations \eqref{s2-eq1}-\eqref{s2-eq2} are defined in arbitrary  $d$ dimensions 
  and they describe the flat metrics on manifold $B_d$, we keep the dimension $d$ arbitrary for the time being. 

For the fixed solution $(e, \omega)$ we can define the connection $\nabla_\mu$ 
 which acts on internal indices through
$\omega$ and on tangent indices through an affine connection $\Gamma$.
Requiring the coframe (or equivalently the dual vector frame) to be covariantly
constant
\begin{align}
    \nabla_\mu e^a{}_\nu
    &=\partial_\mu e^a{}_\nu+\omega^a{}_{\mu b}e^b{}_\nu
      -\Gamma^\rho{}_{\mu\nu}e^a{}_\rho=0~,\\
    \nabla_\mu E_a{}^\nu
    &=\partial_\mu E_a{}^\nu-\omega^b{}_{\mu a}E_b{}^\nu
      +\Gamma^\nu{}_{\mu\rho}E_a{}^\rho=0~,
\end{align}
fixes
\begin{equation}
    \Gamma^\rho{}_{\mu\nu}
    =E_a{}^\rho\big(\partial_\mu e^a{}_\nu+\omega^a{}_{\mu b}e^b{}_\nu\big)~.
\end{equation}
Since $\omega$ is $\mathfrak{so}(d)$-valued then $\nabla_\mu g_{\nu\rho}=0$. The
torsion of $\Gamma$ is
$\Gamma^\rho{}_{\mu\nu}-\Gamma^\rho{}_{\nu\mu}
=E_a{}^\rho(de^a+\omega^a{}_b\wedge e^b)_{\mu\nu}$ and its curvature is
$E_a{}^\rho e^b{}_\sigma$ times the curvature of $\omega$. Hence
(\ref{s2-eq1})-(\ref{s2-eq2}) state that $\Gamma$ is the Levi-Civita
connection of $g$ and that it is flat (the curvature is zero). 
In particular every solution is
locally gauge equivalent to the flat trivialization
\begin{equation}\label{s2:flat-triv}
    \omega=0~,\qquad e^a{}_\mu=\delta^a{}_\mu~,\qquad \Gamma=0~,
\end{equation}
in suitable coordinates. All local identities below can therefore be checked
in (\ref{s2:flat-triv}) and the covariant expressions make the global structure
explicit.

\subsection{The K\"ahler calculus}

We study deformations of a fixed solution through deformations of its dual vector
frame  rather than through deformations of the corresponding flat
$\mathfrak{iso}(d)$-valued connection. Let $V$ be the rank $d$ internal
bundle on which $\mathfrak{so}(d)$ acts in the vector representation (with lower-case Latin indices $a,b$). The relevant algebra is the space of multivector fields valued in
$\wedge^\bullet V^*$
\begin{equation}\label{Gerstenhaber_3d}
    {\cal K}=\bigoplus_{p,q}{\cal K}^{p,q}~,\qquad
    {\cal K}^{p,q}=\Gamma\big(\wedge^pV^*\otimes\wedge^qTB_d\big)~,
\end{equation}
where $\Gamma(\cdot)$ denotes smooth sections. Let  $\theta^a$ and
$\psi_\mu$ be the odd generators of the two exterior factors with bi-degrees
$(1,0)$ and $(0,1)$ respectively, with $\psi_\mu$ representing $\partial_\mu$. Then
${\cal K}$ is the bi-graded commutative algebra of functions on
$(V[1]\oplus T^*[1])B_d$ as in Section~\ref{s:double-copy}. The frame
identifies $V\simeq T^*B_d$, $\theta^a\mapsto e^a{}_\mu dx^\mu$ and thus
${\cal K}$ is isomorphic to the algebra of multivector-valued differential
forms. It is the real  analogue of ${\rm PV}$ in
Appendix~\ref{a-Kahler} with $\theta^a$ and $\psi_\mu$ playing the roles of
$\theta^{\bar i}$ and $\psi_i$.

The induced connection on ${\cal K}$ is defined by
\begin{equation}
    \nabla_\mu=\partial_\mu
     -\omega^a{}_{\mu b}\,\theta^b\frac{\partial}{\partial\theta^a}
     +\Gamma^\rho{}_{\mu\nu}\,\psi_\rho\frac{\partial}{\partial\psi_\nu}~.
\end{equation}
It acts as a derivation, for example we have $\nabla_\mu(A_a\theta^a)=(\partial_\mu A_a-\omega^b{}_{\mu a}A_b)\theta^a$.
We define the following operators
\begin{equation}\label{s2:-Ddaggers}
\begin{aligned}
    D&=\theta^aE_a{}^\mu\nabla_\mu~,
    &\qquad
    \bar D&=\psi_\mu\,g^{\mu\nu}\nabla_\nu~,
    \\
    D^\dagger&=-\delta^{ab}\frac{\partial}{\partial\theta^a}E_b{}^\mu\nabla_\mu~,
    &
    \bar D^\dagger&=-\frac{\partial}{\partial\psi_\mu}\nabla_\mu~,
\end{aligned}
\end{equation}
of bi-degrees $(1,0)$, $(0,1)$, $(-1,0)$ and $(0,-1)$. Here $D$ and $\bar D$ are
derivations and $D^\dagger$ and $\bar D^\dagger$ are second-order
operators annihilating constants. Here the signs are chosen to be compatible with the later
discussion of the deformations of complex structure in 
Appendix~\ref{a-Kahler} and moreover they are chosen such that the bracket
(\ref{eq:bracket}) generated by $\bar D^\dagger$ is the Schouten bracket, see
below. Under the identification with multivector-valued forms,
$D=dx^\mu\nabla_\mu$ is the exterior covariant derivative and
$-\bar D^\dagger$ is the divergence with respect to the volume form
$(\det e)\,d^dx$. Neither $D$ nor $\bar D^\dagger$ involves an explicit metric
contraction.

Since $\nabla$ is torsion-free and flat and $\nabla e=0$, the operators
(\ref{s2:-Ddaggers}) satisfy the K\"ahler calculus relations
(\ref{kahler_algebra}) with
\begin{equation}
    \Box=-\nabla^\mu\nabla_\mu
\end{equation}
the positive Laplacian. In the flat trivialization (\ref{s2:flat-triv}),
$D=\theta^a\partial_a$, $\bar D=\psi_\mu\partial_\mu$,
$D^\dagger=-\partial_{\theta^a}\partial_a$ and
$\bar D^\dagger=-\partial_{\psi_\mu}\partial_\mu$ and the relations can be checked straightforwardly.

\paragraph{Bracket.} By (\ref{eq:bracket}) the operator $\bar D^\dagger$ generates
 the bracket
\begin{equation}\label{s2-bracket-K}
    \{a,b\}=(-1)^{|a|+1}\frac{\partial a}{\partial\psi_\mu}\,\nabla_\mu b
    -\nabla_\mu a\,\frac{\partial b}{\partial\psi_\mu}~.
\end{equation}
In the flat trivialization this is the Schouten bracket of multivector fields which
is extended to $\theta$'a linearly and on vector fields it is the ordinary Lie bracket.
In general its Jacobi identity follows from $(\bar D^\dagger)^2=0$ which
uses the flatness of $\nabla$. The background frame defines the element
\begin{equation}
    E=E_a{}^\mu\,\theta^a\psi_\mu\in{\cal K}^{1,1}~,
\end{equation}
and since $\nabla E=0$, (\ref{s2-bracket-K}) gives
\begin{equation}\label{s2:D-adE}
    D=\{E,-\}~,\qquad \{E,E\}=DE=0~,\qquad \bar D^\dagger E=0~.
\end{equation}
Thus the differential $D$ is generated by the background frame and
$D^2=0$ follows from $\{E,E\}=0$ and the Jacobi identity.

\subsection{Maurer--Cartan equation and deformed frames}

Consider a bi-degree $(1,1)$ element $A=A_a{}^\mu\theta^a\psi_\mu$ and its
Maurer-Cartan equation (\ref{eq:gen-MC})
\begin{equation}\label{s2-MC-general}
    DA+\frac12\{A,A\}=0~.
\end{equation}
By (\ref{s2:D-adE}) and since the bracket is symmetric on elements of total
degree two, this is equivalent to the following relations
\begin{equation}
    \{\widetilde E,\widetilde E\}=0~,\qquad
    \widetilde E=E+A=\widetilde E_a{}^\mu\,\theta^a\psi_\mu~,\qquad
    \widetilde E_a{}^\mu=E_a{}^\mu+A_a{}^\mu~.
\end{equation}
In coordinates the Maurer-Cartan equation (\ref{s2-MC-general}) reads as follows
\begin{equation}\label{s2-MC-cov}
    E_k{}^\nu\nabla_\nu A_s{}^\lambda
    -E_s{}^\nu\nabla_\nu A_k{}^\lambda
    +A_k{}^\nu\nabla_\nu A_s{}^\lambda
    -A_s{}^\nu\nabla_\nu A_k{}^\lambda=0~,
\end{equation}
or  since $\nabla E=0$ as
\begin{equation}\label{s2-MC-frame}
    \widetilde E_k{}^\nu\nabla_\nu\widetilde E_s{}^\lambda
    -\widetilde E_s{}^\nu\nabla_\nu\widetilde E_k{}^\lambda=0~.
\end{equation}
In the flat trivialization this is the double-copy equation derived in
\cite{Ben-Shahar:2026dgh}.

To interpret (\ref{s2-MC-frame}) geometrically, consider a triple
$X=(X_a)$ of vector fields on $B_d$ carrying an internal index, {\it i.e.} a
section of $V^*\otimes TB_d$, and define
\begin{equation}\label{s2-bracket}
    [X_k,X_s]_\omega
    :=[X_k,X_s]+\omega^a{}_k(X_s)\,X_a-\omega^a{}_s(X_k)\,X_a~,
\end{equation}
where on the right-hand side $[-,-]$ is the Lie bracket of vector fields and
$\omega^a{}_k(X)=\omega^a{}_{\mu k}X^\mu$. Using the vanishing torsion of
$\Gamma$, (\ref{s2-MC-frame}) is precisely
\begin{equation}
    [\widetilde E_k,\widetilde E_s]_\omega=0~,
\end{equation}
which are the components of $\{\widetilde E,\widetilde E\}=0$. Assume that
$\widetilde E$ is invertible and let $\widetilde e$ be its dual coframe. Then
\begin{equation}
    (d_\omega\widetilde e)^a(\widetilde E_k,\widetilde E_s)
    =-\widetilde e^a\big([\widetilde E_k,\widetilde E_s]_\omega\big)~,
    \qquad
    d_\omega\widetilde e^a:=d\widetilde e^a+\omega^a{}_b\wedge\widetilde e^b~.
\end{equation}
Thus the Maurer-Cartan equation is equivalent to $d_\omega\widetilde e^a=0$.
Since the flat spin connection $\omega$ is unchanged, $(\widetilde e,\omega)$
is another solution of (\ref{s2-eq1})-(\ref{s2-eq2}).

Let us remark on what it means to fix $\omega$. Since the equation of motion \eqref{s2-eq2}
 states that $\omega$ is flat then any two such connections are locally related by an $SO(d)$ gauge 
  transformation. Thus fixing $\omega$ is a local gauge choice rather than any restriction on 
   the space of solutions. However, globally two flat connections need not be gauge equivalent and they may 
    have different holonomies. Thus in this section we consider deformations of the coframe $e$ within  some fixed holonomy class of the spin connection $\omega$.

\subsection{Trace and actions}

In this subsection let us restrict our attention to the case $d=3$.
For the fixed solution $(e,\omega)$ the trace on ${\cal K}$ can be defined as follows
\begin{equation}\label{s2:trace}
    {\rm Tr}(a)=\int d^3x\,(\det e)^2\,d^3\theta\,d^3\psi\;a(x,\theta,\psi)~,
    \qquad
    \int d^3\theta\,d^3\psi\;\psi_1\psi_2\psi_3\,\theta^1\theta^2\theta^3=1~.
\end{equation}
This trace has bi-degree $(-3,-3)$ and the
factor $(\det e)^2$ plays the role of $\Omega_{1\cdots d}^2$ in
(\ref{eq:Berezin-trace}). Under a change of coordinates $x\to x'$ with Jacobian
$\mathcal J=\det(\partial x'/\partial x)$, $\psi_\mu$ transforms like
$\partial_\mu$ and the top coefficient times the measure transforms as
$a_{\rm top}\,d^3x=\mathcal J^{-2}a'_{\rm top}\,d^3x'$. This is compensated by
$\det e=\mathcal J\det e'$, which appears squared. Under local rotations $d^3\theta$ is invariant. The square makes ${\rm Tr}$ independent of the orientation.

The operators (\ref{s2:-Ddaggers}) are compatible with the trace in the sense
of (\ref{eq:Tr-derivations})-(\ref{eq:Tr-second-order}).  Hence
$({\cal K},D,\bar D,D^\dagger,\bar D^\dagger,{\rm Tr})$ is a K\"ahler
calculus with trace and the constructions from Section~\ref{s:double-copy}
apply. We assume that $\Box$ is invertible on ${\rm Im}(\bar D^\dagger)$
and ${\rm Im}(D^\dagger)$ in the sense discussed there, for instance on
$B_3={\mathbb R}^3$ with fields of sufficient decay at infinity. 

We aim to write down the local action which gives rise to the Maurer-Cartan equation (\ref{s2-MC-general})
 as the equation of motion. 
As in Section~\ref{s:double-copy} we impose the condition $\bar D^\dagger A=0$ which reads
$\nabla_\mu A_a{}^\mu=0$  since
$\bar D^\dagger A=\nabla_\mu A_a{}^\mu\,\theta^a$. This implies
$\{A,A\}=\bar D^\dagger(A^2)$ and thus the equation (\ref{s2-MC-general}) becomes
\begin{equation}\label{s2-formal-MC}
    DA+\frac12\bar D^\dagger\big(A^2\big)=0~,
    \qquad
    \bar D^\dagger A=0~.
\end{equation}
 The Maurer-Cartan equation (\ref{s2-MC-general}) does not
constrain the volume: for any $A\in{\cal K}^{1,1}$ it is equivalent to
$d_\omega\widetilde e^a=0$. The condition $\bar D^\dagger A=0$ enters only
through the restriction of the fields to ${\rm Im}(\bar D^\dagger)$ which is
needed for the pairing and hence for the action. This constraint requires that  on solutions 
of the Maurer-Cartan equation  $\det\widetilde e$ equals
$\det e$ up to a constant. Like in the Kodaira-Spencer theory we regard this restriction as a partial gauge fixing and the residual gauge
transformations are the volume-preserving diffeomorphisms generated by
$\epsilon\in{\rm Im}(\bar D^\dagger)\cap{\cal K}^{0,1}$.

By (\ref{eq:CS-kahler}), the classical action is
\begin{equation}\label{s2-covariant-action}
    S_{\rm cl}[A]
    =\int d^3x\,(\det e)^2\,d^3\theta\,d^3\psi
      \left(\frac12A\,\frac{\bar DD}{\Box}A+\frac16A^3\right),
    \qquad A\in{\rm Im}(\bar D^\dagger)\cap{\cal K}^{1,1}~,
\end{equation}
and its equation of motion is (\ref{s2-formal-MC}). In the flat
trivialization, with $\partial_\mu A_a{}^\mu=0$, the normalization
(\ref{s2:trace}) gives
\begin{equation}\label{s2-classical-action}
    S_{\rm cl}[A]
    =\int d^3x\,\epsilon^{abc}\epsilon_{\mu\nu\rho}
      \left(\frac12A_a{}^\mu\,\frac{\partial_b\partial^\nu}{\partial^2}\,A_c{}^\rho
      +\frac16A_a{}^\mu A_b{}^\nu A_c{}^\rho\right),
    \qquad \partial^2=\partial_\mu\partial^\mu=-\Box~.
\end{equation}
This is the double-copy action obtained previously in
\cite{Ben-Shahar:2021zww,Ben-Shahar:2026dgh}, describing deformations of flat
metrics and the action (\ref{s2-covariant-action}) is its covariantization for an arbitrary
solution $(e,\omega)$. As mentioned in the Introduction, on a general background the propagator cannot be stripped off, since $1/\Box$ also acts on the indices of $A$, but the K\"ahler calculus gives a prescription for the double copy in any coordinates and away from flat space. 

The BV extension is (\ref{eq:BV-kahler}) with $\superA\in{\rm Im}(\bar D^\dagger)$
and in the flat case it reproduces the BV master action constructed in
\cite{Ben-Shahar:2025dci}. Its ghost number zero part is
\begin{equation}\label{eq:gen-def-zero}
    \left.\superA\right|_{\gh=0}=b+A+C
    \in{\cal K}^{2,0}\oplus{\cal K}^{1,1}\oplus{\cal K}^{0,2}~,
\end{equation}
with $b=\frac12b_{ab}\theta^a\theta^b$ and
$C=\frac12C^{\mu\nu}\psi_\mu\psi_\nu$ both in ${\rm Im}(\bar D^\dagger)$.
  Thus the action  (\ref{s2-classical-action}) is a truncation of the BV theory with $b$ and $C$ 
the additional ghost number zero fields which we call generalized
classical deformations in Section~\ref{s:double-copy}, while the remaining
components of $\superA$ are ghosts and antifields. From the BV point of view it is
natural to include $b$ and $C$ as generalized classical deformations of the
gravity solution, perhaps with non-trivial backgrounds of their own too.

Mathematically our construction is related to the classical theory of flat manifolds and their moduli
spaces, see for example \cite{Charlap1986,kang2006moduli}. If $B_3$ is compact, the Hodge decomposition
(\ref{eq:Hodge}) holds and the K\"ahler identities give the $D\bar D^\dagger$-lemma. In analogy with the work
of Barannikov and Kontsevich \cite{Barannikov:1997dwc} we then expect a formal Frobenius manifold structure on
the extended moduli space, which besides the deformations of $e$ also contains the generalized deformations
$b$ and $C$; see Section~\ref{s:summary}.

\section{Calabi-Yau lift for 3D gravity with $\Lambda=0$}\label{s:Lambda-zero-6D}

In this section we lift  3D gravity with $\Lambda=0$ to
  a 6D Calabi-Yau manifold $M_6$ and explain that the Maurer-Cartan equation (\ref{s2-formal-MC}) corresponds to 
  the Kodaira-Spencer problem restricted to a specific class of complex structure deformations. Moreover 
   we construct the algebra homomorphism from the subalgebra of ${\rm PV}(M_6)$ to the algebra ${\cal K}$ of the Section \ref{s:3Dwithout}. It connects the K\"ahler calculi and the traces (up to normalization)
    and it maps the Kodaira-Spencer action to the action \eqref{s2-covariant-action}.

  \subsection{The complex structure on the vector bundle}

  Let us assume that a 3D manifold $B_3$ is equipped with
   coframe and spin connection $(e, \omega)$ and for the moment we do not require that they satisfy any equations.  Let $\pi:M_6 \rightarrow B_3$ be the  trivial rank-3  vector bundle with fibre $V$. We use the local coordinates $x^\mu$ on $B_3$ and linear coordinate $y^a$ on the fiber.
  In 3D as before we  define dual vector frame $E_b$ with the relations (\ref{s2:frames-rel}).
   On $M_6$ we introduce the following basis of one forms
   \begin{eqnarray}
       e^a = \pi^* (e^a)~,~~~~~\coframe6d^a = dy^a + \omega^a_{~b} y^b
   \end{eqnarray}
  and the dual vector frames
  \begin{eqnarray}
      R_a = \frac{\partial}{\partial y^a}~,~~~~~~
      {\cal E}_a = E_a - \omega^b_{~c} (E_a) y^c R_b~,
  \end{eqnarray}
 where ${\cal E}_a$ is the horizontal lift of $E_a$  and so  $E_a = \pi_* ({\cal E}_a)$, $\pi_* R_a=0$. 
On $M_6$ the following relations hold
  \begin{eqnarray}
      e^a(R_b)=0~,~~~~\coframe6d^a(R_b) = \delta^a_b~,~~~~
      e^a (\mathcal E_b) = \delta^a_b~,~~~~\coframe6d^a (\mathcal E_b)=0~.
  \end{eqnarray}

  Let us define the almost-complex structure $J$  on vector frames as follows
 \begin{eqnarray}\label{eq:def-CS-vector}
     J(R_a)= \mathcal E_a~,~~~~~J(\mathcal E_a) = - R_a~.
 \end{eqnarray}
  Under local $SO(3)$ frame changes, $R_a$ and $\mathcal E_a$ transform identically, so $J$ is globally defined.
   Its dual action on one-forms  gives
  \begin{eqnarray}
      J^*(e^a) = \coframe6d^a~,~~~~ J^*(\coframe6d^a) = - e^a~.
  \end{eqnarray}
 We can introduce the basis of $(1,0)$ and $(0,1)$ forms
 \begin{eqnarray}
      \xi^a = \coframe6d^a + i e^a~,~~~~~ \bar{\xi}^a = \coframe6d^a - i e^a~,~~~~~
      J^*(\xi^a) = i \xi^a~,~~~~~J^*(\bar{\xi}^a) = -i \bar{\xi}^a~.
 \end{eqnarray}
The  dual basis of $(1,0)$ and $(0,1)$ vectors is defined 
 \begin{eqnarray}
     Z_a = \frac{1}{2} ( R_a - i {\cal E}_a)~,~~~~\bar{Z}_a = \frac{1}{2} (R_a + i {\cal E}_a)~.
 \end{eqnarray}
  such that
  \begin{eqnarray}
       \xi^b(Z_a)=\bar\xi^b(\bar Z_a)=\delta^b_a~,\qquad
       \xi^b(\bar Z_a)=\bar\xi^b(Z_a)=0~.
   \end{eqnarray}
  Note that $\pi_*Z_a = - \frac{i}{2} E_a$ and $\pi_* \bar{Z}_a= \frac{i}{2} E_a$. 
 
 {\bf Integrability:} Let us introduce the torsion and curvature 
\begin{equation}\label{eq:def_eoms_3d}
    T^a:=de^a+\omega^a{}_{b}\wedge e^b,
 \qquad
 F^a{}_{b}:=d\omega^a{}_{b}+\omega^a{}_{c}\wedge\omega^c{}_{b}.
\end{equation}
  Integrability of the complex structure
  means that each $d\xi^a$ has no $(0,2)$ component. Direct calculation gives
  \begin{eqnarray}
      d\xi^a = - \omega^a_{~b}\wedge  \xi^b +  F^a{}_{b} y^b + i T^a ~.
  \end{eqnarray}
 The first term has no $(0,2)$ component because it contains $\xi^b$.
   The horizontal remainder has vanishing $(0,2)$ component only if it vanishes. 
    This is due to the following fact: any horizontal two form can be written as $\frac{1}{2}\beta_{ab} e^a \wedge e^b$ and its $(0,2)$ component is $-\frac{1}{8} \beta_{ab} \bar{\xi}^a \wedge \bar{\xi}^b$. 
   Thus by requiring that $d\xi^a$ has no $(0,2)$ component for any $y$ and using that $T$ and $F$ are real
 we get the equations $T=0$ and $F=0$. 
   Thus $J$ is integrable precisely when the $\Lambda=0$ Einstein equations hold, and then
     \begin{eqnarray}\label{dxi_consequence}
         d\xi^a + \omega^a_{~b}\wedge \xi^b =0~,~~~~~ d\bar{\xi}^a + \omega^a_{~b}\wedge \bar{\xi}^b =0~.
     \end{eqnarray}
  In the dual vector basis these conditions correspond to the following brackets
  \begin{eqnarray}\label{eq:vector-int-omega}
       [Z_a,Z_b]_\omega=[\bar Z_a,\bar Z_b]_\omega=[Z_a,\bar Z_b]_\omega=0~.
   \end{eqnarray}
  Here the bracket $[~,~]_\omega$ is defined 
   \begin{eqnarray}\label{eq:def-bracket-omega}
  [U_a,W_b]_\omega:=[U_a,W_b]+\omega^c{}_{a}(W_b)U_c-\omega^c{}_{b}(U_a)W_c~,
   \end{eqnarray}
 on two vector fields with internal indices $a$ and $b$. 
 Here $[-,-]$ is the ordinary Lie bracket and $\omega$ is pulled back from $B_3$ to $M_6$.  
  The bracket $[~,~]_\omega$ is the Lie bracket if $\omega$ is flat and this bracket is the natural 
   extension of ordinary Lie bracket to the Lie algebra valued fields.

In the flat trivialization \eqref{s2:flat-triv} we have $e^a=dx^a$ and $\xi^a = dz^a$ and $Z_a = \partial_{z^a}$. Locally $M_6$ is 
   $\mathbb{C}^3$ with the standard complex structure. 

\subsection{Calabi-Yau structure}

On a gravity solution  the following tensors define a Calabi-Yau structure on $M_6$
\begin{eqnarray}
    \varpi    = \delta_{ab} \coframe6d^a \wedge e^b= \frac{i}{2} \delta_{ab} \xi^a \wedge \bar{\xi}^b~,\\
    \Omega = \xi^1 \wedge \xi^2 \wedge \xi^3~,\\
    g_6 = \delta_{ab} (\coframe6d^a \otimes \coframe6d^b + e^a \otimes e^b )~,
\end{eqnarray}
 where $g_6$ is a Hermitian metric, $\varpi$ its K\"ahler form and $\Omega$ the holomorphic volume form. 
  The algebraic compatibility is obvious from the definition. 
  The K\"ahler form is closed if $T=0$ and $F=0$ since 
 \begin{eqnarray}
    d\varpi=\delta_{ab}\bigl(F^a{}_{c}y^c\wedge e^b-\coframe6d^a\wedge T^b\bigr)=0~.
 \end{eqnarray}
 The relation $d\xi^a=-\omega^a{}_{b}\wedge\xi^b$ also gives
\begin{equation}
 d\Omega=-\operatorname{tr}(\omega)\wedge\Omega=0~,
 \end{equation}
 since $\omega$ is $\mathfrak{so}(3)$-valued. Thus $\Omega$ is holomorphic.
 Finally we have the following relation 
   \begin{eqnarray}
       \frac{\varpi^3}{3!}=\frac{i}{8}\Omega\wedge\bar\Omega~.
   \end{eqnarray}

For the future discussion let us discuss the Levi-Civita connection in the adapted frame. 
On a solution $F^a{}_b=0$ and $T^a=0$ the connection is defined by the following expressions
\begin{equation}\label{s4:LC-frame}
    \nabla\xi^a=-\omega^a{}_b\,\xi^b~,~~~
    \nabla\bar\xi^a=-\omega^a{}_b\,\bar\xi^b~,~~~
    \nabla Z_a=\omega^b{}_a\,Z_b~,~~~
    \nabla\bar Z_a=\omega^b{}_a\,\bar Z_b~,
\end{equation}
with $\omega$ pulled back to $M_6$ the connection  is torsion-free by (\ref{dxi_consequence})
and metric compatible since $\omega$ is antisymmetric. It is therefore the Levi-Civita
connection of $g_6$ and it coincides with the Chern connection since $g_6$
is K\"ahler.  In particular on frame components of tensors $\nabla$ acts
through $\omega$ on the frame indices. For example, take a tensor
$\mu_a{}^b\,\bar\xi^a\otimes Z_b$ and a vector field $X$ on $M_6$
 then covariant derivative acts as
\begin{equation}\label{s4:nabla-mu}
    \nabla_X\mu_a{}^b=X(\mu_a{}^b)-\omega^c{}_a(X)\,\mu_c{}^b
    +\omega^b{}_c(X)\,\mu_a{}^c~,
\end{equation}
which has the same form as the connection $\nabla$ of
Section~\ref{s:3Dwithout} on internal indices. Note that
$\omega(R_a)=0$ and $\omega({\cal E}_a)=\omega(E_a)$, so that
$\omega(\bar Z_a)=\frac i2\,\omega(E_a)$ and
$\omega(Z_a)=-\frac i2\,\omega(E_a)$.

  Within this ansatz the K\"ahler form is not unique. Introduce  $h_{ab}$ which is globally defined, positive,
   symmetric and covariantly constant 
\begin{equation}
dh_{ab}-\omega^c{}_{a}h_{cb}-\omega^c{}_{b}h_{ac}=0~,
 \end{equation}
  here as before by $\omega$ we understand the pull-back from $B_3$. This condition implies that $d (\det h)=0$
   and so $\det h = {\rm constant}$. We can define the deformed K\"ahler form and deformed metric 
   \begin{equation}
       \varpi_h    =   \frac{i}{2} h_{ab} \xi^a \wedge \bar{\xi}^b~,~~~~
        g_6^h = h_{ab} (\coframe6d^a \otimes \coframe6d^b + e^a \otimes e^b )
   \end{equation}
    and it is straightforward to check all Calabi-Yau properties assuming now $\Omega_h=\sqrt{\det h}\,\Omega$.
 This ambiguity in $h_{ab}$ is a simple family of K\"ahler deformations since we do not change the complex structure.  

 The generalized deformations $b$ and $C$ in (\ref{eq:gen-def-zero}) do not deform $J$ as a complex
structure. Under the map $\Phi$ in (\ref{s4:Phi}) they correspond to fibre-independent $(0,2)$-forms and
bivector fields on $M_6$, which together with the Beltrami differential describe deformations of $J$ as a
generalized complex structure \cite{Gualtieri:2004}; see Remark~\ref{s6:rem-generalized} for $\Lambda<0$.
Their meaning in terms of three-dimensional geometry is an open question.

\subsection{Complex deformations in 6D and reduction to 3D}

The deformations of the complex structure are described by $\mu=\mu_{\bar{i}}^j\,d\bar z^{\bar{i}}\otimes\partial_{z^j}$ as reviewed in 
 the Appendix~\ref{a3-KS}. On our $M_6$ we have the preferred basis of the forms 
 $(\xi^a, \bar{\xi}^a)$ and its dual basis of the vectors $(Z_a, \bar{Z}_a)$. 
 Thus we can write $\mu$ using this basis
\begin{equation}
    \mu=\mu_a{}^b\,\bar\xi^a\otimes Z_b~,\qquad
    \mu_a{}^b=\mu_{\bar i}{}^j\,\bar Z_a{}^{\bar i}\,\xi^b{}_j~,
\end{equation}
where $\bar Z_a=\bar Z_a{}^{\bar i}\partial_{\bar i}$ and
$\xi^b=\xi^b{}_jdz^j$ in local holomorphic coordinates. Thus the deformed $(0,1)$
vectors are
\begin{equation}
    \widetilde{\bar Z}_a=\bar Z_a+\mu_a{}^b Z_b~.
\end{equation}
  Let us discuss the integrability in the adapted frame. The deformed complex
structure is integrable if and only if the distribution spanned by the
$\widetilde{\bar Z}_a$ is involutive, i.e.\
$[\widetilde{\bar Z}_a,\widetilde{\bar Z}_c]\in{\rm span}\{\widetilde{\bar Z}_e\}$,
where $[~,~]$ is the standard Lie bracket of vector fields.
By \eqref{eq:def-bracket-omega},
$[\widetilde{\bar Z}_a,\widetilde{\bar Z}_c]_\omega-[\widetilde{\bar Z}_a,\widetilde{\bar Z}_c]
=\omega^e{}_a(\widetilde{\bar Z}_c)\,\widetilde{\bar Z}_e-\omega^e{}_c(\widetilde{\bar Z}_a)\,\widetilde{\bar Z}_e$
lies in ${\rm span}\{\widetilde{\bar Z}_e\}$. Therefore involutivity is
equivalent to
$[\widetilde{\bar Z}_a,\widetilde{\bar Z}_c]_\omega\in{\rm span}\{\widetilde{\bar Z}_e\}$,
which is manifestly covariant under local rotations of the fibre.
 
We now compute this bracket keeping $\omega$. Expanding by the Leibniz rule
and using \eqref{eq:vector-int-omega} for the background brackets  we get
the Lie bracket 
\begin{equation}
\begin{aligned}
    [\widetilde{\bar Z}_a,\widetilde{\bar Z}_c]_\omega
    ={}& \Big (\nabla_{\bar Z_a}\mu_c{}^d-\nabla_{\bar Z_c}\mu_a{}^d
    +\mu_a{}^b\,\nabla_{Z_b}\mu_c{}^d-\mu_c{}^b\,\nabla_{Z_b}\mu_a{}^d \Big ) Z_d~,
\end{aligned}
\end{equation}
  where we use the definition for the connection \eqref{s4:nabla-mu}. 
 The right-hand side lies in
${\rm span}\{Z_d\}$ and it intersects ${\rm span}\{\widetilde{\bar Z}_e\}$
only in zero. Hence the deformed complex structure is integrable if and only
if $ [\widetilde{\bar Z}_a,\widetilde{\bar Z}_c]_\omega$ vanishes 
\begin{equation}\label{s4-KS-local}
    \nabla_{\bar Z_a}\mu_c{}^d-\nabla_{\bar Z_c}\mu_a{}^d
    +\mu_a{}^b\,\nabla_{Z_b}\mu_c{}^d-\mu_c{}^b\,\nabla_{Z_b}\mu_a{}^d=0~.
\end{equation}
This is the integrability condition (\ref{integrab-cond}) written in the
adapted frame.  

For the flat trivialization $\omega=0$ the background vectors commute and thus
$[\widetilde{\bar Z}_a,\widetilde{\bar Z}_c]$ has components along the $Z_d$
only. For small $\mu$, closure of the deformed distribution is therefore
equivalent to $[\widetilde{\bar Z}_a,\widetilde{\bar Z}_c]=0$ 
\begin{equation}\label{s4-KS-local-omega-zero}
    \bar Z_a(\mu_c{}^d)-\bar Z_c(\mu_a{}^d)
    +\mu_a{}^bZ_b(\mu_c{}^d)-\mu_c{}^bZ_b(\mu_a{}^d)=0~,
\end{equation}
where $Z_a$, $\bar Z_a$ act on the coefficient functions. This is the
integrability condition (\ref{integrab-cond}) in the adapted frame with $\omega=0$. 

Now let us look at the $y$-independent sector. Consider coefficients $\mu_a{}^b(x)$
that do not depend on the fibre coordinates and this condition is preserved by
local rotations. On such
components $R_a(\mu)=0$ and $\omega(R_a)=0$ and thus $\nabla_{R_a}\mu=0$. Furthermore we have
$\nabla_{{\cal E}_a}\mu=\nabla_a\mu$  with $\nabla_a=E_a{}^\nu\nabla_\nu$ the
covariant derivative of Section~\ref{s:3Dwithout} on internal indices and thus on $y$-independent 
 $\mu$ we have the following 
\begin{equation}
    \nabla_{\bar Z_a}\mu=\frac i2\,\nabla_a\mu~,\qquad
    \nabla_{Z_a}\mu=-\frac i2\,\nabla_a\mu~,
\end{equation}
and (\ref{s4-KS-local}) becomes
\begin{equation}\label{s4-reduced-local}
    \nabla_a\mu_c{}^d-\nabla_c\mu_a{}^d-\mu_a{}^b\,\nabla_b\mu_c{}^d
    +\mu_c{}^b\,\nabla_b\mu_a{}^d=0~.
\end{equation}
If we define now
\begin{equation}\label{s4:A-from-mu}
    A_a{}^\mu=-\mu_a{}^b\,E_b{}^\mu~,\qquad\text{equivalently}\qquad
    E_a+A_a=E_a-\mu_a{}^bE_b=\frac2i\,\pi_*\widetilde{\bar Z}_a~,
\end{equation}
then since $\nabla E=0$ we have $\nabla_\nu A_a{}^\lambda=-(\nabla_\nu\mu_a{}^b)E_b{}^\lambda$,
and the left-hand side of (\ref{s2-MC-cov}) with $(k,s)=(a,c)$ equals
$-E_d{}^\lambda$ times the left-hand side of (\ref{s4-reduced-local}). Thus
(\ref{s4-reduced-local}) is precisely (\ref{s2-MC-cov}), {\it i.e.}
$[E_a+A_a,E_c+A_c]_\omega=0$. For consistency with 3D we assume that $\mu_a{}^b$ is real 
and $y$-independent and in this case we can map the relevant deformations of 3D and 6D theories.    
 
This correspondence holds at the level of the algebras and relevant operations. Let
${\rm PV}_0(M_6)\subset{\rm PV}(M_6)$ be the subalgebra of polyvector-valued
forms whose components in the frame $(\bar\xi^a,Z_a)$ are independent of $y$. 
It is preserved by the operators (\ref{KS_kahler_algebra}) and thus we consider 
$({\rm PV}_0(M_6), D, \bar{D}, D^\dagger, \bar{D}^\dagger)$. Define the algebra
homomorphism
\begin{equation}\label{s4:Phi}
    \Phi:{\rm PV}_0(M_6)\longrightarrow{\cal K}~,\qquad
    \Phi(\bar\xi^a)=-2i\,\theta^a~,\qquad
    \Phi(Z_a)=-\frac i2\,E_a{}^\mu\psi_\mu~,
\end{equation}
acting as the identity on coefficient functions of $x$. In other words  $Z_a$ is
mapped to $\pi_*Z_a$ and $\bar\xi^a$ to the dual of $\pi_*\bar Z_a$. Then
$\Phi$ is a bijection, $\Phi(\mu)=A$ with $A$ as in (\ref{s4:A-from-mu}), and
\begin{equation}\label{s4:Phi-intertwines}
    \Phi\circ D=D\circ\Phi~,\qquad
    \Phi\circ\bar D^\dagger=\bar D^\dagger\circ\Phi~,\qquad
    \Phi\circ\bar D=\frac12\bar D\circ\Phi~,\qquad
    \Phi\circ D^\dagger=\frac12D^\dagger\circ\Phi~,
\end{equation}
where on the left the operators are (\ref{KS_kahler_algebra}) on $M_6$ and on
the right (\ref{s2:-Ddaggers}) on $B_3$. The factor $\frac12$ comes from the
normalization $g_{a\bar b}=\frac12\delta_{ab}$, and correspondingly
$\Phi\circ\Box=\frac12\Box\circ\Phi$. It cancels in the canonical primitive
$h=\bar D/\Box$ and in the kinetic operator $\bar DD/\Box$. Since $\Phi$
intertwines $\bar D^\dagger$, it also intertwines the brackets (\ref{KS-bracket})
and (\ref{eq:bracket}). Consequently:
\begin{itemize}
\item The Kodaira-Spencer equation
$D\mu+\frac12\{\mu,\mu\}=0$ for $\mu\in{\rm PV}_0^{1,1}$ is mapped to the
Maurer-Cartan equation (\ref{s2-MC-general}) for $A=\Phi(\mu)$. Real
coefficients $\mu_a{}^b$ correspond to real frames and complex coefficients
correspond to complexified frames.
\item The divergence constraint of Appendix~\ref{a3-KS} is mapped to that of
Section~\ref{s:3Dwithout},
\begin{equation}
    \bar D^\dagger\mu=0
    \quad\Longleftrightarrow\quad
    \nabla_j\mu_{\bar i}{}^j=0
    \quad\Longleftrightarrow\quad
    \nabla_\nu A_a{}^\nu=0
    \quad\Longleftrightarrow\quad
    \bar D^\dagger A=0~,
\end{equation}
where $\nabla_j$ is the Levi-Civita connection of $g_6$. Hence
(\ref{KS-divergence-MC}) is mapped to (\ref{s2-formal-MC}). Integrability
alone gives only (\ref{s2-MC-general}); the full system (\ref{s2-formal-MC})
requires the divergence constraint on both sides.
\item For $y$-independent integrands the trace (\ref{KS_trace}) on $M_6$
factorizes as
\begin{equation}
    {\rm Tr}_{M_6}(a)=c\;{\rm Vol}(F)\;{\rm Tr}_{B_3}\big(\Phi(a)\big)~,
\end{equation}
where ${\rm Tr}_{B_3}$ is (\ref{s2:trace}) and ${\rm Vol}(F)$ is the volume of
the fibre and $c$ is a constant ($c=-8i$ for the orientation defined by
$\varpi^3$). The fibre volume is infinite for the $\mathbb R^3$ fibre and
the relation is understood formally. Up to this
normalization the Kodaira-Spencer action (\ref{KS-action}) restricted to
${\rm PV}_0$ is the action (\ref{s2-covariant-action}).
\end{itemize}
Thus we can conclude that the gravitational Maurer-Cartan problem of Section~\ref{s:3Dwithout},
together with its K\"ahler calculus, trace and action is the
Kodaira-Spencer theory on $M_6$ restricted to $y$-independent deformations. This reduction works 
 both at the level of the classical action and of the full BV action as long as we restrict to $y$-independent fields.
 For the constant frame on $\mathbb R^3$, where $M_6=\mathbb C^3$, the Kodaira-Spencer equation on a three dimensional real slice was obtained from the double copy of Chern-Simons theory in \cite{Bonezzi:2024dlv}.

\begin{remark}
Since $\Phi$ is a bijection and (\ref{s4-reduced-local})
is equivalent to (\ref{s2-MC-cov}) then real solutions $\mu\in{\rm PV}_0^{1,1}$ of (\ref{KS-MC}) correspond to real
solutions $A$ of (\ref{s2-MC-general}), {\it i.e.} to solutions $(\widetilde e,\omega)$ of (\ref{s2-eq1})-(\ref{s2-eq2}) with the spin connection held fixed. 
The divergence constraint
$\bar D^\dagger\mu=0$ is mapped by $\Phi$ to $\nabla_\nu A_a{}^\nu=0$ which on solutions fixes the volume form of the deformed frame up to a constant, see
Section~\ref{s:3Dwithout}. It is therefore a unimodular partial gauge
fixing of diffeomorphisms, the three-dimensional counterpart of the
Tian-Todorov choice of a divergence-free Beltrami differential.
\end{remark}

\section{3D gravity with negative $\Lambda$}\label{s:3DwithLambda}

In this Section we extend the construction of Section~\ref{s:3Dwithout} to
Euclidean 3D gravity with negative cosmological constant $\Lambda = - \lambda^2 <0$. There
are two new features. First of all, the coframe and the spin connection are deformed
together and they can be packaged into a single complex coframe or its dual. In particular the differential BV algebra ${\cal K}_{\mathbb C}$ is complex. 
The second feature is that the operators $\bar D$ and $D^\dagger$ of the K\"ahler calculus require an additional
datum, a positive definite Hermitian matrix $H_{ab}$ on $B_3$, locally given by a K\"ahler potential. It exists
locally for every solution, but globally only for special ones. In Section~\ref{s:6Dwith-Lambda} this construction
is related to Kodaira-Spencer theory on a 6D complex manifold and the question of global existence
of the K\"ahler calculus is addressed.

\subsection{Gravity deformations}

Let $\Lambda=-\lambda^2$ with $\lambda>0$ and let
$(e,\omega)$ be a real solution of the 3D Einstein equations \eqref{app-eqm1}-\eqref{app-eqm2} 
 with $e$ nondegenerate.
We use the convention $\omega^a{}_b=\epsilon^a{}_{cb}\omega^c$ and  define the flat $sl(2,\mathbb{C})$ connection
\begin{equation}\label{complex_connection}
{\cal A}^a= \omega^a + i \lambda e^a~,~~~~~
  \bar{\cal A}^a= \omega^a - i \lambda e^a~,  
\end{equation}
such that 
\begin{equation}\label{complex_flat_connection}
    d {\cal A}^a + \frac{1}{2} \epsilon^a_{~~bc} {\cal A}^b \wedge {\cal A}^c =0~,
\end{equation}
 and $\bar{\cal A}^a$ is flat as well. 
 We want to study the deformations $e\rightarrow e_{\rm new}=e + \delta e$ and $\omega \rightarrow \omega_{\rm new} = \omega + \delta \omega$ which we can combine into ${\cal A}_{\rm new}= \omega_{\rm new} + i \lambda e_{\rm new} = {\cal A} + \delta {\cal A}$ or its complex conjugate $\bar{\cal A}_{\rm new}$. We keep ${\cal A}$ as the background  and define the complex coframe as follows 
 \begin{equation}
     \bar{\cal A}_{\rm new} = {\cal A} - 2i \lambda q~,
 \end{equation}
  such that 
  \begin{equation}\label{def_q}
    q^a = e^a + \frac{1}{2} \delta e^a + \frac{i}{2\lambda} \delta\omega^a ~. 
  \end{equation}
 Since we assume $e$ to be invertible then $q$ is invertible for small enough deformations. 
  Since $q$ is a difference of two flat $sl(2,\mathbb{C})$ connections 
   we have the following equation
   \begin{equation}\label{s5:q-eq}
      d q^a + \epsilon^a_{~~bc} {\cal A}^b \wedge q^c - i \lambda \epsilon^a_{~~bc} q^b \wedge q^c =0 ~.
   \end{equation}
  Thus solutions of
(\ref{s5:q-eq}) close to $e$ are in one-to-one correspondence with real
solutions of the Einstein equations close to $(e,\omega)$. Unlike the case
$\Lambda=0$, no gauge choice for the spin connection is needed.  

Let $X_a=E_a+A_a$ be the complex frame dual to $q$
\begin{equation}
    q^a{}_\mu\,(E_b{}^\mu+A_b{}^\mu)=\delta^a{}_b~,\qquad
    q^a{}_\mu\,(E_a{}^\nu+A_a{}^\nu)=\delta^\nu{}_\mu~,
\end{equation}
where $A_a=A_a{}^\mu\partial_\mu$ is a complex deformation of the background
frame. Evaluating (\ref{s5:q-eq}) on $(X_a,X_b)$ and using the identity
$dq^c(X_a,X_b)=-q^c([X_a,X_b])$ we get
\begin{equation}\label{Ads-deform}
    [X_a,X_b]_{\cal A}=-2i\lambda\,\epsilon_{ab}{}^c\,X_c~,
  \end{equation}
 with the bracket 
$[-,-]_{\cal A}$ defined as follows
\begin{equation}
      [X_a,X_b]_{\cal A}:=[X_a,X_b]+{\cal A}^c{}_a(X_b)\,X_c-{\cal A}^c{}_b(X_a)\,X_c~,
\end{equation}
where $[-,-]$ is the ordinary Lie bracket of vector fields.
This new bracket satisfies the Jacobi identity since ${\cal A}$ is flat.
In components equation \eqref{Ads-deform} is
\begin{equation}\label{Ads-deform-2}
    [X_a,X_b]^\nu+{\cal A}^c{}_{\mu a}\,X_b^\mu X_c^\nu
    -{\cal A}^c{}_{\mu b}\,X_a^\mu X_c^\nu+2i\lambda\,\epsilon_{ab}{}^c\,X_c^\nu=0~.
\end{equation}
 
To summarise: for a fixed solution $(e,\omega)$ (with dual frame $E$ and flat
connection ${\cal A}$) we regard (\ref{Ads-deform}) as an equation for the
complex field $A$ which encodes the deformation of the gravity solution. For
$A$ sufficiently small the frame $E+A$ is invertible  and every solution
corresponds to a genuine deformation $(e+\delta e,\omega+\delta\omega)$ of the
real gravity solution, with a well defined metric
$g_{\mu\nu}=\delta_{ab}(e+\delta e)^a{}_\mu(e+\delta e)^b{}_\nu$.

\subsection{The differential BV algebra}

We introduce here a differential BV algebra having (\ref{Ads-deform})
as Maurer-Cartan equations. We  consider the complexification ${\cal K}_{\mathbb C}={\cal K}\otimes\mathbb C$ of
the algebra defined in (\ref{Gerstenhaber_3d}). It is the commutative associative algebra of complex multivector fields on
$B_3$ valued in $\wedge^\bullet\mathfrak{so}(3)^*$.
It has odd generators $\theta^a$ of bi-degree $(1,0)$ carrying the
$\mathfrak{so}(3)$ index and $\psi_\mu$ of bi-degree $(0,1)$ representing
$\partial_\mu$. Define the connection operator 
\begin{equation}
    \nabla^{\cal A}_\mu=\partial_\mu
    -{\cal A}^a{}_{\mu b}\,\theta^b\frac{\partial}{\partial\theta^a}
    +\Gamma^\rho{}_{\mu\nu}\,\psi_\rho\frac{\partial}{\partial\psi_\nu}~,
\end{equation}
where $\Gamma$ is the Levi-Civita connection of $g$. The second-order operator is defined as follows
\begin{equation}\label{s5:Dbd-coord}
    \bar D^\dagger=-\frac{\partial}{\partial\psi_\mu}\nabla^{\cal A}_\mu
    =-\frac{\partial}{\partial\psi_\mu}\Big(\partial_\mu
    +\partial_\mu\log\det e\Big)
    -{\cal A}^a{}_{\mu b}\,\theta^b
      \frac{\partial^2}{\partial\psi_\mu\,\partial\theta^a}
\end{equation}
where the $\psi$-part is  minus the divergence with respect to
$\det e\,d^3x=\sqrt g\,d^3x$ and the $\theta$-part involves ${\cal A}$. 
 By direct calculation we can check that $(\bar D^\dagger)^2=0$ using the flatness of ${\cal A}$.   
 The overall minus sign  is compatible with our conventions from 
Section~\ref{s:double-copy} and Appendix~\ref{a-Kahler}.   The bracket
(\ref{eq:bracket}) generated by $\bar D^\dagger$ has the following form 
\begin{equation}
    \{a,b\}=(-1)^{|a|+1}\frac{\partial a}{\partial\psi_\mu}\,\nabla^{\cal A}_\mu b
    -\nabla^{\cal A}_\mu a\,\frac{\partial b}{\partial\psi_\mu}~,
\end{equation}
which is the ${\cal A}$-twisted Schouten bracket and on elements $X=X_a{}^\mu\theta^a\psi_\mu$ 
of bi-degree $(1,1)$
it reproduces (\ref{Ads-deform-2})
\begin{equation}
    \{X,X\}=\theta^a\theta^b\,\big([X_a,X_b]_{\cal A}\big)^\mu\psi_\mu~.
\end{equation}
The bracket is complex because ${\cal A}$ is complex. Introduce the derivation of bi-degree $(1,0)$
\begin{equation}
    \delta_\lambda=i\lambda\,\epsilon_{ab}{}^c\,\theta^a\theta^b
    \frac{\partial}{\partial\theta^c}~,
\end{equation}
which is $\lambda$ times a multiple of the Chevalley-Eilenberg differential of
$\mathfrak{so}(3)$. Then (\ref{Ads-deform}) is equivalent to
\begin{equation}\label{s5:X-MC}
    \frac12\{X,X\}+\delta_\lambda X=0~.
\end{equation}
 $\delta_\lambda$ satisfies $\delta_\lambda^2=0$, it is a derivation of the bracket, and
it anticommutes with $\bar D^\dagger$, $\delta_\lambda\bar D^\dagger+\bar D^\dagger\delta_\lambda=0$.
The last property holds because $\delta_\lambda$ acts only on $\theta$ with constant
coefficients, while the $\theta$-dependent part of $\bar D^\dagger$ is the coadjoint
action of ${\cal A}_\mu$ on $\wedge^\bullet\mathfrak{so}(3)^*$, which commutes with the Chevalley--Eilenberg differential.
 The background frame defines
$E=E_a{}^\mu\theta^a\psi_\mu$ and it satisfies 
\begin{equation}
    \bar D^\dagger E=0~,\qquad\frac12\{E,E\}+\delta_\lambda E=0~,
\end{equation}
the latter being $[E_a,E_b]_{\cal A}=-2i\lambda\,\epsilon_{ab}{}^cE_c$. Thus we
can define the derivation of degree $(1,0)$
\begin{equation}\label{s5:D}
    D=\{E,-\}+\delta_\lambda~.
\end{equation}
The relations above imply $D^2=0$ and $D\bar D^\dagger+\bar D^\dagger D=0$ and thus
$({\cal K}_{\mathbb C},D,\bar D^\dagger)$
is a differential BV algebra. For
$X=E+A$,
(\ref{s5:X-MC}) becomes the Maurer-Cartan equation
\begin{equation}\label{s5:MC}
    DA+\frac12\{A,A\}=0~.
\end{equation}
Thus the deformations of the gravity solution are described by the Maurer-Cartan equation of the complex differential BV algebra 
$({\cal K}_{\mathbb C},D,{\bar{D}^\dagger})$, exactly as for
$\Lambda=0$,
but now with complex fields.  Gauge transformations with $\epsilon\in{\cal K}^{0,1}_{\mathbb C}$ act as
$\delta_\epsilon X=\{X,\epsilon\}$ by ${\cal A}$-covariant Lie derivatives along complex vector fields.
  
For the comparison with six dimensions it is useful to introduce the (global) frame basis $\psi_a=E_a{}^\mu\psi_\mu$. 
Introduce the covariant derivative operator 
\begin{equation}\label{covariant_flat_complex_connection}
    \nabla_a=E_a{}^\mu\Big(\partial_\mu
    -{\cal A}^c{}_{\mu b}\,\theta^b\frac{\partial}{\partial\theta^c}
    +{\cal A}^c{}_{\mu b}\,\psi_c\frac{\partial}{\partial\psi_b}\Big)~,
\end{equation}
and $\bar\nabla_a$ by the same expression with ${\cal A}\to\bar{\cal A}$. On
components with lower and upper frame indices it acts as follows
\begin{equation}
    \nabla_a\mu_b{}^l=E_a{}^\mu\Big(\partial_\mu\mu_b{}^l
    -{\cal A}^p{}_{\mu b}\,\mu_p{}^l+{\cal A}^l{}_{\mu p}\,\mu_b{}^p\Big)~,
\end{equation}
and similarly for $\bar\nabla_a$. In this basis the operators \eqref{s5:D} and \eqref{s5:Dbd-coord}
 are written as follows
\begin{align}
    D&=\theta^a\bar\nabla_a-i\lambda\,\epsilon_{ab}{}^c\,\theta^a\theta^b
       \frac{\partial}{\partial\theta^c}~,\label{3d_KS}\\
    \bar D^\dagger&=-\frac{\partial}{\partial\psi_a}\nabla_a
      -i\lambda\,\epsilon_{ab}{}^c\,\psi_c
       \frac{\partial^2}{\partial\psi_a\partial\psi_b}~.\label{3d_generator}
\end{align}
Note that $D$ involves $\bar\nabla$ although it was defined through the
${\cal A}$-twisted bracket. The reason is that the two connections differ by
an algebraic term since ${\cal A}-\bar{\cal A}=2i\lambda e$ and it is absorbed
together with $\delta_\lambda$ into (\ref{3d_KS}). Explicitly we can write the following 
\begin{equation}\label{s5:nabla-nablabar}
    \nabla_a-\bar\nabla_a=-2i\lambda\,\epsilon_{abc}\Big(\theta^b\frac{\partial}{\partial\theta^c}
    -\psi_c\frac{\partial}{\partial\psi_b}\Big)~,\qquad
    \frac{i}{2\lambda}\big(\nabla_a-\bar\nabla_a\big)\mu_c{}^b
    =\epsilon_{ac}{}^p\,\mu_p{}^b-\epsilon_{ap}{}^b\,\mu_c{}^p~.
\end{equation}
The covariant derivatives satisfy
\begin{equation}\label{s5:nabla-comm}
    [\bar\nabla_a,\bar\nabla_b]=2i\lambda\,\epsilon_{ab}{}^c\,\bar\nabla_c~,\qquad
    [\nabla_a,\nabla_b]=-2i\lambda\,\epsilon_{ab}{}^c\,\nabla_c~,\qquad
    [\nabla_a,\bar\nabla_b]=0~,
\end{equation}
where in each commutator the outer derivative also acts on the frame index of
the inner one. The first relation gives $D^2=0$ and the second
$(\bar D^\dagger)^2=0$ and the third relation together with (\ref{s5:nabla-nablabar})
implies $[D,\bar D^\dagger]=0$. In components $A_a{}^\mu=\mu_a{}^bE_b{}^\mu$ 
the Maurer-Cartan equation
(\ref{s5:MC}) can be rewritten 
\begin{equation}\label{3D-main-MC}
    \bar\nabla_a\mu_b{}^l-\bar\nabla_b\mu_a{}^l
    -2i\lambda\,\epsilon_{ab}{}^c\,\mu_c{}^l
    -2i\lambda\,\epsilon_{ks}{}^l\,\mu_a{}^k\mu_b{}^s
    +\mu_a{}^k\nabla_k\mu_b{}^l-\mu_b{}^k\nabla_k\mu_a{}^l=0~,
\end{equation}
which is the coefficient of $\theta^a\theta^b\psi_l$ in
$DA+\frac12\{A,A\}$.
 
 
Let us consider ${\rm Tr}:{\mathcal K}_{\mathbb C}\rightarrow {\mathbb C}$ defined on $a\in{\mathcal K}_{\mathbb C}$ as 
\begin{equation}\label{s5:trace}
    {\rm Tr}(a)=\int d^3x\,(\det e)^2\,d^3\theta\,d^3\psi\;a
    =-\int d^3x\,\det e\;a_{123}{}^{123}~,
\end{equation}
where $a_{123}{}^{123}$ is the coefficient of
$\theta^1\theta^2\theta^3\psi_1\psi_2\psi_3$ in the frame basis and the
normalization is (\ref{s2:trace}). It has bi-degree $(-3,-3)$ and  the operators $D$ and
$\bar D^\dagger$ satisfy (\ref{eq:Tr-derivations})-(\ref{eq:Tr-second-order}).

We can then apply the construction of Section \ref{s:double-copy} and get the following result.

\begin{proposition}\label{from_einstein_to_double_copy}
Let $(e,\omega)$ be a solution of the Euclidean Einstein equations with
$\Lambda=-\lambda^2$ and $({\cal K}_{\mathbb C},D,\bar{D}^\dagger)$ the associated differential BV algebra with the trace defined in (\ref{s5:trace}). Then $S_{BV}(\superA)$ defined as in (\ref{eq:BV-basic-action}) with
$\superA\in{\rm Im}(\bar D^\dagger)\subset{\cal K}_{\mathbb C}$ solves the classical
master equation.
\end{proposition}

\begin{remark}\label{number_fields_dc_3d}
The double copy theory has more fields than gravity. As we have seen in 
(\ref{classical_components}), the fields of ghost number zero are
$A\in{\rm Im}(\bar D^\dagger)^{1,1}$, $B\in{\rm Im}(\bar D^\dagger)^{2,0}$ and
$C\in{\rm Im}(\bar D^\dagger)^{0,2}$. We saw how the classical deformation $A$ controls the deformation of ($e,\omega$). 
The three-dimensional geometric meaning of $B$ and $C$ is not clear. In six dimensions they have a natural
interpretation: together with $A$ they describe deformations of the complex structure of $M_6$ as a
generalized complex structure, see Remark~\ref{s6:rem-generalized}. 
\end{remark}

\subsection{K\"ahler calculus}

We discuss here how to complete the data $({\cal K}_{\mathbb C},D,\bar D^\dagger,{\rm Tr})$ to a full K\"ahler calculus, using the general construction of Appendix~\ref{a-formal}. Let $H_{ab}(x)$ be
an invertible complex matrix and let us denote by $H^{ab}$ its inverse
\begin{equation}
    H^{ab}H_{bc}=\delta^a{}_c~.
\end{equation}
 Define the Lefschetz operators as even derivations in the following way
\begin{equation}\label{s5:L-Lambda}
    {\sf L}=\frac i2\,H_{ab}\,\theta^b\frac{\partial}{\partial\psi_a}~,\qquad
    {\sf\Lambda}=-2i\,H^{ba}\,\psi_a\frac{\partial}{\partial\theta^b}~,
\end{equation}
of bi-degrees $(1,-1)$ and $(-1,1)$ respectively and their commutator
\begin{equation}
    [{\sf\Lambda},{\sf L}]=\psi_a\frac{\partial}{\partial\psi_a}
    -\theta^a\frac{\partial}{\partial\theta^a}={\sf N}
\end{equation}
is the grading operator. 
By Appendix~\ref{a-formal} if $H$ is such that  the
K\"ahler conditions are satisfied
\begin{equation}\label{s5:Kahler-LD}
    [{\sf L},D]=0~,\qquad[{\sf L},\bar D^\dagger]=0~,
\end{equation}
then the operators
\begin{equation}\label{s5:Dbar-Ddag}
    \bar D=i\,[{\sf\Lambda},D]~,\qquad D^\dagger=-i\,[{\sf\Lambda},\bar D^\dagger]
\end{equation}
define  together with $D$ and $\bar D^\dagger$ a full K\"ahler calculus
(Proposition~\ref{fa:prop-kahler} with $\varepsilon=i$, fixed by
requiring that $\Box$ be the positive Laplacian). Moreover the trace
(\ref{s5:trace}) is compatible with all four operators
(Proposition~\ref{fa:prop-trace}).
 
Let us study the K\"ahler conditions. With covariant
derivatives acting on both lower indices of $H$ such that
$\nabla_cH_{ab}=E_c(H_{ab})-{\cal A}^p{}_a(E_c)H_{pb}-{\cal A}^p{}_b(E_c)H_{ap}$
and $\bar\nabla_c$ defined in the same way but now with $\bar{\cal A}$ 
 we find
\begin{align}
    [{\sf L},D]&=-\frac i4\,\theta^a\theta^b\Big(\bar\nabla_aH_{db}-\bar\nabla_bH_{da}
    -2i\lambda\,\epsilon_{ab}{}^c\,H_{dc}\Big)\frac{\partial}{\partial\psi_d}~,\label{s5:LD}\\
    [{\sf L},\bar D^\dagger]&=-\frac i4\,\theta^d\Big(\nabla_aH_{bd}-\nabla_bH_{ad}
    +2i\lambda\,\epsilon_{ab}{}^c\,H_{cd}\Big)\frac{\partial}{\partial\psi_a}
    \frac{\partial}{\partial\psi_b}~.\label{s5:LDbd}
\end{align}
So (\ref{s5:Kahler-LD}) is the system of first-order equations
\begin{equation}\label{s5:Kahler-cond}
    \bar\nabla_aH_{db}-\bar\nabla_bH_{da}=2i\lambda\,\epsilon_{ab}{}^c\,H_{dc}~,\qquad
    \nabla_aH_{bd}-\nabla_bH_{ad}=-2i\lambda\,\epsilon_{ab}{}^c\,H_{cd}~.
\end{equation}
It is solved by a scalar K\"ahler potential $K$
 \begin{equation}\label{s5:H-of-K}
\begin{aligned}
H_{ab}&=\frac1{4\lambda^2}\,\nabla_a\bar{\nabla}_bK=\frac1{4\lambda^2}\,\bar\nabla_b\nabla_aK\\
    &=\frac1{4\lambda^2}\Big(E_aE_b(K)-\omega^c{}_b(E_a)\,E_c(K)\Big)
    -\frac{i}{4\lambda}\,\epsilon_{ab}{}^c\,E_c(K)~.
\end{aligned}
\end{equation}
 For real $K$ the matrix $H_{ab}$ is Hermitian, $\overline{H_{ab}}=H_{ba}$. To prove \eqref{s5:H-of-K} observe 
 that with $V_b=E_b(K)$ the symmetry of the Hessian gives
$4\lambda^2H_{db}=(\nabla_dV)_b=(\bar\nabla_bV)_d$. Then (\ref{s5:Kahler-cond})
follows from the commutation relations (\ref{s5:nabla-comm}) applied to $V$
\begin{equation}
    \bar\nabla_aH_{db}-\bar\nabla_bH_{da}=\frac1{4\lambda^2}\big([\bar\nabla_a,\bar\nabla_b]V\big)_d~,\qquad
    \nabla_aH_{bd}-\nabla_bH_{ad}=\frac1{4\lambda^2}\big([\nabla_a,\nabla_b]V\big)_d~.
\end{equation}
The only conditions on $K$ come from requiring  that $H$ is invertible and positive definite (so that $\Box$  is elliptic which
is needed for the canonical primitive $\bar D/\Box$ and for the gauge fixing
of Section~\ref{s:double-copy}).  

A positive definite $H$ always exists locally. Indeed, every solution with $\Lambda=-\lambda^2$ is locally
isometric to Euclidean $AdS_3$, i.e.\ locally gauge equivalent to the solution of
Example~\ref{example_Gamma_1}, and (\ref{s5:Kahler-cond}) is covariant under diffeomorphisms and local frame
rotations. On ${\mathbb H}_3$ take $K=4\cosh r$, where $r$ is $\lambda$ times the geodesic distance from a
point. Then (\ref{s5:H-of-K}) gives $H_{ab}=\cosh r\,\delta_{ab}-i\epsilon_{abc}m_c$ with
$m_a=\lambda^{-1}E_a(\cosh r)$, which is positive definite with eigenvalues $\cosh r$ and $e^{\pm r}$ (see also
Section~\ref{ss:AdS3}). Conversely, locally every Hermitian solution of (\ref{s5:Kahler-cond}) is of the form
(\ref{s5:H-of-K}) with a real potential $K$ (Section~\ref{ss:Kahler-CY}). Whether a positive definite $H$
exists globally depends on the solution and is decided in Section~\ref{ss:AdS3}.

Using
(\ref{s5:Kahler-cond}) the explicit $\lambda$-dependent terms in
(\ref{s5:Dbar-Ddag}) cancel and we have the following explicit form 
 the operators
\begin{align}
    \bar D&=2\,H^{ca}\,\psi_a\,\bar\nabla_c
    -2\,H^{ca}H^{bp}\big(\bar\nabla_cH_{pe}\big)\,\psi_a\,\theta^e\frac{\partial}{\partial\theta^b}~,
    \label{s5:Dbar-Chern}\\
    D^\dagger&=-2\,H^{ba}\frac{\partial}{\partial\theta^b}\Big(\nabla_a-E_a(\log\det H)
    +\big(\nabla_aH_{cq}\big)H^{qe}\,\psi_e\frac{\partial}{\partial\psi_c}\Big)~.
    \label{s5:Ddag-Chern}
\end{align}
The terms containing $\bar\nabla H$ and $\nabla H$ play the role of the Chern
connection of a K\"ahler metric, and the term $E_a(\log\det H)$ corresponds to the
$v$-terms of Appendix~\ref{a-Kahler}, with $\det H$ playing the role of
$\|\Omega\|^{-2}_g$.
 On functions
 the operator $\Box$ acts as
\begin{equation}\label{s5:Box-explicit}
    \bar Dh=2\,H^{ca}\,E_c(h)\,\psi_a~,\qquad
    \Box h=-2\,H^{ba}\,\nabla_a\bar\nabla_bh+2\,H^{ba}\,E_a(\log\det H)\,E_b(h)~,
\end{equation}
where
$\nabla_a\bar\nabla_bh=E_aE_b(h)-{\cal A}^p{}_b(E_a)\,E_p(h)
={\rm Hess}_{ab}(h)-i\lambda\,\epsilon_{ab}{}^cE_c(h)$
is the same combination as in (\ref{s5:H-of-K}).
   Only the real part of $H^{ab}$ contributes to the second-derivative terms, since its
antisymmetric part is imaginary. The principal symbol of $\Box$, on all of
${\cal K}_{\mathbb C}$, is therefore $2\,({\rm Re}\,H^{ab})\,\xi_a\xi_b$ times the identity,
\begin{equation}
    2\,H^{ab}\xi_a\xi_b=2\,({\rm Re}\,H^{ab})\,\xi_a\xi_b~,\qquad \xi=\xi_a e^a\in T^*B_3~.
\end{equation}
If $H$ is Hermitian and positive definite, so is $H^{-1}$. For real $\xi\neq0$ this gives
$({\rm Re}\,H^{ab})\,\xi_a\xi_b=\xi^\dagger H^{-1}\xi>0$. Hence $\Box$ is an elliptic operator of
Laplace type: its principal symbol is that of the Laplacian of the metric whose inverse,
in the frame $E_a$, is $2\,{\rm Re}\,H^{ab}$.
 
The problem of existence of the K\"ahler calculus will be addressed in the following section.

\section{6D lift for 3D gravity with $\Lambda <0$}\label{s:6Dwith-Lambda}

In this section we show that the differential BV algebra $({\cal K}_{\mathbb C},D,\bar{D}^\dagger)$ and its K\"ahler calculus, introduced in Section~\ref{s:3DwithLambda} for every solution $(e,\omega)$ of the Einstein equations for Euclidean
signature and $\Lambda=-\lambda^2<0$ are the $SU(2)$-invariant sector of
the Kodaira-Spencer theory on a six-dimensional complex manifold.   

We are going to prove the following facts.
\begin{itemize}
\item Solutions $(e,\omega)$ of the Einstein equations on $B_3$ are the same
as $SU(2)$-invariant transverse complex structures $J$ on a spin bundle $M_6\rightarrow B_3$. These complex structures are holomorphically
parallelizable and carry a holomorphic volume form $\Omega$ (Proposition \ref{iso_sol_einstein_complex}).
\item The $SU(2)$-invariant sector $PV(M_6)^{inv}$ of the Kodaira-Spencer differential BV algebra $PV(M_6)$ of $(M_6,J,\Omega)$
is isomorphic to $({\cal K}_{\mathbb C}, D,\bar{D}^\dagger)$ of Section~\ref{s:3DwithLambda} (Proposition \ref{s6:prop-reduction}). 
\item $({\cal K}_{\mathbb C},D,\bar{D}^\dagger)$ admits a K\"ahler calculus     as discussed in Section~\ref{s:3DwithLambda} if and only if on $M_6$ $J$ admits an $SU(2)$-invariant K\"ahler structure. 
\end{itemize}

\subsection{Solutions of 3D gravity and 6D complex structures}\label{SubSec::sol_to_complex}

We denote $M_6= B_3\times SU(2)$ the trivial principal bundle, $\pi:M_6\rightarrow B_3$ the projection and $s:B_3\to M_6$ the global section $s(m)=(m,1)$. We choose an orientation for $B_3$. It is useful to keep in mind Remark \ref{r::spin_from_palatini_cartan} about orientation and spin structure defined by a solution of Einstein equations.  

The following result already appeared in different forms in the literature (see \cite{zentner2013integrable},\cite{Herfray:2016std},\cite{Erdmenger:2025lvv}). We give here a detailed proof to highlight the issues that are relevant later.

\smallskip
\begin{proposition}\label{iso_sol_einstein_complex}
Let $B_3$ be an oriented smooth $3$-manifold and $\lambda>0$. There is a bijection between solutions
$(e,\omega)$ of the Euclidean Einstein equations (\ref{app-eqm1})--(\ref{app-eqm2}) with $\Lambda=-\lambda^2$
and nondegenerate $e$, and $SU(2)$-invariant complex structures $J$ on $M_6$ that are transverse to the fibres,
i.e.\ satisfy (\ref{noinvariant_subvertical}). Under this bijection $J\mapsto -J$ corresponds to
$(e,\omega)\mapsto(-e,\omega)$; hence the positively oriented solutions correspond to one complex structure in
each pair $\{J,-J\}$. These complex structures are holomorphically parallelizable and carry the invariant
holomorphic volume form (\ref{holomorphic_volume}). A change of the section $s$ corresponds to an
$SU(2)$-gauge transformation of $(e,\omega)$.
\end{proposition}
\noindent{\it From complex structures to solutions:} We identify $\mathfrak{su}(2)=\wedge^2V$ with $V$ by using the antisymmetric tensor $\epsilon$; we use the indices $a$'s to label the basis
$T_a$ of $\mathfrak{su}(2)$ so that $[T_a,T_b]=\epsilon_{ab}{}^cT_c$;
we denote by $v_a$ the fundamental vector fields of the right action on $M_6$ such that
$[v_a,v_b]=\epsilon_{ab}{}^cv_c$. Let $J$ be an $SU(2)$-invariant complex
structure on $M_6$, {\it i.e.} such that ${\cal L}_{v_a}J=0$, and let ${\cal V}\subset TM_6$ be the
vertical subbundle generated by $v_a$'s. We assume that $J$ is transverse to the fibres
\begin{equation}\label{noinvariant_subvertical}
    {\cal V}\cap J{\cal V}=0~,
\end{equation}
so that $TM_6={\cal V}\oplus J{\cal V}$. We define the vector fields $\E_a=Jv_a$ which satisfy
$[v_a,\E_b]=\epsilon_{ab}{}^c\E_c$ and $(v_a,\E_a)$ is a global frame. Let
$(\coframe6d^a,\alpha^a)$ be the dual coframe
\begin{equation}\label{dual_frame}
    \coframe6d^a(v_b)=\alpha^a(\E_b)=\delta^a{}_b~,\qquad
    \coframe6d^a(\E_b)=\alpha^a(v_b)=0~.
\end{equation}
Then $\coframe6d=\coframe6d^aT_a$ is a connection one-form on $M_6$ such that
${\cal L}_{v_a}\alpha^c=-\epsilon_{ab}{}^c\alpha^b$ and $\alpha$ is horizontal.
The $(1,0)$-forms and the dual $(1,0)$-vectors are
\begin{equation}\label{10coframe}
    \xi^a=\coframe6d^a+i\alpha^a~,\qquad
    Z_a=\frac12\big(v_a-i\E_a\big)~,\qquad
    \xi^a(Z_b)=\delta^a{}_b~,\quad\xi^a(\bar Z_b)=0~.
\end{equation}
The relation ${\cal L}_{v_l}\xi^a=-\epsilon_{lb}{}^a\xi^b$ is equivalent to
$\iota_{v_l}\big(d\xi^a+\frac12\epsilon_{bc}{}^a\xi^b\wedge\xi^c\big)=0$. Hence
$d\xi^a+\frac12\epsilon_{bc}{}^a\xi^b\wedge\xi^c=\frac12K^a{}_{bc}\,\alpha^b\wedge\alpha^c$
for some functions $K^a{}_{bc}$. Integrability of $J$ forbids a $(0,2)$ part on
the left-hand side and the $(0,2)$ part of the right-hand side is
$-\frac18K^a{}_{bc}\,\bar\xi^b\wedge\bar\xi^c$. Therefore 
integrability of $J$  requires  $K=0$ and
\begin{equation}\label{s6:flat-xi}
    d\xi^a+\frac12\,\epsilon_{bc}{}^a\,\xi^b\wedge\xi^c=0~,
    \qquad\text{{or}}\qquad
    \partial\xi^a+\frac12\,\epsilon_{bc}{}^a\,\xi^b\wedge\xi^c=0~,\quad\bar\partial\xi^a=0~.
\end{equation}
Thus $\xi=\xi^aT_a$ is a flat $\mathfrak{sl}(2,\mathbb C)$ connection on $M_6$. In components we have 
\begin{equation}
    d\alpha^a+\epsilon_{bc}{}^a\,\coframe6d^b\wedge\alpha^c=0~,\qquad
    d\coframe6d^a+\frac12\,\epsilon_{bc}{}^a\,\coframe6d^b\wedge\coframe6d^c
    =\frac12\,\epsilon_{bc}{}^a\,\alpha^b\wedge\alpha^c~.
\end{equation}
Using the section we define forms on $B_3$
\begin{equation}\label{section_relating_coframe_sol}
    \omega^a=s^*\coframe6d^a~,\qquad\lambda\,e^a=-\,s^*\alpha^a~.
\end{equation}
They satisfy
\begin{equation}\label{einstein_equations}
    de^a+\epsilon_{bc}{}^a\,\omega^b\wedge e^c=0~,\qquad
    d\omega^a+\frac12\,\epsilon_{bc}{}^a\,\omega^b\wedge\omega^c
    =\frac{\lambda^2}2\,\epsilon_{bc}{}^a\,e^b\wedge e^c~,
\end{equation}
which are the Einstein equations (\ref{app-eqm1})--(\ref{app-eqm2}) in Euclidean
signature with $\Lambda=-\lambda^2$. The coframe $e$ is nondegenerate because
of (\ref{noinvariant_subvertical}). In the notation of
Section~\ref{s:3DwithLambda} we have 
\begin{equation}\label{s6:xi-on-section}
    s^*\xi=\omega-i\lambda e=\bar{\cal A}~,\qquad s^*\bar\xi={\cal A}~.
\end{equation}
The sign in (\ref{section_relating_coframe_sol}) is chosen to make
(\ref{s6:xi-on-section}) hold. With this choice the reduction below reproduces
the formulas of Section~\ref{s:3DwithLambda} literally. The opposite sign
amounts to replacing $J$ by $-J$ and  equivalently $\lambda e\to-\lambda e$. It exchanges
${\cal A}\leftrightarrow\bar{\cal A}$ and produces the complex conjugate
formulas. Since $\lambda>0$ is fixed, (\ref{section_relating_coframe_sol}) determines $(e,\omega)$ uniquely
from $J$. Replacing $J$ by $-J$ replaces $\E_a$ by $-\E_a$, hence $\alpha$ by $-\alpha$, while $\coframe6d$ is
unchanged; so $-J$ gives $(-e,\omega)$. Exactly one of the two solutions $(\pm e,\omega)$ is positively
oriented (Remark~\ref{r::spin_from_palatini_cartan}), so the positively oriented solutions correspond to one
complex structure in each pair $\{J,-J\}$.

Evaluating (\ref{s6:flat-xi}) on pairs of
vectors gives the following Lie brackets
\begin{equation}\label{sl2_relations}
    [Z_a,Z_b]=\epsilon_{ab}{}^cZ_c~,\qquad
    [\bar Z_a,\bar Z_b]=\epsilon_{ab}{}^c\bar Z_c~,\qquad
    [Z_a,\bar Z_b]=0~,\qquad v_a=Z_a+\bar Z_a~.
\end{equation}
Thus the $Z_a$ are holomorphic vector fields and they generate a free
holomorphic action of $\mathfrak{sl}(2,\mathbb C)$: $M_6$ is holomorphically
parallelizable. The $(3,0)$-form
\begin{equation}\label{holomorphic_volume}
\Omega=\xi^1\wedge\xi^2\wedge\xi^3=\frac16\,\epsilon_{abc}\,\xi^a\wedge\xi^b\wedge\xi^c
\end{equation}
is closed by (\ref{s6:flat-xi}). Thus it is a nowhere vanishing holomorphic
volume form. It is $SU(2)$-invariant and
$\iota_{Z_a}\Omega=\frac12\epsilon_{abc}\,\xi^b\wedge\xi^c$ is closed. Thus the $Z_a$ and
hence also $v_a$ and $\E_a$ are divergence-free with respect to $\Omega$ and to
$i\,\Omega\wedge\bar\Omega$.
 
\noindent{\it From solutions to complex structures:} Conversely let $(e,\omega)$
be a solution of (\ref{einstein_equations}) with $e$ nondegenerate and let
$M_6=B_3\times SU(2)\ni(m,g)$. Define on $M_6$ the following 1-forms
\begin{equation}\label{6d_connection_form}
    \xi=g^{-1}\bar{\cal A}\,g+g^{-1}dg~,\qquad
    \coframe6d={\rm Re}\,\xi=g^{-1}\omega g+g^{-1}dg~,\qquad
    \alpha={\rm Im}\,\xi=-\lambda\,g^{-1}e\,g~.
\end{equation}
Here $\bar{\cal A}$, $\omega$ and $e$ are pulled back by $\pi$ from $B_3$ to $M_6$. The following
properties are true:
\begin{itemize}
\item $(\xi^a,\bar\xi^a)$ is a coframe of $T^*M_6\otimes\mathbb C$. Indeed
$\coframe6d$ restricts to the Maurer-Cartan form on the fibres and $\alpha$
is horizontal and nondegenerate on horizontal vectors.
\item Flatness of $\bar{\cal A}$ gives
$d\xi+\xi\wedge\xi=g^{-1}\big(d\bar{\cal A}+\bar{\cal A}\wedge\bar{\cal A}\big)g=0$
which is (\ref{s6:flat-xi}). Therefore the almost complex structure $J$ with
$T^{*1,0}M_6={\rm span}\{\xi^a\}$ is integrable.
\item Under the right action $R_h(m,g)=(m,gh)$ we have $R_h^*\xi=h^{-1}\xi h$.
Hence $J$ is $SU(2)$-invariant.
\item $\xi(v_a)=T_a$ with $v_a=Z_a+\bar Z_a$ and
$\E_a=Jv_a=i(Z_a-\bar Z_a)$ is the horizontal lift
\begin{equation}\label{frames_3d_6d}
    \E_a=-\frac1\lambda\,R_a{}^b(g)\,E^\omega_b~,\qquad
    E^\omega_b=E_b-\omega^c(E_b)\,(R^{-1})_c{}^d\,v_d~,
\end{equation}
where $E$ is the frame dual to $e$ and $R(g)\in SO(3)$ is the adjoint matrix $g\,T_ag^{-1}=R_a{}^b(g)\,T_b$ satisfying $v_a(R_b{}^c)=\epsilon_{ab}{}^dR_d{}^c$. In particular  (\ref{noinvariant_subvertical}) follows because horizontal and vertical subspaces have trivial intersection.
\end{itemize}
The two constructions are inverse to each other. A change of the section
$s\to s\,h$ with $h:B_3\to SU(2)$ acts on $(e,\omega)$ as a local frame
rotation. \qed
 
\medskip

 
We just proved that the Lie algebra $sl(2,{\mathbb C})$ acts freely on $M_6$ via the holomorphic vector fields $Z_a$ (see \cite{Wang1954,Winkelmann} for complex parallelizable manifolds and \cite{Ghys1995} for deformations of the complex structure of compact quotients $\Gamma\backslash SL(2,\mathbb C)$).
\begin{proposition}\label{complete_vs_finite}
The Einstein metric on $B_3$ is geodesically complete if and only if the infinitesimal action integrates to a transitive holomorphic action of $SL(2,{\mathbb C})$ so that $M_6=\Gamma\backslash SL(2,{\mathbb C})$ for some discrete subgroup $\Gamma\subset SL(2,{\mathbb C})$. Freeness of the right action of $SU(2)$ then implies that 
\begin{equation}\label{freeness_on_Gamma}\Gamma\cap gSU(2)g^{-1}=\{1\},\;\;\; \forall g\in SL(2,{\mathbb C})\;.
\end{equation}
\end{proposition}
{\it Proof}. For each $X\in V$, the flow $(m(t),g(t))$ of $\E_X = X^a \E_a$ on $M_6$ covers the geodesic $m(t)\in B_3$. So geodesic completeness is equivalent to completeness of the $sl(2,{\mathbb C})$ action and by Palais theorem to the existence of an action of $SL(2,{\mathbb C})$.  \qed

\smallskip
As a consequence $\Gamma$ is torsion free.
We then see that $B_3=\Gamma\backslash SL(2,{\mathbb C})/SU(2)= \Gamma\backslash {\mathbb H}_3$ where ${\mathbb H}_3$ is the hyperbolic space. For
background on hyperbolic 3-manifolds 
see~\cite{Thurston1997} and for the description of 3D gravity by flat
$SL(2,\mathbb C)$ connections see~\cite{Witten:1988hc}.

We discuss here some relevant examples.  We recall that an element $\gamma\in SL(2,\mathbb C)$, $\gamma\neq\pm1$, is called
{\it loxodromic} if ${\rm tr}\,\gamma\notin[-2,2]$, {\it parabolic} if ${\rm tr}\,\gamma=\pm2$,
and {\it elliptic} if ${\rm tr}\,\gamma\in(-2,2)$. It is clear that in order to satisfy (\ref{freeness_on_Gamma}) $\gamma$ cannot be elliptic. 


\begin{example}\label{example_Gamma_1} 
{\it Euclidean $AdS_3$:} $\Gamma=1$, $B_3=\mathbb H_3$ and
$M_6=SL(2,\mathbb C)$. 
We use the upper half-space model
$\mathbb H_3=\{(w,y)\,|\,w\in\mathbb C,\ y>0\}$ with metric
$\lambda^{-2}y^{-2}(|dw|^2+dy^2)$ 
. 
\end{example}
\begin{example}\label{example_Gamma_2}
{\it Euclidean BTZ black hole}~\cite{Banados:1992wn,Banados:1992gq}:
$\Gamma= \langle \gamma_{\rm BTZ} \rangle \simeq\mathbb Z$ is generated by the loxodromic element
\begin{equation}\label{Gamma_BTZ}
    \gamma_{BTZ}=\begin{pmatrix}e^{L+i\Theta}&0\\0&e^{-(L+i\Theta)}\end{pmatrix}~,\qquad L>0~,
\end{equation}
acting on ${\mathbb H}_3$ as $(w,y)\mapsto(e^{2(L+i\Theta)}w,\,e^{2L}y)$. 
The quotient $B_3=\Gamma\backslash\mathbb H_3$ is the interior of a solid torus
$S^1\times\mathbb R^2$.
\end{example}
\begin{example}\label{example_Gamma_3}
{\it Massless BTZ:} $\Gamma= \langle \gamma_0 \rangle 
\simeq\mathbb Z$ is generated by the
parabolic element
$\gamma_0=\begin{pmatrix}1&1\\0&1\end{pmatrix}$ acting as $(w,y)\mapsto(w+1,y)$ on ${\mathbb H}_3$.
$\gamma_0$ is a limit of conjugates of $\gamma_{BTZ}$ (Example \ref{example_Gamma_2}) as $L,\Theta\to0$.
\end{example}
\begin{example}\label{example_Gamma_4}
If $B_3$ is a closed hyperbolic manifold then $\Gamma$ is called {\it cocompact}.
Then $M_6=\Gamma\backslash SL(2,{\mathbb C})$ is compact and, by Theorem~\ref{Th:6.9}
(see also \cite{Wang1954}), it is not K\"ahler.
\end{example}


\subsection{The invariant Kodaira-Spencer algebra}

Let us consider the differential BV algebra ${\rm PV}(M_6)$ associated to the complex structure $J$ on $M_6$ and the holomorphic volume form $\Omega$ (\ref{holomorphic_volume}) described in Proposition \ref{iso_sol_einstein_complex} (see Appendix~\ref{a-Kahler} for a general introduction). In the global frame, it is freely generated over $C^\infty(M_6,\mathbb C)$ by $\bar\xi^a$ of bi-degree
$(1,0)$ and by $\tilde\Psi_a$ of bi-degree $(0,1)$ where $\tilde\Psi_a$
represents $Z_a$. The operators (\ref{KS_operator_omega})
read
\begin{align}
    D&=\bar\xi^a\,\bar Z_a-\frac12\,\epsilon_{ab}{}^c\,\bar\xi^a\bar\xi^b
    \frac{\partial}{\partial\bar\xi^c}~,\label{KS_differential_frames_1}\\
    \bar D^\dagger&=-\frac{\partial}{\partial\tilde\Psi_a}\,Z_a
    +\frac12\,\epsilon_{ab}{}^c\,\tilde\Psi_c\,
    \frac{\partial^2}{\partial\tilde\Psi_a\partial\tilde\Psi_b}~,\label{KS_generator_frames_2}
\end{align}
where $Z_a$, $\bar Z_a$ act on $C^\infty(M_6,{\mathbb C})$. 
We recall that $D$ depends only on $J$ and $\bar D^\dagger$ depends on $J$ and $\Omega$.
 
The right action of $SU(2)$ preserves $J$ and $\Omega$ and thus it commutes with
$D$ and $\bar D^\dagger$. Thus the invariant subalgebra
${\rm PV}(M_6)^{\rm inv}=\{a\in{\rm PV}(M_6)\,|\,{\cal L}_{v_c}a=0\}$ is preserved
by both operators and is a differential BV algebra with generator.

We first observe that $PV(M_6)^{inv}$ can be identified as the space of sections of the following vector bundle over $B_3$. Consider $W= V\otimes\mathbb C=\mathbb C^3$; $a\in PV(M_6)$ can be naturally identified with a function on $M_6$ with values in
$\wedge^\bullet W^*\otimes\wedge^\bullet W$ that is equivariant with respect to the tensor product of the adjoint and coadjoint action of $SU(2)$ if and only if ${\cal L}_{v_a}(a)=0$. In other terms ${\rm PV}(M_6)^{\rm inv}$ is
the space of sections of the associated bundle
\begin{equation}\label{s6:assoc-bundle}
    M_6\times_{SU(2)}\big(\wedge^\bullet W^*\otimes\wedge^\bullet W\big)\longrightarrow B_3~.
\end{equation}
The bundle is trivial since $M_6$ is trivial. We introduce the explicit trivialization given by the following
global invariant frames
\begin{equation}\label{3d_frames}
  \Xi^a=R_b{}^a\,\xi^b~,\qquad\Theta^a=R_b{}^a\,\bar\xi^b~,\qquad
    \Psi_a=(R^{-1})^b_a\,Z_b~,\qquad\bar\Psi_a=(R^{-1})^b_a\,\bar Z_b~.
\end{equation}
Indeed one checks that ${\cal L}_{v_c}\Xi^a={\cal L}_{v_c}\Theta^a={\cal L}_{v_c}\Psi_a={\cal L}_{v_c}\bar\Psi_a=0$.
Every
$a\in{\rm PV}(M_6)^{\rm inv}$ is therefore of the form
\begin{equation}
    a=\sum a_{a_1\cdots a_p}{}^{b_1\cdots b_q}(x)\;\Theta^{a_1}\cdots\Theta^{a_p}\,
    \Psi_{b_1}\cdots\Psi_{b_q}~,
\end{equation}
with coefficients that are functions on $B_3$.

We prove the following Proposition. 

\begin{proposition}\label{s6:prop-reduction}
The map $\Phi:{\rm PV}(M_6)^{\rm inv}\to{\cal K}_{\mathbb C}$, defined on generators by
\begin{equation}\label{s6:Phi}
    \Phi(\Theta^a)=2i\lambda\,\theta^a~,\qquad
    \Phi(\Psi_a)=\frac i{2\lambda}\,\psi_a~,
\end{equation}
 and as the identity on functions on $B_3$, is an isomorphism of differential BV algebras.
 Indeed it satisfies
\begin{equation}\label{s6:Phi-intertwines}
    \Phi\circ D=D\circ\Phi~,\qquad\Phi\circ\bar D^\dagger=\bar D^\dagger\circ\Phi~,
\end{equation}
where $({\cal K}_{\mathbb C},D,\bar{D}^\dagger)$ is the differential BV algebra with generator defined in (\ref{3d_KS}) and
(\ref{3d_generator}). For $a\in{\rm PV}(M_6)^{\rm inv}$ the trace $\Tr_{M_6}$ defined in  (\ref{KS_trace}) reads 
\begin{equation}\label{KS_integral_invariant}
    \Tr_{M_6}(a)=-8i\,\lambda^3\,{\rm Vol}\big(SU(2)\big)\,\Tr_{B_3}\big(\Phi(a)\big)~,
\end{equation}
where $\Tr_{B_3}$ is (\ref{s5:trace}) and
${\rm Vol}(SU(2))=16\pi^2$ is the volume of $SU(2)$ for the metric in which the
$T_a$ are orthonormal. $M_6$ carries the complex orientation and $B_3$ the
orientation of $e^1\wedge e^2\wedge e^3$.
\end{proposition}

{\it Proof}.
Let us first observe that $Z_a$ defined in (\ref{10coframe}) can be written as
$$
Z_a = -\frac{1}{2i\lambda} R_a^b E_b^{\cal A}
$$
where $E^{\cal A}_b = E_b - {\cal A}^c (E_b ) (R^{-1})_c^d v_d$ is the horizontal lift of the connection ${\cal A} = \omega+i\lambda e$. By using the definition of the covariant derivative along a vector on the adjoint vector bundle as the derivative of its horizontal lift, we conclude that
$D$ in (\ref{KS_differential_frames_1}) acting on $PV(M_6)^{inv}$ can be written as
$$
D=-\frac i{2\lambda}\,\Theta^a\,\nabla^{\bar{\cal A}}_{E_a}
       -\frac12\,\epsilon_{ab}{}^c\,\Theta^a\Theta^b\frac{\partial}{\partial\Theta^c}~.
$$
By expressing it in $\theta$ using the definition of $\Phi$, we recognize $D$ defined in (\ref{3d_KS}). We then proved the first of (\ref{s6:Phi-intertwines}).

We analogously prove that $\bar{D}^\dagger$ in (\ref{KS_generator_frames_2}) acting on $PV(M_6)^{inv}$ can be written as
$$
 \bar D^\dagger=-\frac i{2\lambda}\,\frac{\partial}{\partial\Psi_a}\,\nabla_a
       +\frac12\,\epsilon_{ab}{}^c\,\Psi_c\,
       \frac{\partial^2}{\partial\Psi_a\partial\Psi_b}~.
$$
that, once expressed in $\psi$ through $\Phi$, coincides with \eqref{3d_generator}. This proves the second of (\ref{s6:Phi-intertwines}). Finally the trace defined in (\ref{KS_trace}) reads
$$
\Tr_{M_6}(a) = \int_{M_6}I_\Omega(a)\wedge \Omega = -\int_{M_6}a_{\rm top}\bar\Omega\wedge\Omega
=-i\int_{M_6}a_{\rm top}\;i\,\Omega\wedge\bar\Omega
$$
where $a_{\rm top}$ is the coefficient of $\Theta^{123}\Psi_{123}=\bar\xi^{123}\tilde\Psi_{123}$. 
One computes
$$i\,\Omega\wedge\bar\Omega=8\lambda^3\,(dg\,g^{-1})^{123}\wedge\pi^*(e^{1}\wedge e^2\wedge e^3)$$
that is $8\lambda^3$ times the product of the Haar and the metric volume forms. The
coefficient of $\theta^{123}\psi_{123}$ in $\Phi(a)$ is
$(2i\lambda\cdot\frac i{2\lambda})^3a_{\rm top}=-a_{\rm top}$. Comparing with
(\ref{s5:trace}) gives (\ref{KS_integral_invariant}).\qquad\qed

\begin{remark}
The reduction of the Kodaira-Spencer action to the $SU(2)$-invariant sector was also studied in
\cite{Erdmenger:2026ufs} for $M_6=SL(2,\mathbb C)$, i.e.\ $B_3=\mathbb H_3$. There the non-local action is
rewritten, on a subspace of fields, as a local holomorphic Chern-Simons action; it reduces to the
Chern-Simons action of chiral 3D gravity, and two complex-conjugate copies give the full Einstein action.
Proposition~\ref{s6:prop-reduction} keeps instead the non-local Kodaira-Spencer action and holds for every
solution $(e,\omega)$: its restriction to ${\rm PV}(M_6)^{\rm inv}$ is the action (\ref{eq:formal-CS}) and its
BV extension (\ref{eq:BV-basic-action}), whose equation of motion (\ref{s5:MC}) describes the deformations of
the solution.
\end{remark}

\begin{remark}[{\it Six-dimensional interpretation of the generalized deformations}]\label{s6:rem-generalized}
Under the isomorphism $\Phi$ of Proposition~\ref{s6:prop-reduction} the ghost number zero fields $B$, $A$
and $C$ of Remark~\ref{number_fields_dc_3d} become an invariant $(0,2)$-form, an invariant Beltrami
differential and an invariant bivector field on $M_6$. This is the setting of the extended deformation theory
of Barannikov and Kontsevich~\cite{Barannikov:1997dwc}. By \cite{Gualtieri:2004}, solutions $B+A+C$ of the
Maurer--Cartan equation describe deformations of $J$ as a generalized complex structure; the deformations of
$J$ as a complex structure are the special case $B=C=0$. The same holds for $\Lambda=0$, with fibre-independent
fields on the vector bundle of Section~\ref{s:Lambda-zero-6D}. An interpretation of $B$ and $C$ in terms of
three-dimensional geometry, including gravity, is an open question.
\end{remark}

\subsection{K\"ahler and Calabi-Yau structures}\label{ss:Kahler-CY}

We investigate here the relation between the existence of the full K\"ahler calculus  on three dimensional $({\cal K}, D,\bar{D}^\dagger)$ and the existence of an invariant K\"ahler structure for the complex structure on $M_6$ described in Proposition \ref{iso_sol_einstein_complex}. 

An $SU(2)$-invariant $(1,1)$ K\"ahler form on
$M_6$ can be written in the invariant coframe as
\begin{equation}\label{kahler_form}
    \varpi=\frac i2\,H_{ab}(x)\,\Xi^a\wedge\Theta^b~,
\end{equation}
where $H_{ab}\in C^\infty(B_3,{\mathbb C})$. It defines a K\"ahler metric
$g=\frac12H_{ab}(\Xi^a\otimes\Theta^b+\Theta^b\otimes\Xi^a)$ if and only if $H$ is Hermitian, $H$ is positive definite and $d\varpi=0$. In the conventions of
Appendix~\ref{a-Kahler} $g_{a\bar b}=\frac12\tilde H_{ab}$ in the frame
$(\xi,\bar\xi)$ with $\tilde H=RHR^t$. The Lefschetz operators
(\ref{PV-Lefschetz}) become
\begin{equation}
    {\sf L}=-\frac i2\,H_{ab}\,\Theta^b\frac{\partial}{\partial\Psi_a}~,\qquad
    {\sf\Lambda}=2i\,H^{ba}\,\Psi_a\frac{\partial}{\partial\Theta^b}~,
\end{equation}
where $H^{ab}$ is the inverse matrix  as in Section~\ref{s:3DwithLambda}. Under
(\ref{s6:Phi}) they are mapped to the operators (\ref{s5:L-Lambda})
\begin{equation}\label{s6:Phi-L}
    \Phi\circ{\sf L}=-4\lambda^2\,{\sf L}\circ\Phi~,\qquad
    \Phi\circ{\sf\Lambda}=-\frac1{4\lambda^2}\,{\sf\Lambda}\circ\Phi~.
\end{equation}
 The condition $[{\sf L},D]=0$ is equivalent to $\bar{\partial} \varpi=0$ and the condition $[{\sf L},\bar D^\dagger]=0$ is equivalent to 
  $\partial \varpi =0$. 
By (\ref{s6:Phi-intertwines}) and (\ref{s6:Phi-L}) this becomes
(\ref{s5:Kahler-LD}). Thus we have 
\begin{equation}
    d\varpi=0\qquad\Longleftrightarrow\qquad
    H\ \text{satisfies (\ref{s5:Kahler-cond})}~.
\end{equation}
Invariant K\"ahler metrics on $M_6$ coincide with the positive Hermitian solutions of
(\ref{s5:Kahler-cond}).

For an invariant function $K$ on $M_6$, i.e.\ a function on $B_3$, one finds
$\partial\bar\partial K=\frac1{4\lambda^2}\,(\nabla_a\bar\nabla_bK)\,\Xi^a\wedge\Theta^b$, so that
$\varpi=\frac i2\partial\bar\partial K$ has exactly the matrix $H$ of (\ref{s5:H-of-K}). Conversely, every
closed invariant real $(1,1)$-form has such a potential over any sufficiently small geodesic ball $U\subset B_3$.
Indeed, $\pi^{-1}(U)$ is biholomorphic to the preimage of a ball in ${\mathbb H}_3$ under
$SL(2,\mathbb C)\to{\mathbb H}_3$. It is Stein, being a sublevel set of the strictly plurisubharmonic function
$\cosh r$ of Section~\ref{ss:AdS3}, and $H^2(\pi^{-1}(U))=0$. So $\varpi=\frac i2\partial\bar\partial K$ there,
and averaging $K$ over $SU(2)$ makes it invariant. Hence locally every Hermitian solution of
(\ref{s5:Kahler-cond}) is of the form (\ref{s5:H-of-K}) with a real potential $K$; globally such a potential
need not exist.

Since the K\"ahler metric is invariant, the operators $\bar D$ and
$D^\dagger$ of Appendix~\ref{a-Kahler} commute with ${\cal L}_{v_c}$ and descend to ${\rm PV}(M_6)^{\rm inv}$ and satisfy (\ref{PV-Kahler-identities}). By using
(\ref{s5:Dbar-Ddag}) and (\ref{s6:Phi-L}) we see that
\begin{equation}\label{s6:Phi-Dbar}
    \Phi\circ\bar D=\frac1{4\lambda^2}\,\bar D\circ\Phi~,\qquad
    \Phi\circ D^\dagger=\frac1{4\lambda^2}\,D^\dagger\circ\Phi~,\qquad
    \Phi\circ\Box=\frac1{4\lambda^2}\,\Box\circ\Phi~.
\end{equation}
Indeed $\bar D=-i[{\sf\Lambda},D]$ on $M_6$ ($\varepsilon=-i$) is mapped to $-i\cdot(-\frac1{4\lambda^2})[{\sf\Lambda},D]=\frac1{4\lambda^2}\,i[{\sf\Lambda},D]$ ($\varepsilon=i$), and similarly for $D^\dagger$.  The factor $\frac1{4\lambda^2}$ cancels in the canonical primitive $\bar D/\Box$ and in the kinetic operator $\bar DD/\Box$. The explicit formulas (\ref{s5:Dbar-Chern})-(\ref{s5:Box-explicit}) are the images of (\ref{KS_kahler_algebra_general}). The $v$-terms there correspond to the $\det H$ terms, see below.

With respect to (\ref{norm-Omega}) and (\ref{v-form}), we compute 
\begin{equation}\label{s6:norm-Omega}
    \|\Omega\|^2_g=\frac8{\det H}~,\qquad
    v=\partial\log\|\Omega\|^2_g=-\partial\log\det H~.
\end{equation}
The Calabi-Yau condition (\ref{CY-condition}) is therefore $\det H={\rm const}$. With
the normalization we have 
\begin{equation}\label{CY_normalization_1}
    \frac1{3!}\,\varpi^3=\frac i8\,\Omega\wedge\bar\Omega
    \qquad\Longleftrightarrow\qquad\det H=1~,
\end{equation}
and for $H$ given by a potential this is the reduced complex Monge-Amp\`ere
equation
\begin{equation}\label{s6:MA}
    \det\big(\nabla_a 
    \bar{\nabla}_bK\big)=(2\lambda)^6~,
\end{equation}
which is a second-order nonlinear equation for a real function $K$ on $B_3$
 and we have 
$$
\nabla_a \bar{\nabla}_b K = \bar{\nabla}_b \nabla_a K = {\rm Hess}_{ab}( K) - i \lambda \epsilon_{ab}^{~~c} E_c (K)~.$$

By Proposition~\ref{fa:prop-trace} and
Appendix~\ref{a-Kahler} the Calabi-Yau condition is \emph{not} needed for the
K\"ahler calculus or for its compatibility with the trace. It only makes the
operators $D^\dagger$, $\bar D^\dagger$ covariant with respect to the Levi-Civita
connection of $g$. Equivalently it removes the $\log\det H$ terms in
(\ref{s5:Ddag-Chern})-(\ref{s5:Box-explicit}).

\subsection{Euclidean $AdS_3$ double copy theory}\label{ss:AdS3}

The existence of an $SU(2)$-invariant K\"ahler structure among the solutions of Einstein equations that are smooth and geodesically complete is an unique feature of the $AdS_3$ solution.  The following theorem is proven in \cite{BertelootOeljeklaus1988}, Theorem 3.1.

\begin{theorem}\label{Th:6.9}
If $G$ is a complex semisimple Lie group and $\Gamma\subset G$ is a discrete subgroup then $\Gamma\backslash G$ is K\"ahler if and only if $\Gamma$ is finite.
\end{theorem}

\begin{corollary}\label{Col:6.10}
The only geodesically complete solution 
$(e,\omega)$ of the Euclidean Einstein equations (\ref{app-eqm1}) and (\ref{app-eqm2}) with $\Lambda=-\lambda^2$ on a smooth manifold $B_3$ whose associated complex manifold $M_6=\Gamma\backslash SL(2,{\mathbb C})$ admits a K\"ahler structure is the $AdS_3$ solution on $B_3={\mathbb H}_3$.
\end{corollary}
{\it Proof}. If $\Gamma\subset SL(2,{\mathbb C})$ is finite then for every 
nontrivial $\gamma\in\Gamma$ there exists $N\in {\mathbb N}_*$ such that $\gamma^N=1$, in particular $\gamma$ is conjugate to ${\rm diag}(e^{i\phi},e^{-i\phi})$, where $e^{i \phi}$ is an $N$-th root of unity and condition (\ref{freeness_on_Gamma}) is violated. The only case admitting a K\"ahler structure is then $\Gamma=1$. \qed

The following result follows from the very standard computation of the Stenzel metric; we give a detailed account adapted to our framework.

\begin{proposition}\label{kahler_ads3}
The differential BV algebra $({\cal K}_{\mathbb C} \simeq
PV(M_6)^{inv},D,\bar{D}^\dagger)$   for $M_6=SL(2,{\mathbb C})$ and $B_3={\mathbb H}_3$, corresponding to the $AdS_3$ solution, admits an ${\mathbb H}_3$ family of K\"ahler calculi, whose K\"ahler metric is Calabi-Yau.
\end{proposition}
{\it Proof}.
Let $r[A]$ denote $\lambda$ times the geodesic distance in ${\mathbb H}_3$ between $[A]$ and $[1]$  with $A\in SL(2,{\mathbb C})$. It is computed as
$\cosh r[A]=\frac12{\rm tr}(AA^\dagger)$. As a function on $SL(2, \mathbb{C})$ it is $SU(2)\times SU(2)$ invariant. Define the $SU(2)\times SU(2)$ invariant radial K\"ahler potential $K=F(r)$; from
(\ref{s5:H-of-K}) one computes
\begin{equation}\label{s6:H-radial}
    H_{ab}=\frac14\Big(F''\,n_an_b+F'\coth r\,(\delta_{ab}-n_an_b)\Big)
    -\frac i4\,F'\,\epsilon_{abc}\,n_c~,
\end{equation}
with $n_a=\lambda^{-1}E_a(r)$. We have that
$$
 \det H=\frac{F''\,(F')^2}{64\,\sinh^2r}~.
$$
$H$ is positive when $F'>0$ and $F''>0$ with
eigenvalues $\frac14F''$ and $\frac14F'(\coth r\pm1)$.

The Calabi-Yau condition is $\det H=1$, that  is the ordinary differential equation
$$\big((F')^3\big)'=192\sinh^2r$$  
with the regular solution
\begin{equation}\label{s6:Stenzel}
    \big(F'(r)\big)^3=48\,\big(\sinh2r-2r\big)~.
\end{equation}
This is the Stenzel metric~\cite{Stenzel1993RicciflatMO} on the deformed conifold
$SL(2,\mathbb C)\simeq T^*S^3$ in the form of Candelas and de la
Ossa~\cite{Candelas:1989js}, see also~\cite{Cveti__2003}. Moving the base point $[1]$ to $[A_0]\in \mathbb H_3$ gives  $\cosh r_{A_0}[A]= \frac{1}{2}{\rm tr}(A_0^{-1}A(A_0^{-1}A)^\dagger)$ that is an ${\mathbb H}_3$-family of right $SU(2)$-invariant potentials.  \qed

\begin{remark}
There are many more K\"ahler calculi. For instance   $F=4\cosh r$ gives
$K=2\,{\rm tr}(AA^\dagger)$, the K\"ahler potential of  the flat metric
of $\mathbb C^4\supset SL(2,\mathbb C)$ restricted to the quadric. This gives us
$H_{ab}=\cosh r\,\delta_{ab}-i\epsilon_{abc}m_c$, with $m_a=\lambda^{-1}E_a(\cosh r)$. This $H$ is positive everywhere, with eigenvalues $\cosh r$ and $e^{\pm r}$. It is K\"ahler but not Calabi-Yau.
\end{remark}

As a consequence, 
the construction discussed in Section \ref{s:double-copy} for each choice of K\"ahler metric gives the canonical form (\ref{eq:BV-kahler}) to the solution of the CME $S(\superA)$ with $\superA\in {\rm Im}\bar{D}^\dagger$ associated with the $AdS_3$ solution  as in Proposition \ref{from_einstein_to_double_copy}. Moreover, the $D^\dagger$ operator provides a gauge fixing. We call it the {\it double copy theory} associated to $AdS_3$. 

\begin{remark}\label{Rem:6.13}{\it Conical defects and gravity coupled with point particles:} Further K\"ahler examples are obtained by
  dropping the freeness condition (\ref{freeness_on_Gamma}). For finite $\Gamma$, conjugated into $SU(2)$,
  $M_6=\Gamma\backslash SL(2,{\mathbb C})\simeq T^*(S^3/\Gamma)$ is smooth and carries the Stenzel metric, while
  $B_3=\Gamma\backslash\mathbb H_3$ is an orbifold.
  Singularities are conical defects and this geometry corresponds to gravity coupled with point particles (see \cite{DeserJackiw1984}). We postpone the investigation of these examples to a future paper.
\end{remark}

\section{Positive $\Lambda$ and other signatures}\label{s:positive-Lambda}

In this Section we briefly outline how the constructions of  
 previous sections extend to other signs of $\Lambda$ and to Lorentzian signature. 
 
\subsection{Positive $\Lambda$, Euclidean signature}\label{lambda_positive_euclidean}
 
Let $\Lambda=\lambda^2>0$ and consider Euclidean signature. In this case a solution $(e,\omega)$ of
(\ref{app-eqm1})-(\ref{app-eqm2}) corresponds to two real $\mathfrak{su}(2)$ connections 
\begin{equation}\label{s7:Apm}
    \A_\pm=\omega\pm\lambda e
\end{equation}
  defined in \eqref{app-dS-con1} and \eqref{app-dS-con2}.
Conversely any pair of flat $SU(2)$ connections with nondegenerate difference
$\A_+-\A_-=2\lambda e$ is a solution of 3D gravity. 
 
The two connections are now independent and real unlike the conjugate pair
${\cal A}$, $\bar{\cal A}$ for $\Lambda<0$ case. The natural deformation problem is
therefore the following:

\begin{itemize}
\item We keep $\A_+$ fixed and thus $\delta\omega=-\lambda\,\delta e$, so that both $e$ and
$\omega$ are deformed but $\omega_{\rm new}=\A_+-\lambda e_{\rm new}$ is determined by the
new coframe. Since flat connections are locally gauge equivalent and on shell
diffeomorphisms and local frame rotations act as independent $SU(2)\times SU(2)$ gauge
transformations then this is locally a gauge choice. Writing $\A_-^{\rm new}=\A_+-2\lambda q$ (thus
we have $q=e+\delta e$) and flatness of $\A_-^{\rm new}$ becomes
\begin{equation}
    dq^a+\epsilon^a{}_{bc}\,A_+^b\wedge q^c-\lambda\,\epsilon^a{}_{bc}\,q^b\wedge q^c=0~,
\end{equation}
which is the full set of Einstein equations for $(q,\,\A_+-\lambda q)$. For a general
deformation one has instead $q=e+\frac12\delta e-\frac1{2\lambda}\delta\omega$ and the
flatness of $\A_+^{\rm new}$ is a second, decoupled equation of the same type.
\item The dual frame $X_a=E_a+A_a$ satisfies
$[X_a,X_b]_{A_+}=-2\lambda\,\epsilon_{ab}{}^cX_c$.
\end{itemize}
This is Section~\ref{s:3DwithLambda} with $i\lambda$ replaced by $\lambda$,
${\cal A}$ by $\A_+$ and $\bar{\cal A}$ by $\A_-$. In particular all formulas there
for the differential BV algebra, the trace and the K\"ahler calculus carry over
after this replacement. The difference is that everything is now real and no
complexification of ${\cal K}$ is needed. 
 
\paragraph{Lift to six dimensions.} On $M_6=B_3\times SU(2)$ define
$\xi_\pm=g^{-1}A_\pm g+g^{-1}dg$. These are two flat $\mathfrak{su}(2)$-valued
coframes with $\xi_+-\xi_-=2\lambda\,g^{-1}eg$. Their dual frames $Z_{\pm a}$ satisfy
\begin{equation}
    [Z_{\pm a},Z_{\pm b}]=\epsilon_{ab}{}^cZ_{\pm c}~,\qquad[Z_{+a},Z_{-b}]=0~,\qquad
    v_a=Z_{+a}+Z_{-a}~.
\end{equation}
Hence $TM_6=T_+\oplus T_-$ (with $T_\pm={\rm span}\{Z_{\pm a}\}$) is an integrable
$SU(2)$-invariant product structure: an endomorphism $J$ with $J^2=1$ and
eigen-distributions $T_\pm$ transverse to the fibres. In other words the role of
the complex numbers in Section~\ref{s:6Dwith-Lambda} is played by the split-complex
numbers and $SL(2,\mathbb C)$ is replaced by $SU(2)\times SU(2)$. If metric on $B_3$ is complete, then this means that
$M_6=\Gamma\backslash (SU(2)\times SU(2))$ for some discrete subgroup $\Gamma\subset SU(2)\times SU(2)$ such that 
$$
(g_1,g_2)^{-1}\Gamma (g_1,g_2)\cap SU(2)_{diag} = \{ (1,1) \}
$$
for all $(g_1,g_2)\in SU(2)\times SU(2)$. This discrete subgroup is finite and is characterized by the condition that the action $\Gamma\times SU(2)\rightarrow SU(2)$, $(\gamma_1,\gamma_2;x)\rightarrow \gamma_1 x\gamma_2^{-1}$ is free.  For $\Gamma=1$, $B_3=S^3=(SU(2)\times SU(2))/SU(2)_{\rm diag}$
is the round sphere.
 
The analogue of Kodaira-Spencer theory is the deformation theory of the
foliation by $T_+$ with $T_-$ fixed:
\begin{itemize}
\item a deformation $Z_{+a}\to Z_{+a}+\mu_a{}^bZ_{-b}$ leaves $\xi_+$ unchanged;
\item $\mu$ lives in the complex $\Gamma(\wedge^\bullet T_+^*\otimes\wedge^\bullet T_-)$
of leafwise forms along $T_+$ with values in polyvectors along $T_-$;
\item $D$ is the leafwise (Bott) differential, $\bar D^\dagger$ is the divergence
along $T_-$ with respect to the closed form $\xi_-^1\wedge\xi_-^2\wedge\xi_-^3$ and
the trace is built from $\xi_+^{123}\wedge\xi_-^{123}$.
\end{itemize}
The integrability of the deformed product structure is the Maurer-Cartan equation
of this real differential BV algebra. Its $SU(2)$-invariant sector reproduces the
three dimensional theory above, exactly as in Section~\ref{s:6Dwith-Lambda}. The
reduction map is now $\Phi(\Theta^a)=2\lambda\,\theta^a$,
$\Phi(\Psi_a)=-\frac1{2\lambda}\psi_a$. A K\"ahler potential leads to a para-K\"ahler
metric on $M_6$ which always has split signature $(3,3)$. We have not analysed
the positivity of the corresponding $\Box$ on $B_3$.
 
\subsection{Lorentzian signature}
 
The same construction we discussed for Euclidean signature can be repeated for the Lorentzian signature by simply switching to the structure constants of
$\mathfrak{so}(2,1)\simeq\mathfrak{sl}(2,\mathbb R)$. The equations (\ref{app-eqm1})--(\ref{app-eqm2}) keep the same form as in the Euclidean case, but because $\det\eta=-1$ the distinction between $6D$ complex and product structure corresponds to opposite signs of the cosmological constant. 

The main differences come in when we consider global issues. If $B_3$ is orientable the Euclidean spin group $SU(2)$ must be replaced by
$SL^\pm(2,\mathbb R)=\{g\in GL(2,{\mathbb R}), \det g = \pm 1\}$, which is neither connected nor simply connected. Selecting the component connected to the identity $SL(2,{\mathbb R})$ means to choose a time orientation, so that the time oriented pseudo orthogonal group is $SO_0(2,1)$. 

Let us briefly sketch the various cases:
\begin{itemize}
\item {\it de Sitter, $\Lambda_{\rm phys}>0$}: here $\Lambda=-\lambda^2$ in
(\ref{app-eqm1}). The connection $\omega+i\lambda e$ is a flat $sl(2,\mathbb C)$
connection. Let us choose a time orientation so that the spin group is $SL(2,{\mathbb R})$; a spin bundle $M_6$ is in particular an $SL(2,{\mathbb R})$ bundle that cannot be assumed to be topologically trivial. By repeating the very same construction of Subsection \ref{SubSec::sol_to_complex}, we see that $M_6$ carries an invariant, holomorphically parallelizable complex structure with a holomorphic volume form. Proposition~\ref{iso_sol_einstein_complex}
and the reduction of Kodaira-Spencer algebra hold verbatim with $SU(2)$ replaced by
$SL(2,\mathbb R)$. If the free infinitesimal action of $sl(2,{\mathbb C})$ integrates to a  transitive holomorphic action of the group then $M_6=\Gamma\backslash SL(2,{\mathbb C})$ for a discrete subgroup $\Gamma\subset SL(2,{\mathbb C})$ such that
\begin{equation}\label{freeness_on_Gamma_2}
g\Gamma g^{-1}\cap SL(2,{\mathbb R}) = \{ 1 \}
\end{equation}
for all $g\in SL(2,{\mathbb C})$. This condition guarantees freeness of the right $SL(2,{\mathbb R})$ action on $M_6$, but due to the non compact nature of $SL(2,{\mathbb R})$ we also have to require that $\Gamma$ acts properly on $SL(2,{\mathbb C})/ SL(2,{\mathbb R})$. Global de Sitter space $dS_3$
corresponds to $\Gamma=1$ so that $M_6=SL(2,\mathbb C)$, $B_3=SL(2,\mathbb C)/SL(2,\mathbb R)$. By the Calabi-Markus phenomenon~\cite{Calabi:1962}, only finite groups act properly
on $dS_3$ and this together with (\ref{freeness_on_Gamma_2}) implies $\Gamma=1$.
Thus among complete orientable and time-orientable solutions this is the only example. One can find other examples relaxing time orientability by considering 
$SL^\pm(2,{\mathbb R})$ principal bundles. We are not going to discuss them in this paper.

Invariant
K\"ahler forms again correspond to solutions $H$ of (\ref{s5:Kahler-cond}). The
natural metrics are now indefinite (pseudo-K\"ahler) and thus the positivity used in
Section~\ref{s:double-copy} is not expected. 
\item {\it anti de Sitter, $\Lambda_{\rm phys}<0$}: here $\Lambda=\lambda^2$ in
(\ref{app-eqm1}). Then $A_\pm=\omega\pm\lambda e$ are two flat real
$SL(2,\mathbb R)$ connections~\cite{Achucarro:1986uwr} and Subsection \ref{lambda_positive_euclidean} applies. $M_6$ carries a product structure and  locally it is
$SL(2,\mathbb R)\times SL(2,\mathbb R)$.
\item {\it $\Lambda=0$}: the gauge group is $ISO(2,1)$, and the construction of
Section~\ref{s:Lambda-zero-6D} applies with fibre $\mathbb R^{2,1}$.
\end{itemize}
In all Lorentzian cases the fibre is non-compact and 
the reduction of the trace holds only formally up to the
volume of the fibre (as for $\Lambda=0$).

\section{Summary}\label{s:summary}
We have generalized the double copy of Chern-Simons theory from flat space in Cartesian coordinates to flat backgrounds in arbitrary coordinates and, at least locally, to backgrounds with negative cosmological constant. The requirement that Feynman diagrams factorize is replaced by the K\"ahler calculus relations (\ref{kahler_algebra}) between the two halves of the double copy, and the gravity background enters the gauge theory only through its gauge fixing.

We have reformulated Euclidean 3D gravity in the
off-shell double copy framework of \cite{Ben-Shahar:2025dci}. For each solution
$(e,\omega)$ of the Einstein equations we constructed a differential BV algebra
with a compatible trace. Its Maurer-Cartan equation describes the deformations of
the solution
and the corresponding BV action has a form  closely analogous to Kodaira-Spencer theory.
\begin{itemize}
\item For $\Lambda=0$ the algebra is real and the Maurer-Cartan equation
describes deformations of the coframe with the spin connection held fixed. It
admits a K\"ahler calculus with trace built from the frame and the theory is a
double copy theory in the sense of Section~\ref{s:double-copy}.
\item For $\Lambda<0$ the coframe and the spin connection are deformed together
through the flat $SL(2,\mathbb C)$ connection and the algebra is complex. The
K\"ahler calculus requires an additional datum (a matrix $H_{ab}$ determined
locally by a potential on $B_3$) and is compatible with the trace.
\item Both theories descend from Kodaira-Spencer theory which is  the theory of
deformations of complex structures on a six dimensional manifold $M_6$ fibred
over $B_3$. For $\Lambda=0$ the fibre is $\mathbb R^3$ and the three dimensional
theory is the sector of fibre-independent real deformations. For $\Lambda<0$ the fibre
is $SU(2)$ and every solution of the Einstein equations defines an
$SU(2)$-invariant complex structure on $M_6$. The three dimensional theory is then
exactly the $SU(2)$-invariant sector of Kodaira-Spencer theory: the operators,
bracket, trace and action all reduce to the three dimensional ones.
\item In this picture the K\"ahler data $H_{ab}$ of the three dimensional theory
are invariant K\"ahler metrics on $M_6$ and the Calabi-Yau condition is
$\det H=1$ which is not needed for the double copy.
\item Invariant K\"ahler and even Calabi-Yau metric exists for Euclidean
$AdS_3$ where the Stenzel metric on $SL(2,\mathbb C)$ gives an explicit solution.
Among complete smooth solutions this is the only case (Corollary \ref{Col:6.10}). For BTZ, massless BTZ and closed hyperbolic manifolds the corresponding $M_6$ is not K\"ahler manifold. 
 \end{itemize}
The construction extends to $\Lambda>0$ and to Lorentzian signature where
complex structures are replaced by product structures whenever the Chern-Simons
gauge group is a product of two real groups.

\paragraph{Open questions:}
\begin{itemize}
\item {\it Extended deformations:} The double copy theory contains more physical fields (ghost number zero)
than gravity. Besides the deformations $A$ of the gravitational solution the
fields of ghost number zero include $B=B_{ab}\theta^a\theta^b$ and
$C=C^{ab}\psi_a\psi_b$. On $M_6$ they are invariant $(0,2)$-forms and bivector
fields and together with $A$ they describe deformations of the complex structure
as a generalized complex structure \cite{Barannikov:1997dwc,Gualtieri:2004}. Thus the
double copy embeds the Einstein equations into a larger deformation problem. A
three dimensional geometric understanding of this larger structure, some sort of an analogue
of generalized complex geometry, is missing.
\item {\it Moduli spaces and Frobenius manifolds:} Since our theories are
differential BV algebras with trace then we can try to apply the Barannikov-Kontsevich
construction \cite{Barannikov:1997dwc}. Its main input (the $D\bar D^\dagger$-lemma)
follows from the K\"ahler identities whenever the Hodge decomposition
(\ref{eq:Hodge}) holds. For $\Lambda=0$ and compact flat $B_3$ we therefore expect a
formal Frobenius manifold structure on the extended moduli space. For $\Lambda<0$
the relevant cohomology is that of $B_3$ twisted by the flat $SL(2,\mathbb C)$
connection, $H^p(B_3;\wedge^q\mathfrak{sl}(2,\mathbb C))$ which contains the
deformations of the hyperbolic structure. In the non-compact cases of interest a
nondegenerate pairing requires a choice of boundary conditions and the role of
the conformal boundary in this structure remains to be understood.
\item {\it Quantum theory:} The reduction from 6D to 3D is a
consistent truncation of the classical theory only and 
at the quantum level
non-invariant modes run in loops. It would be interesting to compare the quantum
Kodaira-Spencer (BCOV) theory \cite{BCOV,Costello:2012cy} of $M_6$ with the
quantization of the three dimensional theory. A first test is one loop where the
relevant quantity is the torsion of $B_3$ twisted by the flat connection, the same
type of object that enters the one-loop partition functions of three dimensional
gravity \cite{Giombi:2008vd}.
\item {\it Topological strings:} The Kodaira--Spencer theory is the closed string field theory of the topological B-model \cite{BCOV}, just as Chern--Simons theory is the open string field theory of the A-model \cite{Witten:1992fb}.
   For $\Lambda=0$ and compact flat $B_3$, e.g.\ $B_3=T^3$, the fibre $\mathbb R^3$ of Section~\ref{s:Lambda-zero-6D}
can be replaced by a torus, since only fibre-independent fields enter, and $M_6$ is a compact Calabi-Yau
manifold ($M_6=T^6$ for $B_3=T^3$). For $\Lambda<0$, instead, $M_6$ is never a compact K\"ahler manifold: it is
compact only if $B_3$ is a closed hyperbolic manifold, and then it is not K\"ahler
(Example~\ref{example_Gamma_4}); among complete solutions it is K\"ahler only for $B_3={\mathbb H}_3$
(Corollary~\ref{Col:6.10}). In both cases the three-dimensional theory is a classical truncation of
Kodaira-Spencer, so the relation is established at the
level of the classical field theory only.
  Whether three dimensional gravity has a
genuine topological string interpretation and whether notions such as mirror
symmetry have a meaning in the presence of the non-abelian $SU(2)$ symmetry are
open questions. For $M_6=SL(2,\mathbb C)$, the background of twisted holography, this embedding is pursued in \cite{Erdmenger:2025lvv,Erdmenger:2026ufs}.
\item {\it Global aspects:}  By Theorem \ref{Th:6.9} and Corollary \ref{Col:6.10}, among complete smooth solutions only Euclidean $AdS_3$
  admits an invariant K\"ahler metric. For all other quotients $\Gamma\backslash\mathbb H_3$ (BTZ, massless BTZ,
  closed hyperbolic manifolds) the gravity action exists, but the double-copy gauge fixing of
  Section \ref{s:double-copy} does not. It would be interesting to know whether a weaker structure, for example a
  K\"ahler calculus with singularities as in Remark \ref{Rem:6.13}, is enough for the double copy.

\item {\it Deforming the spin connection:} For $\Lambda<0$ the differential BV algebra includes the deformations of the spin connection, while for $\Lambda=0$ the spin connection is kept fixed. The basic reason is that the Chern-Simons Lie algebra is $sl(2,{\mathbb C})= su(2)+i su(2)$ so that the connection of 3D gravity can be written as $\A=\omega+i\sqrt{-\Lambda} e$ with $i^2=-1$. The corresponding geometry in $6D$ is complex geometry, {\it i.e.} $J^2=-1$. Indeed, the deformation of the spin connection sits in the imaginary direction of the Beltrami differential (see \ref{def_q}). 

We can in principle apply a similar logic also to the other cases. For $\Lambda>0$
the CS gauge algebra is $su(2)\oplus su(2)= su(2) +\iota su(2)$ with $\iota$  a split-complex unit, {\it i.e.} $\iota^2=1$. The $6D$ geometry defined by $J^2=1$ is known as a {\it product structure}. For $\Lambda=0$, we can analogously describe the CS Lie algebra as $iso(3)= su(2)+\iota su(2)$ with $\iota^2=0$. The geometry defined by $J^2=0$ is known as a {\it tangent structure}.  It is natural to expect that we can get the full deformation using in each case the natural geometry defined by $J$.  

\item {\it Comparison with the double copy in AdS:} Euclidean $AdS_3$ is the distinguished
background of this paper: among complete smooth solutions it is the only one with a
double-copy gauge fixing (Corollary~\ref{Col:6.10}). In anti-de Sitter space the double copy has been
formulated mainly for boundary correlators \cite{Farrow:2018yni,Armstrong:2020woi,Albayrak:2020fyp,Alday:2021odx,Zhou:2021gnu,Diwakar:2021juk,Sivaramakrishnan:2021srm,Herderschee:2022ntr,Cheung:2022pdk,Lipstein:2023pih},
see also \cite{Beetar:2024ads3} for $AdS_3$. It would be interesting to compare these
constructions with the off-shell bulk double copy of Section~\ref{ss:AdS3}, whose propagator
$D^\dagger\bar D^\dagger/\Box$ depends on the choice of an invariant K\"ahler metric on
$SL(2,\mathbb C)$. Two features make the comparison nontrivial: the Lorenz gauge of the
hyperbolic metric does not satisfy (\ref{s5:Kahler-cond}), and since neither Chern-Simons
theory nor 3D gravity has local degrees of freedom, the boundary correlators are fixed by the
boundary conditions at the conformal boundary, which are not yet part of our construction.
\end{itemize}

\subsubsection*{Acknowledgements}

We are grateful to  Francesco Bigazzi and Domenico Seminara for discussions.
The research of M.\ B.\ S.\ is supported by
the Knut and Alice Wallenberg Foundation
(grant KAW 2023.0490).
 The research of M.\ Z.\ 
   is  supported by the  Swedish Research Council excellence center grant ``Geometry and Physics'' 2022-06593 
    and by the Swedish Research Council 
    research grant 2026-05391. 
    M.\ Z.\ is grateful to the 
   Simons Foundation for financial support through the grant ``Simons visiting program at GGI''
   and to GGI for the hospitality. F.B. is grateful to the Department of Physics of Uppsala University for support and hospitality.

\appendix

\section{Conventions on 3D gravity}\label{a1-3Dgravity} 

 In this appendix we collect our conventions on 3D gravity on the smooth $3$-manifold $B_3$. We are working in the Palatini-Cartan formalism and in Euclidean signature. The fields are the {\it coframe} $e$ and the {\it spin connection} $\omega$. We denote $V={\mathbb R^3}$ so that $so(3,{\mathbb R})=\wedge^2 V$; since orientable $3$-manifolds are parallelizable, the spin connection is described as $\omega\in \Omega^1(B_3,\wedge^2 V)$ and the coframe as $e\in\Omega^1(B_3,V)$ such that $e:TB_3\rightarrow V$ is invertible. By fixing the indices $a=1,2,3$ for $V={\mathbb R}^3=\langle T_a\rangle $, then $so(3,{\mathbb R})=\wedge^2 V$ can be identified with $V$ so that $\omega^a=\frac{1}{2}\epsilon^a_{\ bc}\omega^{cb}$. Here $\epsilon_{abc}$ is the totally antisymmetric tensor and the indices are raised/lowered with the metric tensor $\eta_{ab}=\delta_{ab}$. 
 
 In the first order formalism the action is defined as follows 
\begin{equation}
    S_\Lambda [e,\omega] = \frac{1}{8\pi G} \int \Big ( 
     e_a \wedge (d\omega^a + \frac{1}{2}\epsilon^{a}_{~~bc} \omega^b \wedge \omega^c ) + \frac{\Lambda}{6} \epsilon_{abc} e^a \wedge e^b \wedge e^c \Big )~,\label{app:action}
\end{equation}
 where $\Lambda$ is the cosmological constant. If $\det e\neq 0$ then this theory is equivalent to the Einstein-Hilbert action for the metric 
  $g_{\mu\nu}= e^a_\mu e^b_\nu \delta_{ab}$. Upon the variation of (\ref{app:action}) we obtain the following equations of motion
  \begin{align}
     &   d\omega^a + \frac{1}{2} \epsilon^a_{~~bc} \omega^b \wedge \omega^c +\frac{\Lambda}{2} \epsilon^a_{~~bc} e^b \wedge e^c =0~,\label{app-eqm1}\\
  &  d e^a + \epsilon^a_{~~bc} \omega^b \wedge e^c=0~.\label{app-eqm2}
  \end{align}

\begin{remark}[{\it Spin structure}]\label{r::spin_from_palatini_cartan}
The formulation of Einstein equations in the Palatini-Cartan formalism encodes some global data. The existence of an invertible $e:TB_3\rightarrow V={\mathbb R}^3$ implies that $B_3$ is orientable. 
The two solutions $(\omega,e)$ and $(\omega,-e)$ correspond to the two possible choices of orientation, so that once an orientation of $B_3$ is fixed we refer to the compatible 
solution as {\it the positively oriented solution}.

Moreover, any orthogonal frame $E:V={\mathbb R}^3\rightarrow TB_3$ (in particular $E=e^{-1}$ where $e$ is a solution of (\ref{app-eqm1}) and (\ref{app-eqm2})) fixes a {\it spin structure}. Indeed the spin group is $SU(2)$ and every principal $SU(2)$-bundle is topologically equivalent to the trivial bundle $M_6=B_3\times SU(2)$. Let $F_{SO}(B_3)$ denote the orthonormal frame bundle; the map $q_E:M_6\rightarrow F_{SO}(B_3)$ defined as $q_E(m,1)= E_m$ and extended as $q_E(m,g)=E_m\circ\bar{g}$, where ${\bar{g}}= g \  {\rm mod}\,  \{1,-1\}$, endows $M_6$ with a spin structure. If the global gauge group is chosen to be $C^\infty(B_3,SU(2))$ rather than $C^\infty(B_3,SO(3))$, {\it i.e.} those $SO(3)$ transformations that lift to $SU(2)$, then the spin structure is a gauge invariant.
\end{remark}

\begin{remark}
Every invertible vielbein $e= E^{-1}$ fixes a unique spin connection $\omega$ satisfying (\ref{app-eqm2}). Indeed, if $\nabla$ denotes the Levi-Civita covariant derivative of the induced metric then 
for each vector field $X$, the spin connection defined as
$$
\omega^a_{\ b}(X) = e^a(\nabla_X E_b)
$$
satisfies (\ref{app-eqm2}).
\end{remark}
  
The equations of motion have the following interpretation in terms of Chern-Simons theory \cite{Witten:1988hc}. If $\Lambda=0$ then the equations
   of motions can be packed into a flat connection $iso(3)= so(3) \ltimes \mathbb{R}^3$ as
$$
{\cal A}^a = \omega^a\oplus e^a\;.
$$   
If $\Lambda <0$ then $\Lambda=- \lambda^2$ and we can introduce the complex connection
   \begin{equation}
       {\cal A}^a = \omega^a + i \lambda ~e^a
   \end{equation}
    and the equations of motion (\ref{app-eqm1}), (\ref{app-eqm2}) can be understood as $sl(2, \mathbb{C})$
     flat connection
     \begin{equation}
         d {\cal A}^a + \frac{1}{2} \epsilon^a_{~~bc} {\cal A}^b \wedge {\cal A}^c =0~. 
     \end{equation}
  Since $sl(2, \mathbb{C})_{\mathbb R} \simeq so(3,1)$ we can also think of the equations of motion as flat $so(3,1)$ connection. If $\Lambda = \lambda^2 >0$ then we can recast the equations of motion (\ref{app-eqm1}), (\ref{app-eqm2}) as two flat $su(2)$ connections
  \begin{eqnarray}\label{app-dS-con1}
      {\cal A}^a_\pm = \omega^a \pm \lambda e^a
  \end{eqnarray}
   such that 
   \begin{eqnarray}\label{app-dS-con2}
       d {\cal A}_\pm^a + \frac{1}{2}\epsilon^a_{~~bc} {\cal A}^b_\pm \wedge {\cal A}^c_\pm =0~.
   \end{eqnarray}
   Since $so(4,{\mathbb R}) \simeq su(2) \oplus su(2)$, we have a single $so(4,{\mathbb R})$ flat connection.  

  For some calculations it is suitable that the connection has two Lie algebra indices and we define the following object
 \begin{equation}
     e^a_{~b} = \epsilon^a_{~~cb} e^c~,~~~~~ 
     \omega^a_{~b} = \epsilon^a_{~~cb} \omega^c~,
 \end{equation}
  then the equations of motion (\ref{app-eqm1}), (\ref{app-eqm2}) can be 
   rewritten as follows respectively
   \begin{align}
     & d\omega^a_{~b} + \omega^a_{~c} \wedge \omega^c_{~b} + \Lambda e^a_{~c} \wedge e^c_{~b}=0~,\\
    & d e^{a}_{~b} + \omega^a_{~c} \wedge e^c_{~b} + e^{a}_{~c} \wedge \omega^c_{~b}=0~.   
   \end{align}
   Sometimes we will use the mixed notations for $e^a$ and $\omega^a_{~b}$. 

 \section{Formal K\"ahler calculus with trace}\label{a-formal}

In all our examples the K\"ahler calculus is obtained in the same way.  We start from a differential BV algebra with a compatible trace and introduce an
$\mathfrak{sl}_2$ structure. Then we 
construct $\bar D$ and $D^\dagger$ as
commutators. Here we formalise this construction and all our arguments are purely algebraic.

\paragraph{Setting.} Let ${\cal K}=\bigoplus_{p,q}{\cal K}^{p,q}$ be a
bi-graded commutative algebra over $\mathbb{C}$ (or over $\mathbb R$ depending on the context) with bounded bi-grading
\begin{equation}\label{fa:bounded}
    {\cal K}^{p,q}=0\qquad\text{unless}\quad0\le p,q\le n~.
\end{equation}
An operator ${\cal O}$ has bi-degree $(r,s)$ if
${\cal O}({\cal K}^{p,q})\subset{\cal K}^{p+r,q+s}$ and parity $|{\cal O}|=r+s$ mod $2$.
Let $[-,-]$ denote the graded commutator and we define ${\sf N}$ to be the grading operator such that
${\sf N}|_{{\cal K}^{p,q}}=(q-p)$. For an operator ${\cal O}$ of bi-degree $(r,s)$ 
$[{\sf N},{\cal O}]=(s-r){\cal O}$ and we call $s-r$ the weight of ${\cal O}$.
By (\ref{fa:bounded}) any operator of weight larger than $2n$ vanishes.
 
\paragraph{Input:} The input consists of the following data $({\cal K}, D, \bar{D}^\dagger, {\rm Tr})$:
\begin{itemize}
\item an odd derivation $D$ of bi-degree $(1,0)$;
\item an odd operator $\bar D^\dagger$ of bi-degree $(0,-1)$ and order at most
two such that $\bar D^\dagger(1)=0$;
\item $D^2=(\bar D^\dagger)^2=[D,\bar D^\dagger]=0$;
\item a linear map ${\rm Tr}:{\cal K}\to\mathbb C$ of bi-degree $(-n,-n)$ such
that $D$ and $\bar D^\dagger$ satisfy (\ref{eq:Tr-derivations}) and
(\ref{eq:Tr-second-order}).
\end{itemize}
Thus $({\cal K},D,\bar D^\dagger)$ is a differential BV algebra with
compatible trace, as in Section~\ref{s:double-copy}.
 
\paragraph{$\mathfrak{sl}_2$ structure:} A \emph{K\"ahler $\mathfrak{sl}_2$
structure} is a pair of even derivations ${\sf L}$ and ${\sf\Lambda}$ of
bi-degrees $(1,-1)$ and $(-1,1)$ respectively such that
\begin{equation}\label{fa:sl2}
    [{\sf\Lambda},{\sf L}]={\sf N}~,\qquad
    [{\sf L},D]=0~,\qquad[{\sf L},\bar D^\dagger]=0~.
\end{equation}
Then $[{\sf N},{\sf L}]=-2{\sf L}$ and $[{\sf N},{\sf\Lambda}]=2{\sf\Lambda}$ and thus
 $({\sf\Lambda},{\sf N},{\sf L})$ is an $\mathfrak{sl}_2$ triple acting on
operators by ${\rm ad}$-action. $D$ and $\bar D^\dagger$ have weight $-1$ and
(\ref{fa:sl2}) says that they are lowest weight vectors. In all examples
$[{\sf\Lambda},{\sf L}]={\sf N}$ is a pointwise algebraic condition and
$[{\sf L},D]=[{\sf L},\bar D^\dagger]=0$ is the K\"ahler condition.
 
\begin{lemma}\label{fa:lemma}
If ${\cal O}$ has weight $-1$ and $[{\sf L},{\cal O}]=0$ then $[{\sf L},[{\sf\Lambda},{\cal O}]]={\cal O}$
and $[{\sf\Lambda},[{\sf\Lambda},{\cal O}]]=0$.
\end{lemma}
 
{\it Proof.} Let ${\cal O}_k={\rm ad}_{\sf\Lambda}^k{\cal O}$, of weight $2k-1$. The Jacobi
identity and (\ref{fa:sl2}) give us
$[{\sf L},{\cal O}_k]=-(2k-3){\cal O}_{k-1}+[{\sf\Lambda},[{\sf L},{\cal O}_{k-1}]]$ and thus
$[{\sf L},{\cal O}_k]=k(2-k){\cal O}_{k-1}$. By (\ref{fa:bounded}) we have 
${\cal O}_k=0$ for $2k-1>2n$.
If $m$ is the largest integer with ${\cal O}_m\neq0$  then
$0=[{\sf L},{\cal O}_{m+1}]=(m+1)(1-m){\cal O}_m$ and so $m\le1$.\qquad\qed
 
\begin{proposition}[K\"ahler calculus]\label{fa:prop-kahler}
For $\varepsilon\in\mathbb C^\times$ define new operators
\begin{equation}\label{fa:def}
    \bar D=\varepsilon\,[{\sf\Lambda},D]~,\qquad
    D^\dagger=-\varepsilon\,[{\sf\Lambda},\bar D^\dagger]~.
\end{equation}
Then $\bar D$ is an odd derivation of bi-degree $(0,1)$ and $D^\dagger$ is an
odd operator of bi-degree $(-1,0)$ and order at most two with
$D^\dagger(1)=0$. The operators $(D,\bar D,D^\dagger,\bar D^\dagger)$ satisfy
the relations (\ref{kahler_algebra}). Moreover $(D,\bar D)$ and
$(\bar D^\dagger,D^\dagger)$ are $\mathfrak{sl}_2$ doublets
\begin{equation}
    [{\sf\Lambda},\bar D]=[{\sf\Lambda},D^\dagger]=0~,\qquad
    [{\sf L},\bar D]=\varepsilon D~,\qquad[{\sf L},D^\dagger]=-\varepsilon\bar D^\dagger~.
\end{equation}
Finally, $\Box$ commutes with all four operators and with ${\sf L}$,
${\sf\Lambda}$.
\end{proposition}
 
{\it Proof.} The doublet relations follow from Lemma~\ref{fa:lemma} applied to
$D$ and $\bar D^\dagger$. The relations (\ref{kahler_algebra}) follow from the
graded Jacobi identity
\begin{itemize}
\item $[D,\bar D]=\varepsilon[D,[{\sf\Lambda},D]]=0$ since
$[D,[{\sf\Lambda},D]]=-[D,[{\sf\Lambda},D]]$ by $D^2=0$;
\item $\bar D^2=\frac\varepsilon2[\bar D,[{\sf\Lambda},D]]
=\frac\varepsilon2\big([[\bar D,{\sf\Lambda}],D]+[{\sf\Lambda},[\bar D,D]]\big)=0$;
\item $[D,D^\dagger]=\varepsilon[[{\sf\Lambda},D],\bar D^\dagger]=[\bar D,\bar D^\dagger]$,
using $[D,\bar D^\dagger]=0$;
\item computing $[{\sf\Lambda},\Box]$ from both expressions for $\Box$ gives
$-\varepsilon^{-1}[\bar D,D^\dagger]=\varepsilon^{-1}[\bar D,D^\dagger]$ and thus
$[\bar D,D^\dagger]=0$.
\end{itemize}
The relations involving $D^\dagger$ follow in the same way from those for
$\bar D^\dagger$.\qquad\qed
 
\begin{proposition}[Trace]\label{fa:prop-trace}
For any even derivation ${\sf\Lambda}$ of bi-degree $(-1,1)$ the operators defined in 
(\ref{fa:def}) satisfy (\ref{eq:Tr-derivations})-(\ref{eq:Tr-second-order}).
In particular if (\ref{fa:sl2}) holds then $({\cal K},D,\bar D,D^\dagger,\bar D^\dagger,{\rm Tr})$
is a K\"ahler calculus with trace.
\end{proposition}
 
{\it Proof:} A nonzero ${\sf\Lambda}c$ of bi-degree $(n,n)$ would require
$c\in{\cal K}^{n+1,n-1}=0$ and so ${\rm Tr} ({\sf\Lambda}(...))=0$ pointwise. Since
${\sf\Lambda}$ is an even derivation we have 
${\rm Tr}(({\sf\Lambda}a)b)=-{\rm Tr}(a\,{\sf\Lambda}b)$. Therefore
${\rm Tr} (\bar{D}(...))=\varepsilon\,{\rm Tr}([{\sf\Lambda},D](...))=0$  which for the
derivation $\bar D$ is (\ref{eq:Tr-derivations}). Combining anti-self-adjointness
of ${\sf\Lambda}$ with self-adjointness of $\bar D^\dagger$ gives us
${\rm Tr}(([{\sf\Lambda},\bar D^\dagger]a)b)=(-1)^{|a|}{\rm Tr}(a\,[{\sf\Lambda},\bar D^\dagger]b)$
which is (\ref{eq:Tr-second-order}) for $D^\dagger$.\qquad\qed
 
\begin{corollary}\label{fa:cor}
$\Box$ is self-adjoint with respect to ${\rm Tr}$ and $({\cal K},\bar D,-D^\dagger,{\rm Tr})$
is again a differential BV algebra with compatible trace  with the two
gradings exchanged. Thus both ${\rm Im}(\bar D^\dagger)$ and
${\rm Im}(D^\dagger)$ carry cyclic dgLa structures as discussed in 
Section~\ref{s:double-copy}.
\end{corollary}
 
\begin{remark}
\begin{itemize}
\item The trace compatibility of $\bar D$ and $D^\dagger$ uses only bi-degree
counting. It requires no normalization of ${\sf L},{\sf\Lambda}$ relative to
${\rm Tr}$  and  no Calabi-Yau type condition.
\item The constant $\varepsilon$ fixes the normalization of $\Box$. It is
chosen such that $\Box$ is the positive Laplacian (we look at the leading term in derivatives)
\begin{itemize}
\item $\varepsilon=1$ for $\Lambda=0$  with
${\sf L}=e^a{}_\mu\theta^a\partial_{\psi_\mu}$,
${\sf\Lambda}=E_a{}^\mu\psi_\mu\partial_{\theta^a}$;
\item $\varepsilon=i$ for $\Lambda<0$  with ${\sf L}$, ${\sf\Lambda}$ as in
(\ref{s5:L-Lambda});
\item $\varepsilon=-i$ for polyvector fields with ${\sf L}$, ${\sf\Lambda}$
as in (\ref{PV-Lefschetz}).
\end{itemize}
\item The only non-algebraic input needed for the actions of
Section~\ref{s:double-copy} is the invertibility of $\Box$ on
${\rm Im}(\bar D^\dagger)$ and ${\rm Im}(D^\dagger)$ which in some examples
may follow from positivity of the metric, respectively of $H$.
\end{itemize}
\end{remark}

\section{K\"ahler geometry and its calculus}\label{a-Kahler}

Here we summarize the standard facts about K\"ahler geometry needed for our construction. A manifold $M_{2d}$ of real dimension $2d$ is K\"ahler if it is
equipped with an integrable complex structure $J$ and a Hermitian metric $g$ whose associated two-form $\varpi$ is closed, $d\varpi=0$. We use the convention
$\varpi(X,Y)=g(JX,Y)$. In holomorphic coordinates we have the following expression 
\begin{equation}
    \varpi=i g_{i\bar{j}}\,dz^i\wedge d\bar{z}^{\bar{j}}~.
\end{equation}
Equivalently, the Levi-Civita connection for $g$ satisfies $\nabla J=0$ and
consequently $\nabla\varpi=0$. Locally the metric $g$ can be written as
$g_{i\bar{j}}=\partial_i\partial_{\bar{j}}K$ for a real K\"ahler potential
$K$ with positive-definite complex Hessian. The only nonvanishing
Christoffel symbols are 
\begin{equation}\label{Christoffel-Kahler}
    \Gamma^k_{ij}=g^{k\bar l}\partial_i g_{j\bar l}~,\qquad
    \Gamma^{\bar k}_{\bar i\bar j}=\overline{\Gamma^k_{ij}}~,\qquad
    \Gamma^j_{ji}=\partial_i\log\det g~.
\end{equation}

\subsection{Differential forms}

For us  the crucial point is that a K\"ahler structure equips
the space of differential forms with operators satisfying the relations of a
K\"ahler calculus in the sense of Section~\ref{s:double-copy}. We identify
complex-valued differential forms with functions on the parity shifted
tangent bundle
\begin{equation}
  {\cal K} = \Omega^\bullet(M_{2d};\mathbb C)=C^\infty(T[1]M_{2d};\mathbb C)~,
\end{equation}
where $\theta^I$ are odd fibre coordinates representing $dx^I$. All
derivatives with respect to odd variables are left derivatives and  in
particular $\partial/\partial\theta^I$ is understood as the contraction
$\iota_{\partial_I}$. The induced covariant derivative is
 understood as the following operator
\begin{equation}
    \nabla_I=\partial_I-\Gamma^K_{IJ}\,\theta^J\frac{\partial}{\partial\theta^K}~.\label{eq-cov-der-forms}
\end{equation}
In holomorphic coordinates the Dolbeault operators and their formal $L^2$
adjoints with respect to the Hermitian inner product
$(\alpha,\beta)=\int_{M_{2d}}\alpha\wedge *\bar\beta$ are
\begin{align}
    \partial&=\theta^i\nabla_i~,
    &\bar\partial&=\theta^{\bar{i}}\nabla_{\bar{i}}~,\\
    \partial^\dagger&=-g^{i\bar{j}}\frac{\partial}{\partial\theta^i}\nabla_{\bar{j}}~,
    &\bar\partial^\dagger&=-g^{j\bar{i}}\frac{\partial}{\partial\theta^{\bar{i}}}\nabla_j~.
\end{align}
Here and below, statements involving integration by parts are understood on a
compact manifold without boundary or with suitable support or with suitable fall-off conditions that
eliminate boundary terms.

Denote by $[\,\cdot\,,\cdot\,]$ the graded commutator. The Dolbeault operators
and their adjoints square to zero and obey
\begin{align}
    [\partial,\bar\partial]&=0~,
    &[\partial^\dagger,\bar\partial^\dagger]&=0~,\\
    [\partial,\bar\partial^\dagger]&=0~,
    &[\bar\partial,\partial^\dagger]&=0~,\\
    [\partial,\partial^\dagger]&=[\bar\partial,\bar\partial^\dagger]
     =\frac12\Delta_{\rm dR}~,
\end{align}
where $\Delta_{\rm dR}=dd^\dagger+d^\dagger d$ is the de Rham Laplacian. The
Lefschetz operator $L=\varpi\wedge$ and its adjoint
$\Lambda=L^\dagger=-ig^{j\bar i}\,\frac{\partial}{\partial\theta^{\bar i}}
\frac{\partial}{\partial\theta^j}$ satisfy
\begin{align}
    [\Lambda,\partial]&=i\bar\partial^\dagger~,
    &[\Lambda,\bar\partial]&=-i\partial^\dagger~,\\
    [L,\partial^\dagger]&=i\bar\partial~,
    &[L,\bar\partial^\dagger]&=-i\partial~,\\
    [L,\partial]&=0~,
    &[L,\bar\partial]&=0~,
\end{align}
and $[\Lambda,L]$ acts on a $k$-form as multiplication by $d-k$. For the derivation and further details the reader may consult \cite{DemaillyCADG}. Thus in our terminology $\Big (\Omega^\bullet(M_{2d};\mathbb C), \partial, \bar{\partial}, \partial^\dagger, \bar{\partial}^\dagger \Big)$ is an example of
 the K\"ahler calculus (actually this example motivates the name). 

\subsection{Polyvector-valued forms}

Introduce the algebra of polyvector-valued forms
\begin{equation}
    {\rm PV}^{p,q}(M_{2d})=\Omega^{0,p}\big(M_{2d},\wedge^qT^{1,0}M_{2d}\big)~,
    \qquad
    {\rm PV}(M_{2d})=\bigoplus_{p,q}{\rm PV}^{p,q}(M_{2d})~.
\end{equation}
 Let us use the following ordering conventions for the indices: the first index is the antiholomorphic form
degree and the second the polyvector degree, so that ${\rm PV}^{p,q}$ is the
space ${\cal K}^{p,q}$ of Section~\ref{s:double-copy} (this is transposed with
respect to part of the literature). The local odd generators are
$\theta^{\bar i}$ and $\psi_i$, representing $d\bar z^{\bar i}$ and
$\partial_{z^i}$ respectively. They anticommute with one another and the total
degree of an element of ${\rm PV}^{p,q}$ is $|a|=p+q$. Thus
 ${\rm PV}(M_{2d})$ can be thought of as the space of functions
\begin{equation}
    {\rm PV}(M_{2d})=C^\infty\Big(\big(T^{0,1}[1]\oplus T^{*1,0}[1]\big)M_{2d}\Big)~.
\end{equation}
The odd variables $\theta^{\bar i}$ are common to forms and polyvector-valued
forms while  the two algebras differ by the exchange of $\theta^i$ (forms) with
$\psi_i$ (polyvectors). On polyvector-valued forms the covariant derivatives
are the following operators
\begin{align}
    \nabla_i&=\partial_i+\Gamma^k_{ij}\,\psi_k\frac{\partial}{\partial\psi_j}~,\label{eq-cov-der-PV-1}\\
    \nabla_{\bar{i}}&=\partial_{\bar{i}}
       -\Gamma^{\bar{k}}_{\bar{i}\bar{j}}\,\theta^{\bar{j}}\frac{\partial}{\partial\theta^{\bar{k}}}~.\label{eq-cov-der-PV-2}
\end{align}

\subsection{Holomorphic volume form and the operators}
 
Suppose now that $M_{2d}$ carries a holomorphic volume form, i.e. a
nowhere-vanishing $\Omega\in\Omega^{d,0}(M_{2d})$ with $\bar\partial\Omega=0$.
Its existence is equivalent to the holomorphic triviality of the canonical
bundle $K_M$. In local holomorphic coordinates we use the following conventions
\begin{equation}\label{Omega-top}
    \Omega=\Omega_{1\cdots d}(z)\,dz^1\wedge\cdots\wedge dz^d~,
\end{equation}
where the component $\Omega_{1\cdots d}$ is holomorphic and nowhere zero.
Under a holomorphic change of coordinates $z\to w(z)$ it transforms as
$\Omega^{(z)}_{1\cdots d}=\mathcal J\,\Omega^{(w)}_{1\cdots d}$ with
$\mathcal J=\det(\partial w/\partial z)$. We assume no relation between $\Omega$ and the
K\"ahler metric in this subsection unless this is specified explicitly. 
 The two structures are compared
by the pointwise norm $\|\Omega\|_g$ of $\Omega$ which is a positive function defined
by
\begin{equation}\label{norm-Omega}
    \|\Omega\|^2_g\,\frac{\varpi^d}{d!}=i^{d^2}\,\Omega\wedge\bar\Omega
    \qquad\text{{or}}\qquad
    \|\Omega\|^2_g=\frac{|\Omega_{1\cdots d}|^2}{\det(g_{k\bar l})}
\end{equation}
in local coordinates where the numerical factor is chosen to match the formulas below. 
 
Contraction with $\Omega$ defines an isomorphism
\begin{equation}\label{contraction_omega}
    I_\Omega:{\rm PV}^{p,q}(M_{2d})\longrightarrow\Omega^{d-q,p}(M_{2d})~,
    \qquad I_\Omega(a)=\iota_a\Omega~.
\end{equation}
To fix all signs we define it on ordered monomials by the following expression 
\begin{equation}
 I_\Omega\big(h\,\theta^{\bar j_1}\cdots\theta^{\bar j_p}\,\psi_{i_1}\cdots\psi_{i_q}\big)
 =h\,d\bar z^{\bar j_1}\wedge\cdots\wedge d\bar z^{\bar j_p}\wedge
   \iota_{\partial_{z^{i_1}}}\cdots\iota_{\partial_{z^{i_q}}}\Omega~.
\end{equation}
The order of the contractions is part of the convention. The inverse
$F_\Omega=I_\Omega^{-1}$ is the fibrewise odd Fourier transform in the
holomorphic odd variables
\begin{equation}
 F_\Omega:C^\infty(T[1]M_{2d};\mathbb C)\longrightarrow
 C^\infty\Big(\big(T^{0,1}[1]\oplus T^{*1,0}[1]\big)M_{2d}\Big)~.
\end{equation}
With this ordering it intertwines the odd operators without any additional
signs
\begin{equation}\label{eq:Fourier-rules}
    F_\Omega\,\theta^i\,F_\Omega^{-1}=\frac{\partial}{\partial\psi_i}~,\qquad
    F_\Omega\,\frac{\partial}{\partial\theta^i}\,F_\Omega^{-1}=\psi_i~,\qquad
    F_\Omega\,\theta^{\bar i}\,F_\Omega^{-1}=\theta^{\bar i}~,\qquad
    F_\Omega\,\frac{\partial}{\partial\theta^{\bar i}}\,F_\Omega^{-1}
    =\frac{\partial}{\partial\theta^{\bar i}}~,
\end{equation}
where $\theta^i$ denotes multiplication by $dz^i$. Since $I_\Omega=\Omega_{1\cdots d}\,I_0$
with $I_0$ the contraction with $dz^1\wedge\cdots\wedge dz^d$ then the operators
without $z$-derivatives are not affected by the factor $\Omega_{1\cdots d}$.
 
\paragraph{The operators:} We transport the Dolbeault calculus to ${\rm PV}$,
\begin{align}\label{KS_operator_omega}
    D&=F_\Omega\,\bar\partial\,F_\Omega^{-1}~,
    &\bar D^\dagger&=-F_\Omega\,\partial\,F_\Omega^{-1}~,\\
    D^\dagger&=F_\Omega\,\bar\partial^\dagger F_\Omega^{-1}~,
    &\bar D&=-F_\Omega\,\partial^\dagger F_\Omega^{-1}~.
\end{align}
The Lefschetz operators become the algebraic even derivations
\begin{equation}\label{PV-Lefschetz}
    {\sf L}=F_\Omega\,L\,F_\Omega^{-1}=-i\,g_{k\bar l}\,\theta^{\bar l}\frac{\partial}{\partial\psi_k}~,\qquad
    {\sf\Lambda}=F_\Omega\,\Lambda\,F_\Omega^{-1}=i\,g^{j\bar i}\,\psi_j\frac{\partial}{\partial\theta^{\bar i}}~,
\end{equation}
and the K\"ahler identities give
\begin{equation}\label{PV-Kahler-identities}
    \bar D=-i\,[{\sf\Lambda},D]~,\qquad D^\dagger=i\,[{\sf\Lambda},\bar D^\dagger]~,\qquad
    [{\sf L},D]=[{\sf L},\bar D^\dagger]=0~.
\end{equation}
This is the structure of Appendix~\ref{a-formal} with $\varepsilon=-i$.
 
\paragraph{Explicit form:} The operators differ from the naive covariant
expressions only through the $(1,0)$-form
\begin{equation}\label{v-form}
    v=\partial\log\|\Omega\|^2_g~,\qquad
    v_i=\partial_i\log\Omega_{1\cdots d}-\Gamma^j{}_{ji}~,
\end{equation}
where we used (\ref{norm-Omega}), $\partial_i\bar\Omega_{1\cdots d}=0$ and
$\Gamma^j{}_{ji}=\partial_i\log\det g$. In local holomorphic coordinates with
$\nabla$ given by
(\ref{eq-cov-der-PV-1})--(\ref{eq-cov-der-PV-2}) we find
\begin{align}\label{KS_kahler_algebra_general}
    D&=\theta^{\bar{i}}\nabla_{\bar{i}}~,
    &\bar D&=\psi_i\,g^{i\bar{j}}\nabla_{\bar{j}}~,\\
    D^\dagger&=-g^{j\bar{i}}\frac{\partial}{\partial\theta^{\bar{i}}}\nabla_j
    \;-\;g^{j\bar i}\,v_j\,\frac{\partial}{\partial\theta^{\bar i}}~,
    &\bar D^\dagger&=-\frac{\partial}{\partial\psi_i}\nabla_i
    \;-\;v_i\,\frac{\partial}{\partial\psi_i}~.\notag
\end{align}
  By
(\ref{v-form}) the metric drops out of $\bar D^\dagger$ and this is minus the holomorphic 
 divergence operator
\begin{equation}
    \bar D^\dagger=-\frac1{\Omega_{1\cdots d}}\,\frac{\partial}{\partial\psi_i}\,
    \partial_i\,\Omega_{1\cdots d}~.
\end{equation}
It depends only on $J$ and $\Omega$ and it is invariant
under $\Omega\to c\,\Omega$, $c\in\mathbb C^\times$.
 $D$ is the Dolbeault differential of polyvector-valued forms and depends
only on $J$.
 The metric enters only through $\bar D$ and $D^\dagger$ 
via  ${\sf\Lambda}$.

By (\ref{KS_operator_omega})  all four operators
square to zero and satisfy
\begin{align}
    [D,\bar D]&=0~,
    &[D,\bar D^\dagger]&=0~,\\
    [D^\dagger,\bar D]&=0~,
    &[D^\dagger,\bar D^\dagger]&=0~,\\
    [D,D^\dagger]&=[\bar D,\bar D^\dagger]=\Box~,
    &\Box&=\frac12F_\Omega\,\Delta_{\rm dR}\,F_\Omega^{-1}~,
\end{align}
which are precisely the relations (\ref{kahler_algebra}). On functions $\Box$ acts as
\begin{equation}
    \Box=-g^{j\bar i}\partial_j\partial_{\bar i}
    -g^{j\bar i}\,v_j\,\partial_{\bar i}~,
\end{equation}
and this is the positive Laplacian plus a first-order drift term.   Thus
the K\"ahler calculus of forms is transported to polyvector-valued forms for
\emph{any} K\"ahler metric and \emph{any} holomorphic volume form. The
operators $D^\dagger$ and $\bar D$ are the formal adjoints of $D$ and
$\bar D^\dagger$ with respect to the Hermitian inner product
\begin{equation}\label{PV-inner}
    (a,b)_{\rm PV}=(I_\Omega a,I_\Omega b)
    =\int_{M_{2d}}\langle a,b\rangle_g\,\|\Omega\|^2_g\,{\rm vol}_g~.
\end{equation}
 
The overall sign of $\bar D^\dagger$ is a convention which is fixed such that the
bracket (\ref{eq:bracket}) generated by $\bar D^\dagger$ restricts to the
ordinary Lie bracket of vector fields, see Appendix~\ref{a3-KS}. With the
opposite choice the overall sign of (\ref{eq:bracket}) would have to be
reversed. The sign of $\bar D$ is then fixed by $[\bar D,\bar D^\dagger]=[D,D^\dagger]$.
 
\subsection{Calabi-Yau manifolds}
 
Assume in addition that $\Omega$ is parallel with respect to the K\"ahler
metric, $\nabla\Omega=0$. Since $\Omega$ is holomorphic and $\|\Omega\|_g$ is
real then this is equivalent to
\begin{equation}\label{CY-condition}
    v=\partial\log\|\Omega\|^2_g=0~,\qquad\text{{or}}\qquad
    \|\Omega\|_g={\rm const}~.
\end{equation}
In local coordinates $|\Omega_{1\cdots d}|^2=c\,\det(g_{k\bar l})$ with $c>0$
constant. This implies that $g$ is Ricci-flat:
$R_{i\bar j}=-\partial_i\partial_{\bar j}\log\det g
=-\partial_i\partial_{\bar j}\log|\Omega_{1\cdots d}|^2=0$. A
nowhere-vanishing holomorphic volume form alone does not imply this for an
arbitrary K\"ahler metric. On a compact K\"ahler manifold with holomorphically
trivial canonical bundle then Yau's theorem provides a unique Ricci-flat K\"ahler
metric in each K\"ahler class and for it $\Omega$ is parallel. We refer to
$(M_{2d},J,g,\Omega)$ with $\nabla\Omega=0$ as a Calabi-Yau manifold. Since in our context 
 many relevant examples are non-compact then we cannot apply  Yau's theorem and 
 this is why we allow $\Omega$ and K\"ahler metric to be unrelated in general.

For a Calabi-Yau manifold
$F_\Omega$ commutes with the covariant derivatives
$F_\Omega\nabla_IF_\Omega^{-1}=\nabla_I$  where the operators are given by
(\ref{eq-cov-der-forms}) and (\ref{eq-cov-der-PV-1})-(\ref{eq-cov-der-PV-2}) on
the respective spaces. The correction terms in (\ref{KS_kahler_algebra_general})
vanish and the operators take the simple covariant form
\begin{align}\label{KS_kahler_algebra}
    D&=\theta^{\bar{i}}\nabla_{\bar{i}}~,
    &\bar D&=\psi_i\,g^{i\bar{j}}\nabla_{\bar{j}}~,\\
    D^\dagger&=-g^{j\bar{i}}\frac{\partial}{\partial\theta^{\bar{i}}}\nabla_j~,
    &\bar D^\dagger&=-\frac{\partial}{\partial\psi_i}\nabla_i~.\notag
\end{align}
On functions $\Box=-g^{j\bar i}\partial_j\partial_{\bar i}$, and
(\ref{PV-inner}) is $\|\Omega\|^2_g$ times the $L^2$ inner product on
${\rm PV}$ induced by $g$. Thus $D^\dagger$ and $\bar D$ are the adjoints of
$D$ and $\bar D^\dagger$ with respect to the unweighted inner product. In
coordinates with $\Omega_{1\cdots d}=1$ we have 
\begin{equation}
    D=\theta^{\bar i}\partial_{\bar i}~,\qquad
    \bar D^\dagger=-\frac{\partial}{\partial\psi_i}\partial_i~.
\end{equation}
 
The Calabi-Yau condition is therefore needed only for the covariant form
(\ref{KS_kahler_algebra}) and for the adjointness with respect to the
unweighted inner product. It is not needed for the K\"ahler calculus nor (as
we show next) for its compatibility with the trace.
 
\subsection{Trace and Berezin measure}
 
The holomorphic volume form defines a trace on polyvector-valued forms as follows
\begin{equation}\label{KS_trace}
    {\rm Tr}(a)=\int_{M_{2d}}I_\Omega(a)\wedge\Omega
    =\int_{M_{2d}}\iota_a\Omega\wedge\Omega~.
\end{equation}
If $a\in{\rm PV}^{p,q}$  then $\iota_a\Omega$ is a differential $(d-q,p)$-form and thus the trace
vanishes unless $(p,q)=(d,d)$. On $M_6$ it selects ${\rm PV}^{3,3}$ in
agreement with the bi-degree $(-3,-3)$ assumed in Section~\ref{s:double-copy}.
It is complex bilinear and this is not a Hermitian inner product since the second factor is
$\Omega$, not $\bar\Omega$. The pairing $(a,b)\mapsto{\rm Tr}(ab)$ between
${\rm PV}^{p,q}$ and ${\rm PV}^{d-p,d-q}$ is nondegenerate. The trace depends
only on $J$ and $\Omega$ and not on the metric.
 
In superspace language (\ref{KS_trace}) is a Berezin integral. Let
$a_{\rm top}$ be the coefficient of
$\theta^{\bar 1}\cdots\theta^{\bar d}\psi_1\cdots\psi_d$ in $a$. Then we have the following 
 explicit formula 
\begin{equation}\label{eq:Berezin-trace}
    {\rm Tr}(a)=\int d^{2d}z\,d^d\bar\theta\,d^d\psi\;\big(\Omega_{1\cdots d}\big)^2\,a~,
\end{equation}
where $d^d\bar\theta$ is the Berezin measure for the variables
$\theta^{\bar i}$ which is normalized together with $d^d\psi$ by
$\int d^d\bar\theta\,d^d\psi\;\theta^{\bar 1}\cdots\theta^{\bar d}\psi_1\cdots\psi_d=1$
and $d^{2d}z=(-1)^{d(d-1)/2}\,d\bar z^1\wedge\cdots\wedge d\bar z^d\wedge
dz^1\wedge\cdots\wedge dz^d$. The sign is produced by the ordering of the
contractions in $I_\Omega$. The factor $(\Omega_{1\cdots d})^2$ is essential. Under a
holomorphic change of coordinates $z\to w(z)$ with Jacobian
$\mathcal J=\det(\partial w/\partial z)$ the variables $\theta^{\bar i}$
transform like $d\bar z^{\bar i}$ and $\psi_i$ like $\partial_{z^i}$ and thus
\begin{equation}
    a^{(z)}_{\rm top}=\bar{\mathcal J}\,\mathcal J^{-1}\,a^{(w)}_{\rm top}~,\qquad
    d^{2d}z=|\mathcal J|^{-2}\,d^{2d}w~,\qquad
    \Omega^{(z)}_{1\cdots d}=\mathcal J\,\Omega^{(w)}_{1\cdots d}~.
\end{equation}
Hence $a^{(z)}_{\rm top}\,d^{2d}z=\mathcal J^{-2}\,a^{(w)}_{\rm top}\,d^{2d}w$.
The flat Berezin measure on $(T^{0,1}[1]\oplus T^{*1,0}[1])M_{2d}$ is
therefore not invariant but takes values in $K_M^{\otimes(-2)}$. An invariant
measure requires a nowhere-vanishing holomorphic section of
$K_M^{\otimes2}$ which is  $\Omega\otimes\Omega$. This is how the holomorphic
volume form enters the trace. Under $\Omega\to c\,\Omega$ the trace scales as
${\rm Tr}\to c^2\,{\rm Tr}$ which can be absorbed into the overall coupling
constant.
 
\paragraph{K\"ahler calculus with trace:} For any K\"ahler metric and any
holomorphic volume form (with suitable boundary conditions which guarantee absence of the boundary terms at infinity) for all
homogeneous $a,b\in{\rm PV}(M_{2d})$
\begin{align}
    {\rm Tr}\big((Da)\,b\big)&=(-1)^{|a|+1}{\rm Tr}(a\,Db)~,
    &{\rm Tr}\big((\bar Da)\,b\big)&=(-1)^{|a|+1}{\rm Tr}(a\,\bar Db)~,\label{eq:KS-Tr-1}\\
    {\rm Tr}\big((D^\dagger a)\,b\big)&=(-1)^{|a|}{\rm Tr}(a\,D^\dagger b)~,
    &{\rm Tr}\big((\bar D^\dagger a)\,b\big)&=(-1)^{|a|}{\rm Tr}(a\,\bar D^\dagger b)~.\label{eq:KS-Tr-2}
\end{align}
Hence ${\rm PV}(M_{2d})$ with the operators (\ref{KS_operator_omega}) and the
trace (\ref{KS_trace}) (for $d=3$) is a K\"ahler calculus with trace in the
sense of Section~\ref{s:double-copy}. The proof proceeds as follows.
\begin{itemize}
\item For $D$: ${\rm Tr}(Dc)=\int d(I_\Omega c\wedge\Omega)=0$, using
$\bar\partial\Omega=0$.
\item For $\bar D^\dagger$: locally ${\rm Tr}(ab)={\rm Tr}_0\big((\Omega_{1\cdots d}\,a)(\Omega_{1\cdots d}\,b)\big)$
and $\bar D^\dagger=\Omega_{1\cdots d}^{-1}\,\bar D^\dagger_0\,\Omega_{1\cdots d}$, where ${\rm Tr}_0$ and
$\bar D^\dagger_0=-\partial_{\psi_i}\partial_i$ are the flat expressions. The
relation then follows from integration by parts in $z$ and in $\psi$.
\item For $\bar D$ and $D^\dagger$: by (\ref{PV-Kahler-identities}) this is
Proposition~\ref{fa:prop-trace}. ${\sf\Lambda}$ has bi-degree $(-1,1)$ and thus
${\rm Tr} ({\sf\Lambda}(...))=0$ for degree reasons and the metric never enters
the trace relations.
\end{itemize}
In particular  no compatibility between $\Omega$ and the metric volume form is
required. The relations involving only $D$, $\bar D^\dagger$ and ${\rm Tr}$
use only $J$ and $\Omega$.

\section{Review of the Kodaira-Spencer theory}\label{a3-KS}

The Kodaira-Spencer theory describes deformations of the complex structures of a
complex manifold. 
Such a deformation is represented by a Beltrami
differential
\begin{equation}
    \mu=\mu_{\bar{i}}^j\,d\bar z^{\bar{i}}\otimes\partial_{z^j}
    \in\Omega^{0,1}(M_{2d},T^{1,0}M_{2d})~.
\end{equation}
It defines a deformed anti-holomorphic tangent distribution as the graph
\begin{equation}
    T_\mu^{0,1}M_{2d}
    =\left\{v^{\bar{i}}\big(\partial_{\bar{i}}+\mu_{\bar{i}}^j\partial_j\big):
                  v\in T^{0,1}M_{2d}\right\}.
\end{equation}
For sufficiently small $\mu$ this distribution is transverse to its complex
conjugate and therefore defines an almost complex structure. Its
integrability is equivalent to closure under the Lie bracket
 which implies the following
\begin{equation}\label{integrab-cond}
    \partial_{\bar{k}}\mu_{\bar{i}}^j-\partial_{\bar{i}}\mu_{\bar{k}}^j
    +\mu_{\bar{k}}^s\partial_s\mu_{\bar{i}}^j
    -\mu_{\bar{i}}^s\partial_s\mu_{\bar{k}}^j=0~.
\end{equation}

In the superlanguage of Appendix~\ref{a-Kahler}
$\mu=\mu_{\bar{i}}^j\,\theta^{\bar{i}}\psi_j$ is an even element of
${\rm PV}^{1,1}$. The operator $\bar D^\dagger$ is of second order with respect
to the product on ${\rm PV}$ and with the conventions of
Section~\ref{s:double-copy} it generates the bracket
\begin{equation}\label{KS-bracket}
    \{a,b\}=(-1)^{|a|}
    \left(\bar D^\dagger(ab)-(\bar D^\dagger a)\,b-(-1)^{|a|}a\,\bar D^\dagger b\right)~.
\end{equation}
In holomorphic coordinates it reads explicitly as follows
\begin{equation}\label{KS-Schouten}
    \{a,b\}=(-1)^{|a|+1}\frac{\partial a}{\partial\psi_i}\,\partial_i b
    -\partial_i a\,\frac{\partial b}{\partial\psi_i}~,
\end{equation}
which is independent of $\Omega$ and of the metric. This is the Schouten
bracket which is  a bracket of total degree $-1$ satisfying graded antisymmetry, the
graded Jacobi identity and the graded Leibniz rule. Its restriction to vector
fields $a=a^i\psi_i$, $b=b^i\psi_i$ is the ordinary Lie bracket
$\{a,b\}=(a^i\partial_ib^j-b^i\partial_ia^j)\psi_j$. In particular
 we have 
\begin{equation}
    \frac12\{\mu,\mu\}
    =\mu_{\bar{k}}^s\partial_s\mu_{\bar{i}}^j\,
      \theta^{\bar{k}}\theta^{\bar{i}}\psi_j~,
\end{equation}
while $D\mu=\partial_{\bar k}\mu_{\bar i}^j\,\theta^{\bar k}\theta^{\bar i}\psi_j$.
The integrability condition (\ref{integrab-cond}) is therefore the
Maurer--Cartan equation
\begin{equation}\label{KS-MC}
    D\mu+\frac12\{\mu,\mu\}=0~,
\end{equation}
in agreement with (\ref{eq:gen-MC}). Infinitesimal changes of coordinates
act by
\begin{equation}
    \delta_\epsilon\mu=D\epsilon+\{\mu,\epsilon\}~,
    \qquad \epsilon\in{\rm PV}^{0,1}~.
\end{equation}
At the linearized level the deformations modulo these gauge transformations are
classified by $H^{0,1}(M_{2d},T^{1,0}M_{2d})$.

With holomorphic volume form we impose the additional divergence constraint
\begin{equation}
    \bar D^\dagger\mu=0~,
    \qquad\text{equivalently}\qquad
    \partial(I_\Omega\mu)=0~.
\end{equation}
 For Calabi-Yau metric it can be written as $\bar D^\dagger\mu=\nabla_j\mu_{\bar i}^j\,\theta^{\bar i}$ and thus
the constraint reads $\nabla_j\mu_{\bar{i}}^j=0$. 
This constraint does not follow from the integrability condition (\ref{integrab-cond}) and is
imposed in addition. It needs only the holomorphic volume form $\Omega$, not a metric; a
Calabi-Yau metric is used only to write it in the covariant form
$\nabla_j\mu_{\bar i}{}^j=0$.
 For $\bar D^\dagger\mu=0$ the equation (\ref{KS-bracket}) gives
$\{\mu,\mu\}=\bar D^\dagger(\mu^2)$ and the Maurer-Cartan equation becomes
\begin{equation}\label{KS-divergence-MC}
    D\mu+\frac12\bar D^\dagger(\mu^2)=0~,
    \qquad\bar D^\dagger\mu=0~.
\end{equation}

We now specialize to a Calabi-Yau threefold with the trace
(\ref{KS_trace}). On ${\rm Im}(\bar D^\dagger)$ we use the pairing
(\ref{eq:def-pairing}),
\begin{equation}
    \langle b,a\rangle={\rm Tr}(b\lambda)~,
    \qquad a=\bar D^\dagger\lambda~,
    \qquad a,b\in{\rm Im}(\bar D^\dagger)~.
\end{equation}
It does not depend on the choice of $\lambda$ since two choices differ by an
element of $\ker\bar D^\dagger$, which pairs trivially with
$b\in{\rm Im}(\bar D^\dagger)$ by (\ref{eq:KS-Tr-2}). Thus we may write
\begin{equation}
    \langle b,a\rangle={\rm Tr}\big(b\,(\bar D^\dagger)^{-1}a\big)~,
\end{equation}
where $(\bar D^\dagger)^{-1}$ is understood as a choice of primitive on
${\rm Im}(\bar D^\dagger)$ and  not as an inverse on the entire algebra. The
pairing is nonzero only if the two form degrees sum to $3$ and the two
polyvector degrees sum to $2$.

On a compact Calabi-Yau manifold the Hodge theory gives a concrete choice. Let
$G$ be the Green operator of $\Box$ where we  invert $\Box$ on the orthogonal
complement of its kernel. Let $\Pi$ be the harmonic projector.
Then we have the standard relations
\begin{equation}
    h=\bar D G~,
    \qquad\bar D^\dagger h+h\bar D^\dagger=1-\Pi~,
    \qquad Dh+hD=0~.
\end{equation}
In particular $\bar D^\dagger ha=a$ for $a\in{\rm Im}(\bar D^\dagger)$ and  $h$
supplies the required $(\bar D^\dagger)^{-1}$ in agreement with
(\ref{eq:canonical-primitive}). On a noncompact manifold an analogous
construction requires a specified function space and a Green operator with
suitable boundary conditions. All that we use  is the property that  $\Box$ is invertible
on ${\rm Im}(\bar D^\dagger)$, see Section~\ref{s:double-copy}. Taking these
issues into account we write $h$ as the formal operator
\begin{equation}
    h=\frac{\bar D}{\Box}~.
\end{equation}

For a classical field $\mu\in{\rm PV}^{1,1}\cap{\rm Im}(\bar D^\dagger)$ the
classical Kodaira-Spencer action is
\begin{equation}\label{KS-action}
    S_{\rm KS}[\mu]
    =\frac12\langle\mu,D\mu\rangle+\frac16\langle\mu,\{\mu,\mu\}\rangle
    =\frac12{\rm Tr}(\mu\,hD\mu)+\frac16{\rm Tr}(\mu^3)~,
\end{equation}
where we used (\ref{eq:cubic-local}) with $|\mu|=2$ and both terms have the bi-degree $(3,3)$ required
by the trace. Writing a variation as $\delta\mu=\bar D^\dagger\lambda$ with
$\lambda\in{\rm PV}^{1,2}$ and using the properties of the pairing we have 
\begin{equation}
    \delta S_{\rm KS}=\Big\langle\delta\mu,\,D\mu+\frac12\{\mu,\mu\}\Big\rangle
    =-{\rm Tr}\Big[\lambda\Big(D\mu+\frac12\bar D^\dagger(\mu^2)\Big)\Big]~,
\end{equation}
where the sign arises from moving the odd element $\lambda$ past the odd
element $D\mu+\frac12\bar D^\dagger(\mu^2)\in{\rm PV}^{2,1}$. Since ${\rm Tr}$
pairs ${\rm PV}^{1,2}$ nondegenerately with ${\rm PV}^{2,1}$ the
Euler-Lagrange equation is (\ref{KS-divergence-MC}) and thus the
integrability condition (\ref{KS-MC}). Gauge transformations with
$\epsilon\in{\rm PV}^{0,1}\cap{\rm Im}(\bar D^\dagger)$ preserve this field
space and leave the action invariant.

The restriction to ${\rm Im}(\bar D^\dagger)$ separates the dynamical field
from the cohomological deformation parameters. To include the latter we can write
$\mu=x+a$ with $Dx=\bar D^\dagger x=0$ and $a\in{\rm Im}(\bar D^\dagger)$ and
regard $x$ as a fixed background. The corresponding action is
\begin{equation}
    S_{\rm KS}[a;x]=\frac12{\rm Tr}(a\,hDa)+\frac16{\rm Tr}\big((x+a)^3\big)~.
\end{equation}
Since $\bar D^\dagger(x+a)=0$ we have  $\{x+a,x+a\}=\bar D^\dagger((x+a)^2)$
and thus the same computation as above shows that the equation of motion is the
Maurer-Cartan equation for $x+a$. This is 
 the classical Kodaira-Spencer
formulation associated with the topological B-model \cite{BCOV},
Section~5. Note that the relative sign between the kinetic and cubic terms is
tied to the sign of the bracket: with $\bar D^\dagger=+\partial_{\psi_i}\nabla_i$
and the overall sign of (\ref{KS-bracket}) reversed, the same Maurer-Cartan
equation follows from $\frac12{\rm Tr}(\mu\,hD\mu)-\frac16{\rm Tr}(\mu^3)$.

 \cleardoublepage

\bibliographystyle{JHEP}
\bibliography{ref}{}

\end{document}